\documentclass[12pt]{article}
\PassOptionsToPackage{svgnames,dvipsnames}{xcolor}%
\pdfoutput=1
\usepackage{putex} 

\usepackage{geometry}

\usepackage{graphicx} 
\usepackage{amsfonts,amsmath,amssymb,amsthm}
\usepackage{graphics} 
\usepackage{cancel}
\usepackage{tikz}
    \usetikzlibrary{cd}
\usepackage[T1]{fontenc}
\usepackage[utf8]{inputenc}
\usepackage{enumerate}
\usepackage{array}

\usepackage[svgnames]{xcolor}
\usepackage[linktoc=page]{hyperref}
\hypersetup{
    pdfauthor={F. Ambrosino, A. Konechny, I. Runkel, and G. M. T. Watts},
    colorlinks=true,  breaklinks=true,citecolor=blue, urlcolor=blue,
    pdfstartview={FitH}, %
pdftitle={Infrared fixed points of defect flows from fusion relations}, %
linkcolor=blue, %
citecolor=blue, %
filecolor=magenta, %
}

\usepackage{graphicx}
\usepackage[export]{adjustbox}
\usepackage{subcaption}
\usepackage{cite}
\usepackage[english]{babel}%

\usepackage{titlesec}
\titleformat*{\subsection}{\bfseries\boldmath}
\titleformat*{\section}{\bfseries\boldmath}

\usetikzlibrary{arrows.meta,decorations.markings}

\newcommand\be{\begin{equation}}
\newcommand\ee{\end{equation}}

\newcommand{\myarrow}[1][.6]{postaction={decorate,decoration={
                markings,
                mark=at position .6 with {\arrow{Stealth}}}}}

\theoremstyle{definition}
\newtheorem{theorem}{Theorem}[section]

\newtheorem{assumption}[theorem]{Assumption}

\numberwithin{equation}{section}

\usepackage{orcidlink}

\newcommand{\tikzIsingQuiver}{\begin{tikzpicture}[>=latex]
\coordinate (A) at (0,0);
\coordinate (B) at (2,0);
\coordinate (C) at (4,0);

\begin{scope}[very thick,decoration={
    markings,
    mark=at position 0.55 with {\arrow{>}}}
    ] 

\draw[cyan, very thick,postaction={decorate}] (A)  to[bend right] (B);
\draw[cyan, very thick,postaction={decorate}] (B)  to[bend right] (C);
\draw[cyan, very thick,postaction={decorate}] (B)  to[bend right] (A);
\draw[cyan, very thick,postaction={decorate}] (C)  to[bend right] (B);

\end{scope}
\fill[black] (A)circle (2pt);
\fill[black] (B)circle (2pt);
\fill[black] (C)circle (2pt);
\node at (A) [below left] {$1$} ;
\node at (B) [below] {$\sigma$} ;
\node at (C) [below right] {$\epsilon$} ;
\end{tikzpicture}}

\definecolor{hlorange}{RGB}{247,183,107}
\definecolor{hlgreen}{RGB}{130,230,130}

\newcommand\codecheckcolor{blue}%
\input{codechecks}%
\usepackage{diagbox}
\usepackage{booktabs}
\newcommand{\defop}{\mathcal{D}}
\newcommand{\plus}{+}
\newcommand{\minussign}{-}
\newcommand{\minusnotplus}{-}
\newcommand{\nominussign}{}
\newcommand{\ket}[1]{|{#1}\rangle}
\newcommand{\F}[3]{{\rm F}^{(#1)#2}_{#3} }

\usepackage{bbm}
\newcommand{\One}{\mathbbm{1}}
\usepackage{subcaption}

\usetikzlibrary{decorations.markings}
\usetikzlibrary{arrows.meta,decorations.markings,calc}

\newcommand\doi[2]        {\href{https://dx.doi.org/#1}{#2}}

\numberwithin{equation}{section}

\newcommand{\blank}[1]{}

\renewcommand{\old}[1]{}

\newcommand{\cH}{{\mathcal H}}

\usepackage{graphicx}
\usepackage{amsmath,amssymb}
\usepackage[dvipsnames]{xcolor}
\usepackage[font=small,labelfont=bf,justification=justified,
            singlelinecheck=false]{caption}

\definecolor{legBlack}{rgb}{0,0,0}
\definecolor{legBlue}{rgb}{0,0,1}
\definecolor{legRed}{rgb}{0.92,0.20,0.14}
\definecolor{legGreen}{rgb}{0.45,0.95,0.30}
\definecolor{legPurple}{rgb}{0.47,0.10,0.47}
\definecolor{legOrange}{rgb}{0.93,0.53,0.20}
\definecolor{legPink}{rgb}{0.93,0.52,0.52}
\definecolor{legMagenta}{rgb}{0.91,0.20,0.93}
\definecolor{legCyan}{rgb}{0.40,0.98,0.98}

\newcommand{\swatch}[1]{%
  \textcolor{#1}{\rule[-0.1ex]{1.6ex}{1.6ex}}}

\newlength{\swatchindent}
\newcommand{\legendentry}[2]{%
  \par\noindent\hangindent=\swatchindent\hangafter=1
  \makebox[\swatchindent][l]{\swatch{#1}}#2\par
  \vspace{0.35ex}}

\newcommand{\legendabovecaption}[2]{%
  \par\vspace{\abovecaptionskip}%
  {\small\noindent
   \begin{minipage}[t]{0.485\linewidth}\raggedright #1\end{minipage}%
   \hfill
   \begin{minipage}[t]{0.485\linewidth}\raggedright #2\end{minipage}%
   \par}%
  \vspace{-0.5\abovecaptionskip}}%

\newcommand{\safeincludegraphics}[2][]{%
  \IfFileExists{#2}%
    {\includegraphics[#1]{#2}}%
    {\fbox{\parbox[c][0.6\linewidth][c]{0.95\linewidth}%
       {\centering\ttfamily missing file:\\ \detokenize{#2}}}}}

\newbox\OneRingBox
\AtBeginDocument{%
  \setbox\OneRingBox=\hbox{%
    \includegraphics[height=0.8em]{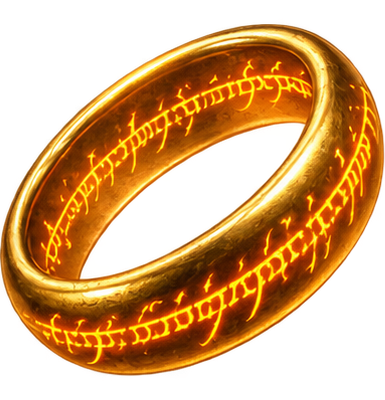}%
  }%
}
\def\onering{%
  \leavevmode\lower0.15ex\copy\OneRingBox
}

\newbox\SauronEyeBox
\AtBeginDocument{%
  \setbox\SauronEyeBox=\hbox{%
    \includegraphics[height=1em]{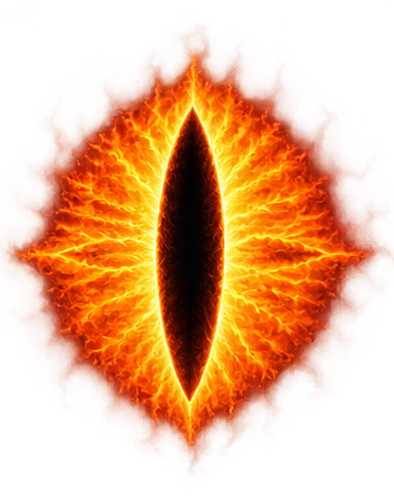}%
  }%
}
\def\sauroneye{%
  \leavevmode\lower0.15ex\copy\SauronEyeBox
}

\newbox\SauronTowerBox
\AtBeginDocument{%
  \setbox\SauronTowerBox=\hbox{%
    \includegraphics[height=1.2em]{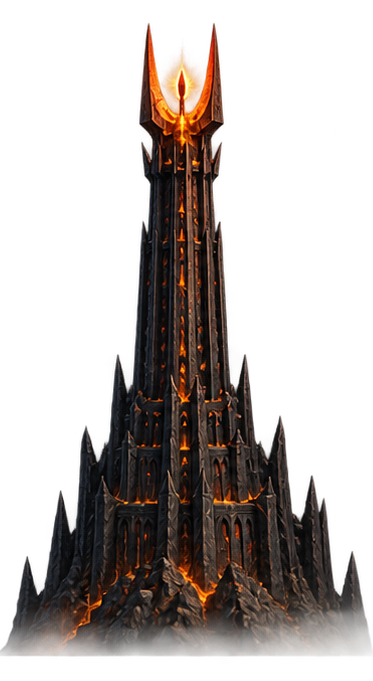}%
  }%
}
\def\saurontower{%
  \leavevmode\lower0.15ex\copy\SauronTowerBox
}

\newbox\MinasTirithBox
\AtBeginDocument{%
  \setbox\MinasTirithBox=\hbox{%
    \includegraphics[height=1.2em]{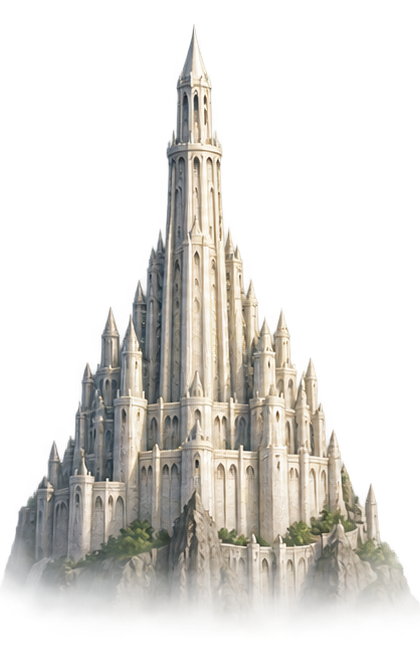}%
  }%
}
\def\minastirith{%
  \leavevmode\lower0.15ex\copy\MinasTirithBox
}

\def\onering{%
  \leavevmode\lower0.15ex\copy\OneRingBox
}

\newcommand{\BLZ}{\mathrm{BLZ}}
\newcommand{\CPTD}{{chiral defect}}
\newcommand{\TID}{{TID}}
\newcommand{\rd}{{\mathrm{d}}}
\newcommand{\DUV}{{D_{\scriptscriptstyle\text{UV}}}}
\newcommand{\DIR}{{D_{\scriptscriptstyle\text{IR}}}}
\newcommand{\ir}{{{\scriptscriptstyle\text{IR}}}}
\newcommand{\st}[1]{{\scriptstyle\text{#1}}}

\newcommand{\defect}{\st{defect}}
\newcommand{\torus}{\st{torus}}

\newcommand{\circl}{\st{circ}}

\date{}

\begin{document}

	\institution{Perimeter}{ {\onering} \!\,
Perimeter Institute for Theoretical Physics, \cr
     $\quad \;\,$  Waterloo, Ontario N2L 2Y5, Canada 
    }

 \institution{HeriotWatt}{{\sauroneye}\;\, Department of Mathematics, Heriot-Watt University,\cr
 $\quad \;\,$ Edinburgh EH14 4AS, United Kingdom\cr
 $\quad \;\,$ ${and}$\cr
$\quad \;\,$ Maxwell Institute for Mathematical Sciences,\cr
$\quad \;\,$ Edinburgh,  United Kingdom}

\institution{HamMath}{{\saurontower}\quad  Fachbereich Mathematik,
 Universit\"at Hamburg, \cr
 $\quad \;\,$ Bundesstrasse\ 55,
 20146 Hamburg, Germany }

 \institution{Kings}{${\minastirith}$\quad  Department of Mathematics,
 King’s College London,\cr
 $\quad \;\,$ Strand, London WC2R 2LS, United Kingdom}

\title{\vspace{-0.6cm}\textbf{Infrared fixed points of defect flows\\ from fusion relations}\vspace{0.6cm}}

\authors{Federico Ambrosino$^{\onering}$%
\orcidlink{0000-0002-5617-5446}, 
Anatoly Konechny$^{\sauroneye}$%
\orcidlink{0000-0003-3261-8262}, %
Ingo Runkel$^{\saurontower}$%
\orcidlink{0000-0002-0496-3096}\\[2mm] and  
G\'erard M.\ T.\ Watts$^{\minastirith}%
$\orcidlink{0000-0002-9066-2838}} 

\abstract{
\openup-0.06mm
{
This is the second in a series of papers where we study the asymptotic behaviour of chiral deformations of topological line defects in two-dimensional conformal field theory. The first paper \cite{maths-paper} is concerned with the mathematical structure behind the leading infrared asymptotic behaviour of such deformed defects.
In this paper we provide the physical motivation and detailed analyses of three cases: the Lee-Yang model, the Ising model and the tricritical Ising model. In each case we show that a few assumptions lead to a complete solution to the IR behaviour of the defect RG flows. In the Lee-Yang case our assumptions lead to the solution previously found.
Most remarkably, in the cases of the Ising and tricritical Ising models with defects perturbed by fields of type $(1,2)$ we find the perturbed defects satisfy $E_8$ and $E_7$ T-system
relations, respectively. We argue that the entire Deligne exceptional series is realised in unitary rational $c \le 1$ CFTs in this way.
We also go substantially further than paper \cite{maths-paper} by considering the subleading IR behaviour and find our few simple assumptions lead to a complete solution with beautiful connections to friezes and cluster algebras.
}
}

\hypersetup{pageanchor=false}%
\maketitle
        \hypersetup{pageanchor=true}

 \newpage
 {
\setcounter{tocdepth}{2}
 
\begingroup
\renewcommand{\baselinestretch}{1.1}\selectfont
\makeatletter
\patchcmd{\l@section}{1.0em}{0.5em}{}{\PackageWarning{toc}{patch failed}}
\makeatother
    \tableofcontents
\endgroup
}

\section{Introduction}

This is the companion paper to \cite{maths-paper} which initiated the analysis of defect renormalisation group flows in two-dimensional conformal field theory via the realisation of functional relations by the asymptotic infrared defects.
In this paper we provide the physical motivation for this analysis, consider several examples in depth, and extend the results of \cite{maths-paper} from the leading asymptotic behaviour to include subleading behaviour.

Defects in two-dimensional conformal field theory (CFT) have been studied for a long time 
\cite{Oshikawa:1996dj,Petkova:2000ip,Fuchs:2002cm} and are especially relevant now as the generators of generalised or non-invertible symmetries
\cite{Frohlich:2006ch,Gaiotto:2014kfa}.
There are various classes of defects which play important roles, amongst which conformally invariant defects, topological defects and translation invariant defects (\TID s) stand out.
Conformally invariant defects have the property that they are fixed points under the renormalisation group and hence are the start and end points of renormalisation group flows. Topological defects are a special case of conformal defects for which one can change their position smoothly without affecting any correlation functions, so long as the defect does not cross any insertion points or other defects/boundaries.
\TID s are, as their name suggests, defects for which correlation functions are invariant under rigid translations of the defect (again, so long as it does not cross any insertion points or other defects/boundaries).
An important property of defects is that a defect which is both translationally invariant and conformally invariant is automatically also topological \cite{Ambrosino:2025myh}.
A large class of \TID s can be found as chiral perturbations of topological defects 
\cite{Ambrosino:2025pjj}
(following \cite{Bachas:2004sy}, we abbreviate a chiral perturbation of a topological defect to simply a \CPTD).

One of the subjects of intense study in the past is the question: what is the endpoint of the RG flow starting at a chirally perturbed topological defect?
The methods to answer this question have included exact bounds from entropy considerations
\cite{Affleck:1991tk,Casini:2016fgb,Friedan:2003yc}, perturbation theory
\cite{Brehm:2020agd}, the numerical truncated conformal space approach (TCSA) 
\cite{Kormos:2009sk,Bajnok:2013waa}, the thermodynamic Bethe ansatz (TBA)
\cite{Bajnok:2004jd,Bajnok:2007jg},
non-linear integral equation (NLIE) techniques \cite{Bazhanov:1996dr}, and constraints from the action of topological defects \cite{Graham:2003nc,Konechny:2019wff,Antinucci:2024izg, Popov:2025cha}.

Another method, and one we explore in this paper, is the analysis of the possible asymptotic properties of \CPTD s from exact fusion relations.

Topological defects are well-known to satisfy a fusion algebra, but the same is true for the wider class of translation invariant defects. 
Fusions of defects have also been studied for a long time -- from fusion of topological defects, conformal defects and their perturbations \cite{Petkova:2000ip,Fuchs:2002cm,Quella:2006de,
Bachas:2007td,He:2026cly}, and fusion of chiral defects \cite{Runkel:2007wd}.

\paragraph{Outline.}
In this paper we show that analysis of the possible asymptotic limits of the exact fusion relation constrains the possible endpoints of the RG flows substantially, and in many cases uniquely, subject to a very few reasonable assumptions.
The endpoint of the RG flow is determined by the leading behaviour of the \CPTD\ in the large coupling limit, but we show that we can extend the analysis to the full defect content (leading and subleading), again subject to a few reasonable assumptions.  We observe some interesting and significant differences in the domains of definition of the leading and subleading asymptotic systems.

We start with a description of the physical set up and the expectations of the asymptotic properties of a \CPTD\ in Section \ref{sec:physicalintro}.
We also introduce the relation to boundary flows which enables us to use previous results and techniques unchanged.

To illustrate our ideas, we start in Section \ref{sec:LY} with the simplest non-trivial model, the Lee-Yang model for which the fusion relations and many exact and numerical results are already known.

We then turn to the method we use to find the fusion relations in a \CPTD, based on \cite{Runkel:2007wd,Ambrosino:2025pjj,maths-paper} and recap how this works in Section \ref{sec:fusions}.
We recall firstly how the fusion relations can be found, and how both the leading and subleading asymptotic behaviour of the perturbed defects can be defined.

We then consider in detail the case of the Ising model with defects perturbed by a field of weight $1/16$. 
The simplest physical system of this form is a line where a set of segments on the line are occupied by the duality defect, ended by chiral defect-creation operators, and a chemical potential determines the density of such segments. This can be thought of as a superposition of the identity and duality defects perturbed by a chiral field of weight $1/16$. Starting from this chirally perturbed defect, we find that the fusion algebra closes on the T-system related to $E_8$, and we are able to determine both the leading and subleading asymptotic defect content in the IR limit  from this fusion algebra.

We then take in turn three models of increasing complexity and use our asymptotic analysis to identify the endpoints of the RG flows in Section \ref{sec:examples}.
We discuss two-coupling flows in the Lee-Yang model in Section \ref{sec:LY-2par}, the tricritical Ising model in Section \ref{sec:TCIM} (finding a similar relation to $E_7$ as we found to $E_8$ for the Ising model) and 
for $M(p,q)$ minimal models perturbed by $\phi_{1,3}$ in section 
\ref{ssec:M(p,q)}.

Finally, in our conclusions in Section \ref{sec:conclusions}, we comment on the results we have seen and on their relation to the companion paper \cite{maths-paper}, and we give an extended outlook on the general structure behind our examples, including some preliminary results.
We first argue that the perturbing field determines the type of the T-system satisfied by the perturbed defects. This is $A_1^{(1)}$ for $\phi_{1,3}$, as found in \cite{maths-paper}, and, as we expect in general, the twisted $A_2^{(2)}$ for $\phi_{1,2}$.
We then explain why the larger $E_8$ and $E_7$ T-systems appear in the Ising and tricritical Ising models. Both models are cosets of the Deligne exceptional series \eqref{eq:delignecoset}, 
    and we argue that in fact the entire series
is realised in unitary rational $c\le1$ CFTs.
We also describe how cluster algebras and friezes organise the subleading terms, giving interesting connections to combinatorics and positive geometry. 

Throughout the paper we make extensive use of TCSA to both inform and check our calculations, and so we also give a brief summary of this method in Section \ref{sec:TCSA}.

\paragraph{Companion repository.}
Some statements in this paper are the outcome of direct computations, for example the fusion of perturbed defects, the exact sequences behind the fusion relations, and the T-system identities. We check them with code that is public in the repository~\cite{defect-flows-code}, and presented on the companion website \href{\checksite}{\textcolor{\codecheckcolor}{\codechecksymbol}} built from the repository. The website illustrates all the recorded output as well as its Python source, and the code can also be run there in the browser. Throughout, we will use the symbol \href{\checksite}{\textcolor{\codecheckcolor}{\codechecksymbol}} to link to the corresponding place in the website.
In addition, the ancillary files contain a Mathematica notebook that produces the complete sets of exponents of the subleading corrections 
in the Ising example in Section \ref{sec:E8_2}.

\section{General considerations}
\label{sec:physicalintro}

\subsection{Asymptotic behaviour of perturbed defects}

Our starting point is a topological defect $\DUV$ in a CFT placed along a constant time slice of a cylinder of circumference $R$, as shown in Figure~\ref{fig:defect-set-up}.
We do not require this topological defect to be simple, it will often be a superposition of elementary defects.

\providecolor{defectgreen}{RGB}{96,170,46}
\providecolor{timeblue}{RGB}{0,114,206}
\tikzset{
  setup/.style      = {x=1cm, y=1cm, thin, line cap=round, line join=round},
  defect/.style     = {defectgreen, line width=1.1pt},
  defect back/.style= {defectgreen, line width=0.8pt, dash pattern=on 2pt off 1.5pt},
  hidden/.style     = {dash pattern=on 2pt off 1.5pt},
  slice/.style      = {dash pattern=on 3pt off 1.5pt on 0.6pt off 1.5pt},
  time arrow/.style = {timeblue, semithick, -{Stealth[length=2.2mm]}},
  dim/.style        = {thin, {Stealth[length=1.6mm]}-{Stealth[length=1.6mm]}},
  dim label/.style  = {fill=white, inner sep=1.5pt},
  bdry/.style       = {line width=1pt},
  id one/.pic       = {\draw[thin] (-0.11,-0.11) -- (0.11,0.11);},
  id two/.pic       = {\draw[thin] (-0.11,-0.12) -- (0.01,0.12)
                                   (-0.01,-0.12) -- (0.11,0.12);},
}

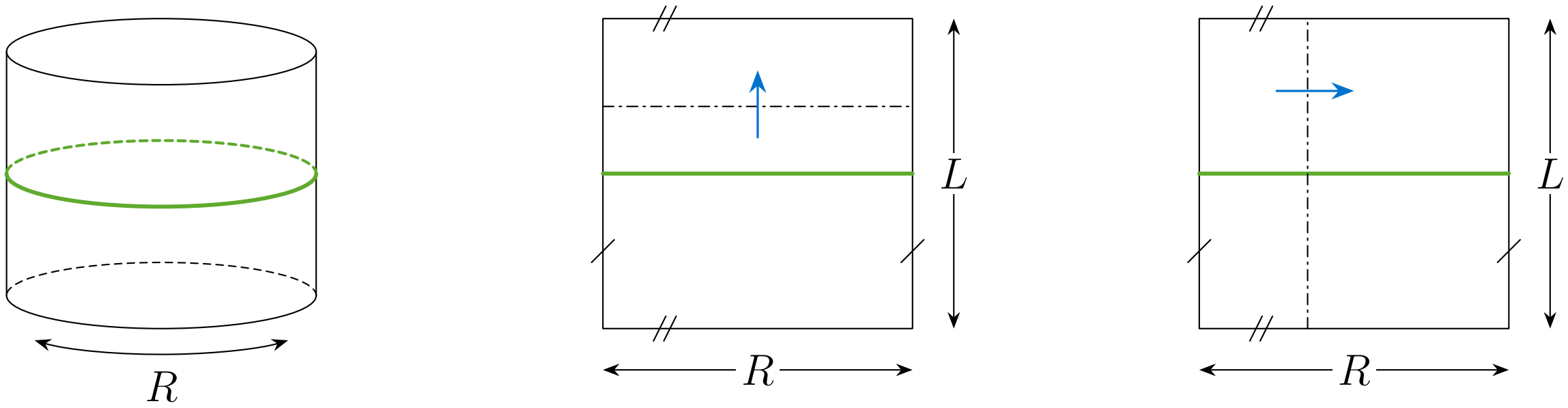
\begin{figure}[tb]
\begin{subfigure}[t]{.3\textwidth}
  \centering
  \begin{tikzpicture}[setup]
    \path (-0.7,-0.85) rectangle (3.7,3.2);                 %
    \draw (0,0.32) -- (0,2.68)  (3,0.32) -- (3,2.68);       %
    \draw (1.5,2.68) ellipse [x radius=1.5, y radius=0.32]; %
    \draw[hidden] (3,0.32) arc [start angle=0, end angle=180, x radius=1.5, y radius=0.32];
    \draw         (0,0.32) arc [start angle=180, end angle=360, x radius=1.5, y radius=0.32];
    \draw[defect back] (3,1.5) arc [start angle=0, end angle=180, x radius=1.5, y radius=0.32];
    \draw[defect]      (0,1.5) arc [start angle=180, end angle=360, x radius=1.5, y radius=0.32];
    \draw[dim] (1.5,0.07) ++(215:1.5cm and 0.32cm)
               arc [start angle=215, end angle=325, x radius=1.5, y radius=0.32];
    \node[below] at (1.5,-0.27) {$R$};
  \end{tikzpicture}
  \caption{The defect system.}
  \label{fig:defect-set-up:a}
\end{subfigure}\hfill
\begin{subfigure}[t]{.3\textwidth}
  \centering
  \begin{tikzpicture}[setup]
    \path (-0.7,-0.85) rectangle (3.7,3.2);
    \draw (0,0) rectangle (3,3);
    \pic at (0.6,0) {id two};  \pic at (0.6,3) {id two};
    \pic at (0,0.75) {id one}; \pic at (3,0.75) {id one};
    \draw[defect] (0,1.5) -- (3,1.5);
    \draw[slice]  (0,2.15) -- (3,2.15);
    \draw[time arrow] (1.5,1.85) -- (1.5,2.5);
    \draw[dim] (0,-0.4) -- node[dim label] {$R$} (3,-0.4);
    \draw[dim] (3.4,0)  -- node[dim label] {$L$} (3.4,3);
  \end{tikzpicture}
  \caption{$\tr\big(e^{-L H(R)}\, \defop(R,\lambda)\,\big)$}
  \label{fig:defect-set-up:b}
\end{subfigure}\hfill
\begin{subfigure}[t]{.3\textwidth}
  \centering
  \begin{tikzpicture}[setup]
    \path (-0.7,-0.85) rectangle (3.7,3.2);
    \draw (0,0) rectangle (3,3);
    \pic at (0.6,0) {id two};  \pic at (0.6,3) {id two};
    \pic at (0,0.75) {id one}; \pic at (3,0.75) {id one};
    \draw[defect] (0,1.5) -- (3,1.5);
    \draw[slice]  (1.05,0) -- (1.05,3);
    \draw[time arrow] (0.75,2.3) -- (1.5,2.3);
    \draw[dim] (0,-0.4) -- node[dim label] {$R$} (3,-0.4);
    \draw[dim] (3.4,0)  -- node[dim label] {$L$} (3.4,3);
  \end{tikzpicture}
  \caption{$\tr_{\cH}\big( e^{-R H_D(L,\lambda)}\,\big)$}
  \label{fig:defect-set-up:c}
\end{subfigure}
\caption{
  The defect system, and the torus partition function calculated two ways, as (b) the trace with the insertion of the defect operator and (c) as defined by a defect Hamiltonian.
}
\label{fig:defect-set-up}
\end{figure}

\newcommand{\lmu}{\mu}

We are interested in perturbations of the defect by a primary chiral field $\phi(z)$
of conformal weights $(h,0)$
with coupling constant $\lmu$. If $\DUV$ is not elementary, this field $\phi$ can be decomposed into the sum of fields on the elementary defects and defect-changing fields; we just denote it by $\phi$.  
We interpret this perturbation as the addition to the action of a term\footnote{The choice of sign helps to remove some signs in the later analysis and matches the conventions in \cite{maths-paper}.} %
\begin{align}
\label{eq:pert}
\minussign \lmu\int \phi(z)\, \rd x\;,    
\end{align}
integrated along the defect.
Since the defect is of finite length there are no IR divergences, but there can be UV divergences. In this paper we will assume that these do not arise; a simple criterion is that $h$, the conformal weight of $\phi$, satisfies $h<1/2$.\footnote{In a non-unitary theory one also has to ask that $2h-h'<1$ for every field of negative weight $h'$ in the operator product of $\phi$ with itself. This holds in all the examples considered in this paper.}
Since the term \eqref{eq:pert} must be dimensionless, $\lmu$ must have mass dimension $y=1-h$, and we will often replace $\mu$ by the dimensionless coupling
\begin{align}
    \lambda = \mu R^y
    \;,\;\;
    y = 1-h
    \;.
\label{eq:lambdadef}
\end{align}

The perturbation of the defect
is the same as the insertion in all correlation functions of a term
\begin{align}
    \big\langle 
    \DUV
\cdots \big\rangle_\lmu
    = 
    \big\langle
    \,\DUV
    e^{\nominussign\,\lmu\int\phi(z)\,\rd x}\,\cdots \big\rangle%
    = 
    \big\langle
    \,D(R,\lmu)\,\cdots
    \big\rangle%
    \;,\;\;
\end{align}
where $D(R,\lmu)$ is the perturbed defect 
\begin{align}
    \,D(R,\lmu)
    = \,\DUV\,
    e^{~\nominussign\lmu\int\phi(z)\,\rd x}  
\end{align}
and $\langle\cdots\rangle$ is the correlation function in the unperturbed theory.

The correlation function of the system on a torus of length $L$, with the insertion of the perturbed defect on a circle of circumference $R$, $D(R,\lambda)$, as in Figure \ref{fig:defect-set-up:a}, can be calculated as a ratio 
\begin{align}
\langle\,D(R,\lmu)\,\rangle
= \frac{Z_{\scriptstyle\text{defect}}(R,L)}{Z_{\scriptstyle\text{torus}}(R,L)}
   \;,\;\;
\label{eq:Zratio}
\end{align}
of partition functions in two ways.

The first is in terms of traces over the Hilbert space on a circle $\mathcal{H}^{\circl}$ with and without the insertion of an operator, the perturbed defect operator\footnote{We use $D$ for a defect as inserted in a correlation function and $\defop$ as the corresponding operator when acting on the Hilbert space on a circle.} $\defop(R,\mu)$, as in 
Figure
\ref{fig:defect-set-up:b},
\begin{align}
Z_\defect(R,L) = 
   \tr_{\mathcal{H}^{\circl}} \big( e^{-L H(R)}\,\defop(R,\lmu)\,\big)
   \;,\;\;
   Z_\torus(R,L) = 
   \tr_{\mathcal{H}^{\circl}} \big( e^{-L H(R)}\big)
     \;.
\label{eq:Zdefect-circle}
\end{align}
where $H(R)$ is the Hamiltonian of the bulk CFT on a circle of circumference $R$.

We can instead consider the same correlation function to be given by the propagation of a ``defect Hamiltonian'', or Hamiltonian for the system with a defect and Hilbert space $\mathcal{H}^{\defect}$, $H_D(L,\lambda)$ along the defect of length $R$, as in Figure \ref{fig:defect-set-up:c},
\begin{align}
Z_\defect(R,L) = 
\tr_{\mathcal{H}^{\defect}}
\big(\,e^{-R H_D(L,\lambda)}\,\big)
   \;,\;\;
Z_\torus(R,L) = 
\tr_{\mathcal{H}^{\circl}}\big(\,e^{-R H(L)}\,\big)
\;.
\end{align}
The equality of the two expressions for the unperturbed partition function $Z_\torus$ is the property of modular invariance of the CFT. 
The equality of the two expressions for $Z_\defect$
allows us to find the large $\lambda$ behaviour of $Z_\defect$.
We consider the regime in which $\mu$ is fixed, and $L$ and $R$, or equivalently $\lambda$, are large.

In the case of the insertion of the defect operator, we have the standard result that 
\begin{align}
   Z_\defect = \tr_{\mathcal{H}^{\circl}} \big( e^{-L H(R)}\,\defop(R,\lmu)\,\big)
   \;,
   \;\;
    \log Z_\defect \sim - R f(R,\mu) + \ldots
     \;,
\label{eq:logZ1}
\end{align}
where $f(R,\mu)$ is the free energy per unit length of the defect. There can in principle also be a bulk free energy term but this is zero as the bulk is critical. 

In the other channel, we have
\begin{align}
Z_\defect = 
\tr_{\mathcal{H}^{\defect}}
\big(\,e^{-R H_D(L,\lambda)}\,\big)
\;,\;\;
    \log Z_\defect\sim - R E_0(L,\lambda)\;,
\label{eq:logZ2}
\end{align}
where $E_0(L,\lambda)$ is the ground state energy of the defect Hamiltonian $H_D(L,\lambda)$.
For small $\lambda$, in the absence  of UV divergences, $E_0(L,\lambda)$ has a perturbative expansion %
\begin{align}
 L E_0(L,\lambda) = \sum_{n=0}^\infty e_n \lambda^n
 \;,
 \end{align}
(in this channel the dimensionless coupling is $\mu L^y$; we keep writing $\lambda$ for it)
but for large $\lambda$, {when there is a unique ground state} it instead takes the form for $\arg(\lambda)$ fixed, %
\begin{align}
    E_0(L,\lambda) = \tilde f_0 + \ldots
    \label{eq:ftilde0}
\end{align}
where the leading term is associated to the localised defect operator. Since it has mass dimension $1$ and is determined solely by $\mu$, it must be given, on dimensional grounds, by
\begin{align}
    \tilde f_0 = f_0\, \mu^{1/y} 
    \;,
    \label{eq:f01}
\end{align}
and is clearly non-perturbative in $\mu$.
The full expression is now 
\begin{align}
    RE_0(L,\lambda)
    = f_0\, R\, \mu^{1/y} + \ldots\;.
\label{eq:RE0}
\end{align}
We now have two expressions for the logarithm of the partition function, \eqref{eq:logZ1} and \eqref{eq:logZ2}. Comparing these, we find
\begin{align}
    \log Z_{\defect} \sim - R f(R,\mu) \sim - R f_0 \mu^{1/y}.
\end{align}
We hence obtain the leading term in the correlation function of the defect operator in the large $R$/large $\lambda$ limit, with $\mu$ fixed and $L\gg R$,
\begin{align}
     \big\langle
    \,\defop(R,\lambda) \,%
    \big\rangle
    \sim d_0\,e^{- f_0 R \mu^{1/y}}
    = d_0\,e^{- f_0 \lambda^{1/y}}
    \;,\qquad \lambda=\mu R^y\,,
    \label{eq:muasymp}
\end{align}
where $d_0$ is a number whose interpretation we give shortly.

We first note that \eqref{eq:muasymp}
is only well-defined for all $\lambda$ if $1/y$ is an integer $n$, corresponding to $h=(n-1)/n$. In all other cases, \eqref{eq:muasymp} can only hold in a region of the complex plane. Secondly, as we vary the phase of $\lambda$, the constants $d_0$ and $f_0$ can jump discontinuously.
It is standard in asymptotic analysis, certainly in the physics literature, to call such a line in the complex $\lambda$ plane an ``anti-Stokes line''; we will call it an anti-Stokes ray since it is in fact a ray in the complex plane.

It is a principal assumption of this paper, borne out by numerical investigations, that there are only a finite number of anti-Stokes rays and that inside each region, away from these lines, we can
find constants $d_0$ and $f_0$ that depend on the region such that \eqref{eq:muasymp} holds.
In these regions in which \eqref{eq:muasymp} holds, we shall now assume that the 
IR limit of the perturbed defect is a  topological defect $D_{\ir}$, as is required on general grounds of conformal invariance. 
Combining the results above 
we find that for large $\lambda$,
\begin{align}
    \defop(R,\lambda) \sim
    e^{-f_0\,\lambda^{1/y}}\, \defop^0_{\ir}
    \;.
    \label{eq:f02}
\end{align}
We now see that the number $d_0$ in equation \eqref{eq:muasymp} is the 
expectation value of $\defop^0_{\ir}$
({in unitary theories $d_0$  is  the quantum dimension of $\defop^0_{\ir}$}).\footnote{Strictly speaking, the expectation value of $\defop^0_{\ir}$ on the torus still depends on the ratio $R/L$, and it is equal to $d_0$ in the limit $R/L\to0$, in which the trace in \eqref{eq:Zdefect-circle} is dominated by the ground state. The operator statement \eqref{eq:f02}, which is the only one we use in the rest of the paper, does not depend on this order of limits: the matrix elements of $\defop(R,\mu)$ between states on the circle depend on $R$ and $\mu$ only through $\lambda$.}
This can only take discrete values, and so can only change discontinuously on the anti-Stokes rays.
The number
$f_0$ is a constant which can, in principle, be calculated for integrable perturbations using, e.g. TBA techniques, as in
\cite{Dorey:1999cj}
but we shall treat it as an unknown. 

While one can expect the free energy per unit length to be negative for unitary bulk perturbations of CFTs, there is no such expectation for the sign of $\tilde f_0$ in \eqref{eq:ftilde0} -- 
{we shall see below that in non-unitary theories, even when it is real and the perturbation is PT symmetric, it can take both positive and negative real values}. Further, 
{depending on the direction in which the large $R$ limit is taken,
it can take any value - and certainly need not be real} 
- in both unitary and non-unitary theories. 
The only necessary condition is that it describes the behaviour of the lowest lying energy eigenvalue in the large $R$ regime.

So far we have discussed the leading asymptotic behaviour of a perturbed defect, but one can also consider the subleading behaviour as well, that is an expansion of the form
\begin{align}
     \big\langle
    \,{\cal D}(R,\lambda)
    \big\rangle
    \sim \sum_i d_i\,e^{- f_i \lambda^{1/y}}
    {\big( 1+ \sum_n \lambda^{-\alpha_n/y} q^i_n + \ldots\big)}
    \;,
\label{eq:lambdaasympsublead}
\end{align}
where in general the extra terms in \eqref{eq:lambdaasympsublead}
can include logarithms as well as powers.
The expansion \eqref{eq:lambdaasympsublead}
will typically be continuous across an anti-Stokes ray, but the constants $d_i$ {and $q^i_n$} can themselves change discontinuously across so-called ``Stokes lines'', or as we will call them, ``Stokes rays''.  

It is tempting to infer from 
\eqref{eq:lambdaasympsublead}
a corresponding identification of the perturbed defect operator as 
\begin{align}
    \defop(R,\lambda) \sim
    \sum_i
    \defop^i_{\ir}
    \,
    e^{-f_i\,\lambda^{1/y}}\, 
    \Big(1 + \sum_n \lambda^{-\alpha_n/y} Q^i_n +\ldots \Big)\;,
    \label{eq:f0i-Q}
\end{align}
but the extra terms will come from perturbations of the infrared defect $\defop^i_{\ir}$ by irrelevant fields which may not all be written as the product of $\defop^i_{\ir}$ with other operators, 
and so this is on much less solid ground than the identification of the ``leading'' defect 
\eqref{eq:f02}
 from the leading term 
\eqref{eq:muasymp}.
{For the rest of this paper we will neglect the corrections in \eqref{eq:f0i-Q} and consider the expansion
\begin{align}
    \defop(R,\lambda) \sim
    \sum_i
    \defop^i_{\ir}
    \,
    e^{-f_i\,\lambda^{1/y}}\, 
    \;.
    \label{eq:f0i}
\end{align}}
It appears from our numerical evidence and consideration of the fusion relations that    \eqref{eq:f0i} does hold away from the Stokes rays, but the behaviour exactly on the Stokes rays is not understood in general.

\subsection{Space of perturbations}
\label{subsec:space_of_pert}

So far we have not discussed the space of perturbing fields beyond noting that if $\DUV$ is not elementary then $\phi$ can be decomposed into sums of fields on the elementary defects and defect-changing fields. In the cases we consider in this paper the spaces of chiral fields of fixed weight on elementary defects and the defect changing fields between them are one-dimensional\footnote{This is not true in general, for example in WZW models in which defect fields arise in multiplets of the underlying Lie algebra}. 
This means we can label the chiral fields of a fixed weight $(h,0)$ by the defects they interpolate. 

 Each defect of type $a$, say, can arise multiple times in $\DUV$ so that we may need a multiplicity label $i$ to indicate the copy as in $a^{(i)}$. We then use the notation   $\phi_{ij}^{a\leftarrow b}$ for the field which interpolates the $i$-th copy of the defect of type $a$ and the $j$-th copy of the defect of type $b$: 
\begin{align}\label{eq:phi_ab_ij_pic}
\begin{tikzpicture}[baseline=-0.5ex]
  \coordinate (A) at (0,0);
  \coordinate (B) at (2,0);
  \coordinate (C) at (4,0);
  \begin{scope}[
    very thick,
    decoration={
      markings,
      mark=at position 0.55 with {\arrow{>}}
    }
  ]
    \draw[blue,postaction={decorate}] (A) to (B);
    \draw[blue,postaction={decorate}] (B) to (C);
  \end{scope}
  \draw[thick] (1.93,0.15) -- (2.07,-0.15);
  \draw[thick] (2.07,0.15) -- (1.93,-0.15);
  \node at (2.2,-0.47) {$\phi^{a\leftarrow b}_{ij}$};
  \node at (1,0.3) {$b^{(j)}$};
  \node at (3,0.3) {$a^{(i)}$};
\end{tikzpicture}
\end{align}
where we assume our
defects are oriented and the orientation is marked by the arrow.
This allows us to write a general chiral field $\phi$ of weight $(h,0)$ on the defect $\DUV$ as a sum
\begin{align}
\phi = \sum_{a,b,i,j} \beta^{ij}_{ab}\,\phi^{a\leftarrow b}_{ij}
\;,
    \label{eq:phidef}
\end{align}
where $\beta^{ij}_{ab}$ are a set of numbers. To make use of this, we 
need to fix a convention for the normalisation of the fields $\phi^{a\leftarrow b}_{ij}$.
There is in fact a natural normalisation which makes the analysis of the fusion of defects especially simple and we shall give details of this when we come to it in sections \ref{sec:LY_properties}  and \ref{sec:fusions}.

\subsection{Defects  on a strip and relation to boundary flows}

While defect flows have been considered in some detail before, a much more-studied arena is that of perturbations of conformal boundary conditions. In general, the space of topological defects is more complicated than the space of conformal boundary conditions, and the space of chiral perturbations of topological defects again is more complicated than that of perturbations of conformal boundary conditions. However, the fact that chiral perturbations of topological defects are TIDs means that they can be fused to a conformal boundary condition, and so any chiral defect perturbation induces a boundary flow by fusion with any conformal boundary condition. 
This is especially simple in the case of A-type Virasoro minimal models where the spaces are in fact the same: the fundamental topological defects and fundamental conformal boundary conditions are both labelled by irreducible Virasoro representations, and the space of chiral perturbations of a topological defect can be identified with the space of boundary perturbations of a conformal boundary condition by fusing the perturbed defect with the identity boundary condition. 
The same is not true in other models - for example the three-state Potts model (a D-type invariant) has 16 simple topological defects but only 8 fundamental boundary conditions, see \cite{Petkova:2000ip} and \cite[Sec.\,6.3]{Frohlich:2006ch}.
The result of this relationship is that many of the results from, and techniques for the study of boundary perturbations can be immediately used to study chiral defect perturbations of A-type minimal models.
In particular, flows that start from superpositions of boundary conditions perturbed by boundary condition changing fields have been studied perturbatively in the unitary minimal models in \cite{Graham:2001pp}.
The identification of defect and boundary perturbations is most easily seen when we consider placing a defect on a system with a boundary with a conformal boundary condition.

\providecolor{defectgreen}{RGB}{96,170,46}
\providecolor{timeblue}{RGB}{0,114,206}
\tikzset{
  setup/.style      = {x=1cm, y=1cm, thin, line cap=round, line join=round},
  defect/.style     = {defectgreen, line width=1.1pt},
  defect back/.style= {defectgreen, line width=0.8pt, dash pattern=on 2pt off 1.5pt},
  hidden/.style     = {dash pattern=on 2pt off 1.5pt},
  slice/.style      = {dash pattern=on 3pt off 1.5pt on 0.6pt off 1.5pt},
  time arrow/.style = {timeblue, semithick, -{Stealth[length=2.2mm]}},
  dim/.style        = {thin, {Stealth[length=1.6mm]}-{Stealth[length=1.6mm]}},
  dim label/.style  = {fill=white, inner sep=1.5pt},
  bdry/.style       = {line width=1pt},
  id one/.pic       = {\draw[thin] (-0.11,-0.11) -- (0.11,0.11);},
  id two/.pic       = {\draw[thin] (-0.11,-0.12) -- (0.01,0.12)
                                   (-0.01,-0.12) -- (0.11,0.12);},
  strip/.pic = {
    \draw (0,0) -- (0,3)  (3,0) -- (3,3);                 %
    \pic at (0,0.6) {id one}; \pic at (3,0.6) {id one};
    \draw[bdry] (0,0) -- (3,0)  (0,3) -- (3,3);          %
    \foreach \x in {0.15,0.4,...,2.9}
      \draw (\x,3) -- ++(0.15,0.15)  (\x,0) -- ++(-0.15,-0.15);
    \draw[defect] (0,1.2) -- (3,1.2);
    \node[anchor=north] at (2.65,3)   {$b$};
    \node[anchor=south] at (2.65,1.2) {$a$};
    \node[anchor=south] at (2.65,0)   {$c$};
    \draw[very thin, gray] (-0.5,0) -- (0,0)  (-0.5,1.2) -- (0,1.2);
    \draw[dim] (-0.38,0) -- node[midway,left] {$\eta$} (-0.38,1.2);
    \draw[dim] (0,-0.45) -- node[midway,dim label] {$R$} (3,-0.45);
    \draw[dim] (3.4,0)   -- node[midway,dim label] {$L$} (3.4,3);
    \draw (3.2,3.65) -- (3.2,3.25) -- (3.6,3.25);
    \node at (3.42,3.47) {$w$};
  },
}

\begin{figure}[tb]
\begin{subfigure}[t]{.3\textwidth}
  \centering
  \begin{tikzpicture}[setup]
    \path (-0.9,-0.85) rectangle (3.75,3.75);              %
    \draw (0,0.32) -- (0,2.68)  (3,0.32) -- (3,2.68);       %
    \draw[bdry] (1.5,2.68) ellipse [x radius=1.5, y radius=0.32];
    \draw[bdry,hidden] (3,0.32) arc [start angle=0, end angle=180, x radius=1.5, y radius=0.32];
    \draw[bdry]        (0,0.32) arc [start angle=180, end angle=360, x radius=1.5, y radius=0.32];
    \draw[defect back] (3,1.5) arc [start angle=0, end angle=180, x radius=1.5, y radius=0.32];
    \draw[defect]      (0,1.5) arc [start angle=180, end angle=360, x radius=1.5, y radius=0.32];
    \node[right] at (3.05,2.68) {$b$};
    \node[right] at (3.05,1.5)  {$a$};
    \node[right] at (3.05,0.32) {$c$};
    \draw[dim] (1.5,0.07) ++(215:1.5cm and 0.32cm)
               arc [start angle=215, end angle=325, x radius=1.5, y radius=0.32];
    \node[below] at (1.5,-0.27) {$R$};
  \end{tikzpicture}
  \caption{The defect system.}
  \label{fig:strip-set-up:a}
\end{subfigure}\hfill
\begin{subfigure}[t]{.3\textwidth}
  \centering
  \begin{tikzpicture}[setup]
    \path (-0.9,-0.85) rectangle (3.75,3.75);
    \pic {strip};
    \draw[slice] (0,2.1) -- (3,2.1);
    \draw[time arrow] (1.5,1.8) -- (1.5,2.45);
  \end{tikzpicture}
  \caption{$\langle\!\langle\, b\, |\, e^{-L H(R)}\, \defop(R,\lambda)\,|\, c\, \rangle\!\rangle$}
  \label{fig:strip-set-up:b}
\end{subfigure}\hfill
\begin{subfigure}[t]{.3\textwidth}
  \centering
  \begin{tikzpicture}[setup]
    \path (-0.9,-0.85) rectangle (3.75,3.75);
    \pic {strip};
    \draw[slice] (1.05,0) -- (1.05,3);
    \draw[time arrow] (0.75,2.25) -- (1.5,2.25);
  \end{tikzpicture}
  \caption{$\tr_{\cH_{bc}}\big( e^{-R H^{bc}_D(L,\lambda)}\,\big)$}
  \label{fig:strip-set-up:c}
\end{subfigure}
\caption{
  The defect system, and the strip partition function calculated two ways, as (b) the expectation value of the defect operator in boundary states and (c) as defined by a strip defect Hamiltonian.
  In (b) and (c) the strip is $0\le \mathrm{Im}(w)\le L$ with $w\sim w+R$, and the defect is at $\mathrm{Im}(w)=\eta$.
}
\label{fig:strip-set-up}
\end{figure}
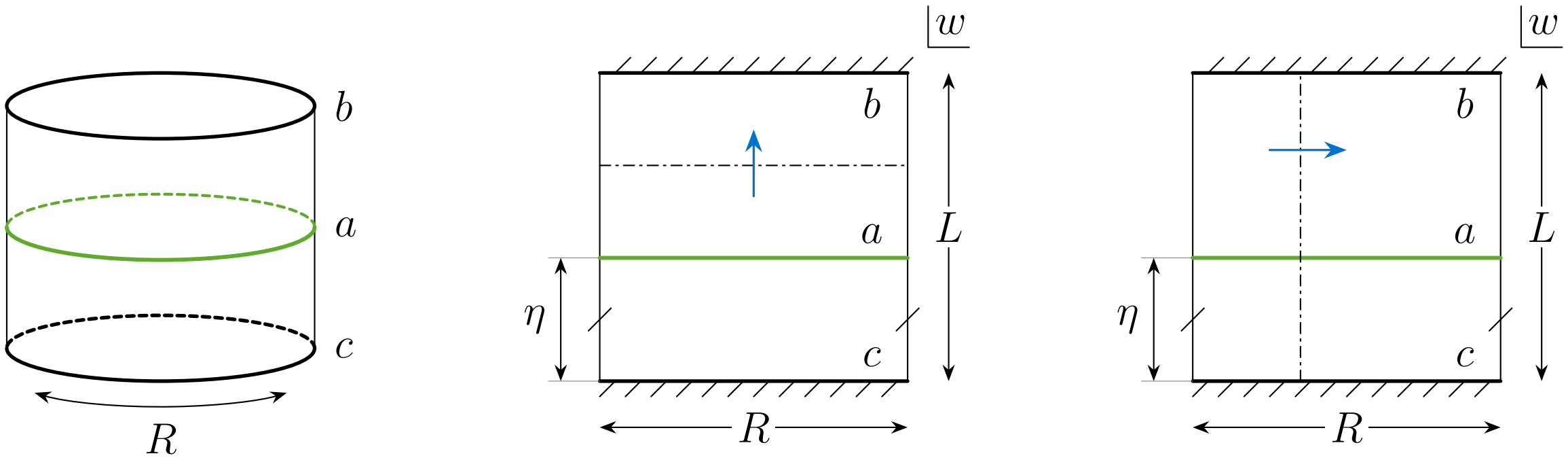

While we defined the defect as an operator along the constant time slice of a cylinder, rather than taking the trace to obtain the torus partition function, we can instead place conformal boundary conditions on the two ends of the cylinder to obtain the partition function on a strip, as in Figure \ref{fig:strip-set-up} where we have placed a single topological defect of type $a$ on a strip with conformal boundary conditions of types $b$ and $c$.
Since the defect is translation-invariant, it can be moved to the boundary so that the system is equivalent to the purely boundary system with boundary conditions $b$ and $a\times c$.
Perturbing the defect $a$ is equivalent to perturbing the boundary condition $a\times c$. 

\subsection{TCSA on the strip as a tool to investigate circular defects}\label{sec:TCSA}

The truncated conformal space approach (TCSA) is a numerical method to investigate many aspects of perturbed conformal field theories. In its simplest form, one truncates the Hilbert space of the unperturbed theory to the finite-dimensional subspace with energy less than a particular number $N$ and diagonalises the Hamiltonian (which is now a matrix) and obtains the spectrum of the perturbed theory as a function of the coupling constant
-- 
for the system on a cylinder, it was introduced in \cite{Yurov:1989yu} and extended to the strip in \cite{Dorey:1997yg}. 
It can be used to investigate boundary and defect flows in other ways as well eg \cite{Takacs:2011aa}, but we will not use those here. 
The number $N$ acts as a UV cut-off, removing any UV divergences, but also introducing a cut-off dependence in any finite quantities, most notably the energy gaps are rescaled and the coupling constant renormalised  \cite{Watts:2011cr,Elias-Miro:2017tup} -- but these effects are typically rather small if $h<\frac12$, and we will not attempt to correct for them since the qualitative behaviour, in particular the defect content in the IR limit, is easily determined even with these cut-off dependent effects.

We would like to know the IR nature of a perturbed defect, and whether we can determine it from the spectrum of the Hamiltonian for the perturbed defect in some system. The simplest systems we can investigate using TCSA have a single defect labelled $a$ lying along a time-like line along a cylinder (Figure \ref{fig:defect-set-up:c}), or a strip with conformal boundary conditions $b$ and $c$ on the edges (Figure \ref{fig:strip-set-up:c}).

\newcommand{\rl}{{L}}

In the cases of a cylinder of circumference $\rl$ and a strip of width $\rl$, the unperturbed Hamiltonians are, respectively,
\begin{align}
    \frac{\rl}{2\pi} H^{\text{cyl}}_0 = L_0 + \bar L_0 - c/12
    \;,\;\;\;\;
    \frac{\rl}{\pi}
    H^{\text{strip}}_0 = L_0 - c/24
    \;.
\end{align}
The spectrum of the conformal Hamiltonian in these two cases is determined by the defect Hilbert space and encoded in the partition function. 
For a diagonal modular invariant CFT with a single topological defect of type $a$, the 
partition function $Z^{cyl}(a)$ on the cylinder and the partition function $Z^{\rm strip}_{bc}(a)$ on a strip  with boundary conditions $b$ and $c$, are 
\begin{align}
    Z^{cyl}(a)
    = \sum_{ij} N_{ja}{}^i\, 
    \chi_i(q) \overline{\chi_j(q)}
    \;,\;\;
    Z^{\rm strip}_{bc}(a)
    = \sum_{id} N_{ac}{}^dN_{bd}{}^i\, 
    \chi_i(q) 
    \;.
    \label{eq:znas}
\end{align}
While the boundary system might be thought to introduce extra complications, there are clear advantages for our purposes in that there are typically far fewer terms in the strip case than the cylinder, and the identification of $a$ from the spectrum is far simpler. 
If on the strip the number of states $n$ in the truncated system grows as some function
$n(N) %
$ 
in terms of the truncation level $N$, %
then for the cylinder it grows  roughly as $n(N)^2$.
    Thus
there are clear numerical advantages in using the strip - for example, for the Lee-Yang model and $N=26$, there are 28173 spin-zero\footnote{The smallest sector in which TCSA can be used.} states on the cylinder without a defect but only 504 states on the strip with $a=(1,2)$ and $b=c=(1,1)$.
As a consequence, all our TCSA calculations will use the appropriate system on a strip.   

The Hamiltonian for the defect system on a strip is simply given by the addition of the perturbation at the position of the defect: if the defect is at position Im($w$)=$\eta$, the Hamiltonian is given, after the map $w\mapsto z = \exp(\pi w/L)$, by 
\begin{align}
    \frac{\rl}\pi H^{\text{strip}}
    &= 
    (L_0 - c/24) \minusnotplus
     (\mu (\rl/\pi)^{1-h})\,z^h \phi(z)
     \nonumber\\
   &= 
    (L_0 - c/24) \minusnotplus
     (\lambda/ \pi^{y})\,z^h \phi(z)
   \label{eq:strip-hamiltonian}
   \\
   &= 
    (L_0 - c/24) \minusnotplus
     (\ell/ \pi)^y\,z^h \phi(z)
   \:,\nonumber
\end{align}
where $z=\exp(i \pi \eta/L)$,
$\lambda = \mu L^y$ is a dimensionless parameter and $\ell = \lambda^{1/y}$ is a `dimensionless system size'. (On the strip the only length that enters the Hamiltonian is the width $L$, so here $\lambda$ is defined with $L$ in place of the length $R$ used in \eqref{eq:lambdadef}.)
Note that from here onwards we shall refer to the dimensionless combination $(L/\pi)H^{\rm strip}$ as the Hamiltonian.

The perturbed Hamiltonian does not necessarily have a conformal spectrum, even in the IR, because of the generation of the finite energy density, but we can identify a defect multiplied by a finite free energy density by the tower of states with energy gaps given by the conformal values, above the ground state,
 as we shall see in the next section when we consider the Lee-Yang model.

\section{The Lee-Yang model}\label{sec:LY}

The simplest system we consider is the Lee-Yang model. 
This is the Virasoro minimal model $M(2,5)$ of central charge $c=-22/5$. There are two irreducible representations of the Virasoro vertex operator algebra, namely $\mathbf{1}$ of lowest weight $h_{\mathbf{1}}=0$ and $\tau$ of lowest weight $h_\tau = -\frac15$. 
        The fusion rule is $\tau \times \tau = \mathbf{1} \plus \tau$.

The elementary topological defects are labelled by elements of  $\mathcal{I} = \{ \mathbf{1}, \tau \}$. 
The defect $D_\mathbf{1}\equiv 1$ is the identity defect and has no chiral perturbations;  the defect $D_\tau$ has a unique chiral perturbation $D_\tau(\lambda)$ by a field of dimensions $(-1/5,0)$, in other words by a field $\phi=\phi_\tau$ in the representation $x=\tau$.

The elementary conformal boundary conditions $B_x$ for the Lee-Yang model are also labelled by elements of $x\in\mathcal{I}$, and there is a unique perturbed elementary boundary condition, $B_\tau(\lambda)$.
The RG flows for the defect $D_\tau(\lambda)$ on a circle have been considered in \cite{Bajnok:2013waa}, but they are equivalent to the boundary RG flows of the boundary $B_\tau(\lambda)$ obtained by the fusion of $D_\tau(\lambda) * B_{\mathbf{1}}$. The boundary flows were first looked at in the original boundary TCSA paper, \cite{Dorey:1997yg} but only for real values of the coupling $\lambda$. Here we extend this to general complex values of $\lambda$. Fusion was also used in \cite{Bajnok:2007jg} to solve integrable defects in the massive Lee-Yang model, together with the TBA for their ground state energy.

We note here the non-trivial fusion rules of the undeformed defects and boundary conditions:
\begin{align}
    D_\tau \times D_\tau = 1 + D_\tau\;,\;\;
    D_\tau \times B_\mathbf{1} = B_\tau\;,\;\;
    D_\tau \times B_\tau = B_\mathbf{1} + B_\tau\;.
    \label{eq:LYfusions}
\end{align}

\subsection{Properties of the Lee-Yang model from TCSA}

\label{sec:LY_properties}

In this section we give the evidence for the asymptotic properties of $D_\tau(\lambda)$ that can be seen using the numerical TCSA approach. We will then derive these in the following two sections from the fusion relation for the perturbed defect operator, with a few modest assumptions.

As noted before, we need to fix the normalisation of the field $\phi$. The generic form of the OPE of the field $\phi$ on the defect $D_\tau$ is (with the defect placed along the real line and the positions $x$ and $y$ real numbers)
\begin{align}
    \phi(x)\,\phi(y) = 
    c_{\phi\phi}^{\mathbf 1} \,(x-y)^{2/5}
    + c_{\phi\phi}^\phi \,\phi(y)\, (x-y)^{1/5} + \ldots\;\;\;,\; x>y \;.
\end{align}
There are various conventions in use: $c_{\phi\phi}^1=1$, which has the consequence that $c_{\phi\phi}^\phi$ is purely imaginary, or $c_{\phi\phi}^1 = -1$, (used in \cite{Dorey:1997yg}) in which case $c_{\phi\phi}^\phi$ is real.
Our starting point is the TFT set of conventions from \cite{Fuchs:2004xi} where the structure constants are expressed in terms of the fusing and braiding matrices. For numerical work such as TCSA, one also needs a convention for the fusing and braiding matrices, which we take from \cite{Runkel:1998he} with the notation 
\begin{equation}
    \F{jkl}{i}{pq}
    ~=~
    \mathrm{F}_{pq}\big[ \begin{smallmatrix} j & k \\ i & l \end{smallmatrix} \big] \ .
\end{equation}
In this convention, 
\begin{align}
    c_{\phi\phi}^\mathbf{1} &= 
    \F{\tau\tau\tau}{\tau}{\tau 1}
    = 
    {
    \tfrac{\Gamma(4/5) \Gamma(-1/5)}{\Gamma(1/5)\Gamma(2/5)}
    }
= -0.6655..
\;,\;\;\;\;
    &c_{\phi\phi}^\phi = 
    \F{\tau\tau\tau}{\tau}{\tau\tau}
    = \tfrac{1 + \sqrt 5}2
    = 1.618..
\;,
\label{eq:LYcc-conventions}
\end{align}
For many other models, the normalisation of the fields
$\phi^{a \leftarrow b}$ and hence the
TFT structure constants need adjusting by extra factors $\eta^{ab}$ \cite{Runkel:2007wd} to lead to nice fusion relations, but for the Lee-Yang model this factor is 1.
Note that the conventions \eqref{eq:LYcc-conventions} differ from those in \cite{Dorey:1997yg} where $c_{\phi\phi}^\phi$ is real and negative, but the definition of the Hamiltonian in
\cite{Dorey:1997yg} also differs by a sign from 
\eqref{eq:strip-hamiltonian}, so the plots of the spectrum against coupling constant end up the same (up to a rescaling).

\begin{figure}[tb]
\begin{subfigure}{.5\textwidth}
    \centering
\includegraphics[width=.9\linewidth]{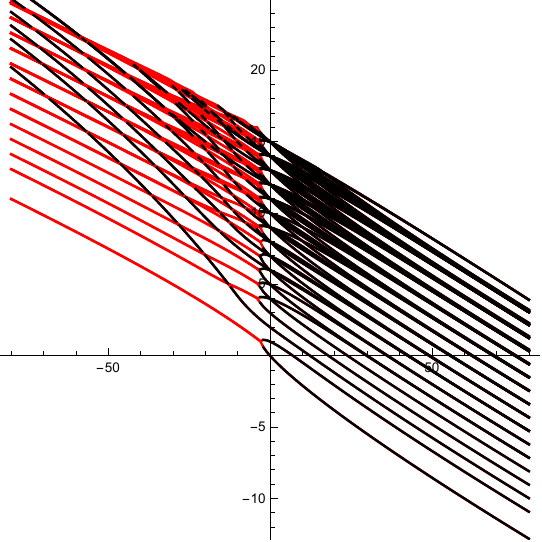}
\caption{The real parts.
}
    \label{fig:LYplot1a}
\end{subfigure}%
\begin{subfigure}{.5\textwidth}
    \centering
\includegraphics[width=.9\linewidth]{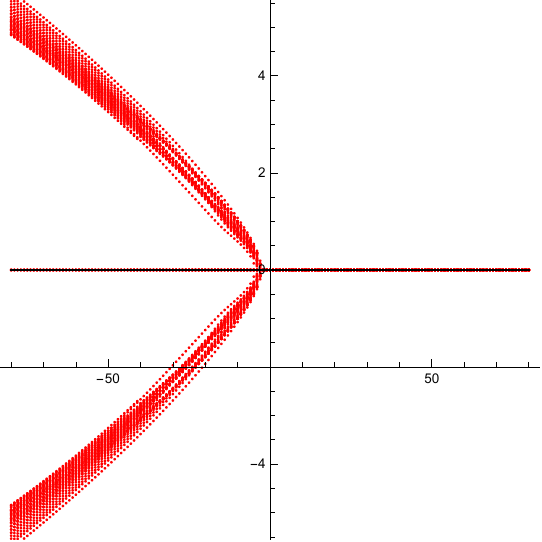}
\caption{The imaginary parts.
}
    \label{fig:LYplot1b}
\end{subfigure}
    \caption{The real and imaginary parts of the first 77 eigenvalues of the Hamiltonian \eqref{eq:strip-hamiltonian} on the strip with $(1,1)$ boundary conditions, plotted against $\lambda$. The purely real eigenvalues are shown in black, complex eigenvalues in red. TCSA truncated at level 26, 504 states.}
    \label{fig:YLplots1}
\end{figure}

In Figure 
\ref{fig:YLplots1} we give the spectrum of the TCSA Hamiltonian for real values of $\lambda$ for the two equivalent systems of the defect $D_\tau(\lambda)$ on the strip with boundary conditions $B_{\mathbf{1}}$ on the two edges, and the purely boundary system with boundary conditions $B_{\mathbf{1}}$ on one edge and $B_\tau(\lambda)$ on the other.\footnote{The structure constant for the action of the perturbing field $\phi$ on the  highest weight state $\psi$ of the relevant Hilbert space in these two cases is $C_{\phi\psi}^\psi = 1$.
} In these plots, real eigenvalues are in black and complex pairs of eigenvalues in red. From now on we shall drop the identification with boundary flows and just refer to the system from the defect point of view.

The TCSA data presented in Figure \ref{fig:LYplot1a} allows us to determine not only the defect content of $\DIR$, for positive and negative $\lambda$, but also the numerical values of $f_i$ in these two cases. 

The constituent defects can be identified 
from the towers of states in the spectrum
using equation 
\eqref{eq:znas}.
We take the system to be a defect on the strip with identity boundary conditions on the two sides, so that a defect of type $a$ gives a contribution to the spectrum of 
\begin{align}
      Z^{\rm strip}_{11}(a)
    = \sum_{id} N_{a1}{}^dN_{1d}{}^i\,\chi_i(q)
    = \chi_a(q) \,
\end{align}
The characters of the representations $\mathbf{1}$ and $\tau$ are        
\begin{equation}
\begin{split}
\chi_1(q) &= q^{11/60}(
    1 + q^2 + q^3 + q^4 + q^5 + 2 q^6 + 2 q^7  + 3 q^8+ 3 q^9 + 4 q^{10}
    + \ldots)
\;,\\
    \chi_\tau(q) 
& = q^{-1/60}(
    1 + q + q^2 + q^3 + 2 q^4 + 2 q^5 + 3 q^6 + 3 q^7 + 4 q^8+ 5 q^9 + 6 q^{10}
    + \ldots)
    \;.
\end{split}
\end{equation}

For large positive $\lambda$, the eigenvalues are all real and rearrange from the character $\chi_\tau$ at $\lambda=0$ into a tower of states with the multiplicities of the $1$ representation stacked over a ground state with a real negative free energy density.

For large negative $\lambda$, eigenvalues with smallest real part are complex and make a tower of states in the representation $\mathbf{1}$ with complex conjugate free energies. There is also a subleading set of real eigenvalues, again in the representation $\mathbf{1}$, with a larger free energy.

\begin{figure}[tb]
\begin{subfigure}{.5\textwidth}
    \centering
\includegraphics[width=.9\linewidth]{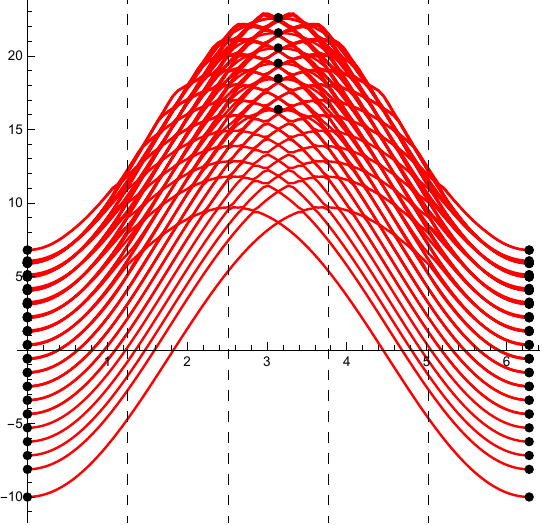}
\caption{The real parts.
}
    \label{fig:LYplot2a}
\end{subfigure}%
\begin{subfigure}{.5\textwidth}
    \centering
\includegraphics[width=.9\linewidth]{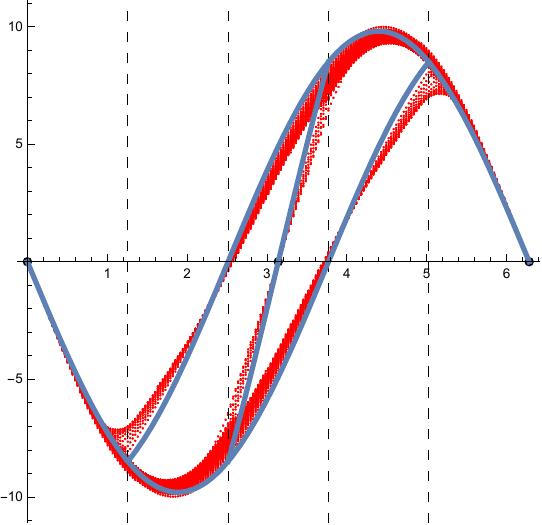}
\caption{The imaginary parts.
}
    \label{fig:LYplot2b}
\end{subfigure}
    \caption{
The real and imaginary parts of the first 97 eigenvalues of the Hamiltonian \eqref{eq:strip-hamiltonian} in the strip with $(1,1)$ boundary conditions, plotted against arg($\lambda)$ for $|\lambda|=60
    $. The  purely real eigenvalues are shown in black, complex eigenvalues in red. TCSA truncated at level 26, 504 states.
    Also shown in blue in (b) are the imaginary parts of the exponents in $F^{\rm leading}$ and \eqref{eq:fasymp}, and the dashed lines are at $\arg(\lambda)=2n\pi/5$ for $n=1,2,3,4$ indicating the locations of the Stokes rays at which the IR spectrum is discontinuous.}
    \label{fig:YLplots2}
\end{figure}

The identification of the leading and subleading IR defects is clear for real $\lambda$, but we would like to know the behaviour for all $\lambda$. To investigate this, we have picked a suitable value of $|\lambda|=60$ where we believe the TCSA system accurately shows the IR behaviour, and plotted the real and imaginary parts of the spectrum against $\theta=\arg(\lambda)$ in Figure \ref{fig:YLplots2}.

\begin{figure}[tb]
    \centering
    \includegraphics[width=0.5\linewidth]{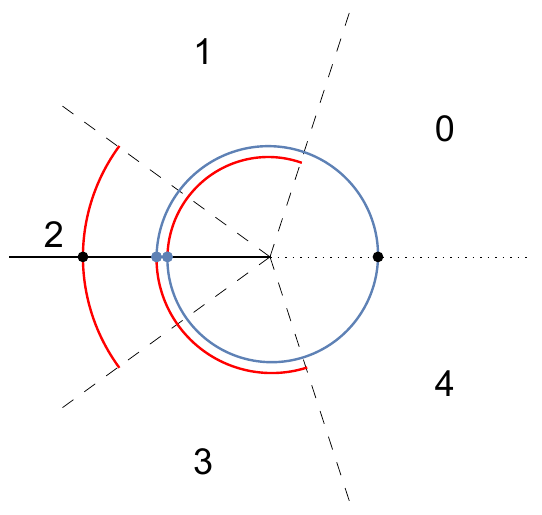}
    \caption{Sketch of Lee-Yang leading and subleading asymptotic defect structure. The solid line indicates the anti-Stokes ray, the dashed lines the Stokes rays, the sectors between these rays are labelled 0 to 4 according to \eqref{eq:LYasympansatz}. There are $1,2,3,2,1$ defects of type $D_\mathbf{1}$ in the full asymptotic expansion of $D_\tau(\lambda)$ in the sectors labelled $0,1,2,3,4$ respectively. The absolute values of $f_i^n$ for the leading terms shown as blue lines, and for the subleading terms as red lines. There is one leading term for all $\theta$ except the anti-Stokes ray, $\theta=-\pi$, where there are two (indicated by two blue dots).
    The places where the resulting spectrum is real are shown as black dots.
    }
    \label{fig:YLsummary}
\end{figure}

From this plot we can see that the complex conjugate eigenvalues for negative $\lambda$ actually arise from a ground-state crossover as arg($\lambda$) is varied. We also see in Figure \ref{fig:LYplot2b} that the imaginary parts are concentrated near 3 lines each representing an asymptotic defect; correspondingly, we see one, two and three towers of states in the identity representation in Figure \ref{fig:LYplot2a}. Altogether, the spectrum appears to consist variously of 1, 2 and 3 distinct identity defects with different ground state energies in different regions of arg($\lambda$). 
From this we deduce the location of an anti-Stokes ray on the negative real axis where the ground-state crossover occurs and Stokes rays at approximate locations $\arg(\lambda)=2n \pi/5$ for $n=1,2,3,4$.
We summarise the situation in Figure \ref{fig:YLsummary} where we divide the complex plane into five sectors, and indicate the positions of the Stokes and anti-Stokes rays together with the number $M_n$ of identity defects (leading and subleading) in each sector.

The aim of this paper is first of all to show that one can deduce fusion relations between the deformed defects, and secondly that with a few very natural assumptions, these fusion relations allow one to determine the leading defects and subleading defect structure. 

For the Lee-Yang model, the fusion structure has been known for a long time, see eg \cite{Bazhanov:1994ft}, and it was derived from purely CFT considerations in \cite{Runkel:2007wd}. The result is the very well-known relation

\begin{equation}
{\cal D}_\tau(\,\lambda e^{2\pi i/5}\,)
{\cal D}_\tau(\,\lambda e^{-2\pi i/5}\,)
= 1 + {\cal D}_\tau(\,\lambda\,)
\;.
\label{eq:LY-fun-rel}
\end{equation}
We now discuss how to solve for the asymptotic behaviour of $D_\tau(\lambda)$ from $\eqref{eq:LY-fun-rel}$.

\subsection{Solving for the leading asymptotic behaviour of \texorpdfstring{$D_\tau(\lambda)$}{D\_tau(lambda)}}
\label{sec:LY-leading}

The assumptions we make are that
\begin{assumption}\label{ass:LY1}
For the Lee-Yang defect $D_\tau(\lambda)$
\begin{enumerate}
\item There is only a single Anti-Stokes ray, which lies along the negative real axis, and for all other values of $\arg(\lambda)$, \eqref{eq:f02} holds, that is for all $\lambda=r e^{i\theta}$ with $\theta=\arg(\lambda)$ in the range $|\theta|<\pi$,
\begin{align}
    {\cal D}_\tau(r e^{i\theta}) \sim_{r\to\infty} 
    \exp({-f r^{5/6} e^{5i\theta/6} })\,{\cal D}_{\ir} 
    \;,\;\; -\pi<\theta<\pi
\label{eq:LYf02b}
\end{align}
\item The constant $f$ in \eqref{eq:LYf02b} is real and negative.
\end{enumerate}
\end{assumption}
In this case, since there is only a single defect and the leading term \eqref{eq:LYf02b} 
is expected to hold in the whole complex plane, and under the assumption that $f$ is negative, we can easily find the leading term in the right hand side of the fusion relation for the different values of $\theta=\arg(\lambda)$:
\begin{equation}
{\cal D}_\tau(\,\lambda e^{2\pi i/5}\,)
{\cal D}_\tau(\,\lambda e^{-2\pi i/5}\,)
\sim
\begin{cases}
    1 & 3\pi/5<\theta<\pi
    \\
e^{-f \lambda^{5/6} } {\cal D}_{\ir}
    & -3\pi/5 < \theta< 3 \pi/5
    \\
    1 & -\pi<\theta<-3\pi/5
\end{cases}
\;.
\label{eq:LY-fun-rel2}
\end{equation}
We can now check for which defects $\DIR$ this holds, if any.
We start with the ansatz
\begin{align}
    \DIR = m_\mathbf{1} D_{\mathbf{1}} + m_\tau D_{\tau}\;.
\end{align}
We can fix the integers $m_1$ and $m_\tau$ easily by choosing some fixed value of $\theta$, eg $\theta=4\pi/5$, for which the right-hand side of 
\eqref{eq:LY-fun-rel2} is $1\equiv D_{\mathbf{1}}$, and, using the fusion relations \eqref{eq:LYfusions}, we 
find that we must have $m_\mathbf{1}=1$ and $m_\tau=0$. Since the exponents add up under fusion, checking \eqref{eq:LY-fun-rel2} now just boils down to checking that the function
\begin{align}
    F(\theta) 
    = \exp( 5 i \theta/6 )
    \;,\;\; 
    -\pi<\theta<\pi\;,
    \qquad F(\theta+2\pi)=F(\theta)\;,
\end{align}
which gives the exponent $-f r^{5/6}F(\theta)$ in \eqref{eq:LYf02b}, satisfies
\begin{align}
    F(\theta-2\pi/5) + F(\theta+2\pi/5) = 
    \begin{cases}
    0 & 3\pi/5<\theta<\pi
    \\
F(\theta)
    & -3\pi/5 < \theta< 3 \pi/5
    \\
    0 & -\pi<\theta<-3\pi/5
\end{cases}
\;,
\label{eq:LY-fun-rel3}
\end{align}
which it does.
Hence, under the assumptions \ref{ass:LY1}, we have shown that the IR endpoint of the Lee-Yang defect flow is the identity defect everywhere in the complex $\lambda$ plane except (possibly) along the negative real axis.

We can complete the analysis by looking at the subleading terms which will then provide a solution along the negative real axis as well.

\subsection{Solving for the subleading asymptotic behaviour of \texorpdfstring{$D_\tau(\lambda)$}{D\_tau(lambda)}}
\label{sec:LY-subleading}

We now try to fix the subleading terms in the asymptotic expansion of $D_\tau(\lambda)$ in the form 
\eqref{eq:f0i} by requiring it to satisfy the fusion relation  \eqref{eq:LY-fun-rel} for all $\lambda$ except for a finite set of values of $\theta=\arg(\lambda)$ which we call Stokes rays. These are our assumptions.

\begin{assumption}\label{ass:LY2}
For the Lee-Yang defect $D_\tau(\lambda)$
\begin{enumerate}
\item There is  a finite set of Stokes rays on which the asymptotic expansion \eqref{eq:f0i} is not valid.
\item Away from the Stokes rays, and for $|\lambda|>0$, the asymptotic expansions \eqref{eq:f0i} are continuous with only a finite number of terms in the sum.
\item Away from the Stokes rays, and for $|\lambda|>0$, the asymptotic expansions satisfy \eqref{eq:LY-fun-rel} exactly.
\item For $|\theta|<2\pi/5$ only the leading term is present.

\end{enumerate}
\end{assumption}

Since there is only a finite set of values where the expansions are not valid, we can pick some valid value $\lambda_0 = r e^{i\theta_0}$ and an angle $0< \theta_0<2\pi/5$, and four more at equally spaced angles,
\begin{align}
\lambda_n = r e^{i \theta_n}
\;,\;\;\;\;
    \theta_n = \theta_0 + 2 n \pi/5\;,\;\; 0<n<5
    \;,
\end{align}
with $\theta_n$ taken in $(-\pi,\pi]$ in the exponents below, and expand in  $M_n$ and $N_n$ fundamental defects of type $D_\mathbf{1}$ and $D_\tau$ respectively:
\begin{align}
    {\cal D}_\tau^{\rm asymp}(\lambda_n)
    =
    \sum_{i=1}^{M_n} {\cal D}_\mathbf{1} 
    \exp(- f^n_i r^{5/6} e^{5 i\theta_n/6})
    + 
    \sum_{j=1}^{N_n} {\cal D}_\tau 
    \exp(- g^n_j r^{5/6} e^{5 i\theta_n/6})
    \;,
    \label{eq:LYasympansatz}
\end{align}
where $f_i^n$ and $g_j^n$ are constants but do not need to be real. We can now substitute these expressions
into the fusion relation \eqref{eq:LY-fun-rel}, replace every exponential by 1 (this is compatible with sums and products of exponentials, and nothing can cancel since all coefficients are non-negative), use the fusion relations \eqref{eq:LYfusions} and obtain ten coupled equations for the multiplicities $M_n$ and $N_n$: \begin{align}
    M_{n+1} M_{n-1} + N_{n+1}N_{n-1} = 1 + M_n
    \;,\;\;\;\;
    M_{n+1} N_{n-1} + N_{n+1}M_{n-1} + N_{n+1}N_{n-1}= N_n
    \;,
\label{eq:MNeqns}    
\end{align}
where $M_n$ and $N_n$ are non-negative integers and the indices are taken modulo 5, so $M_5 = M_0$ and $N_5 = N_0$.

There are  only two
classes of non-negative integer solutions of these equations%
: either $M_n=0,N_n=1$ for all $n$, or $N_n=0$ for all $n$ and $M_n$ are a cyclic permutation of $\{1,1,2,3,2\}$ (see Appendix \ref{app:sol} for a proof).
Since our analysis of the leading terms shows $M_n\geq 1$ for all $n$, we must choose the second solution.

We also know the form of the leading term, which is given in 
\eqref{eq:LYf02b}. 
Substituting this into \eqref{eq:LYasympansatz}, we get
\begin{align}
    {\cal D}_\tau^{\rm asymp}(\lambda_n)
    =
    {\cal D}_\mathbf{1}
    \,\left(\exp(-f r^{5/6} e^{5i\theta_n/6} ) 
    + 
    \sum_{i=2}^{M_n} 
    \exp(- f^n_i r^{5/6} e^{5 i\theta_n/6})
    \right)
    \;.
\end{align}
Now using our assumption that this satisfies the fusion relation \eqref{eq:LY-fun-rel} exactly, we find that there must be one extra term in ${\cal D}_\tau^{\rm asymp}(\lambda_1)$, and two extra terms in ${\cal D}_\tau^{\rm asymp}(\lambda_2)$ (so that $M_0=M_4=1, M_1=M_3=2$ and $M_2=3$) and that the form of the asymptotic solution is fixed to be
\begin{align}
     {\cal D}_\tau^{\rm asymp}(r e^{i\theta})
     = {\cal D}_{\mathbf{1}} F^{\rm asymp}(re^{i\theta})
     \;,
\end{align}
where 
\begin{align}
    F^{\rm asymp}(r e^{i\theta})
    = 
    F^{\rm leading}(r e^{i\theta})
    + F^{\rm subleading}(r e^{i\theta})
\;,\;\;\;\;
    F^{\rm leading}(r e^{i\theta}) = \exp(-f r^{\frac 56} e^{\frac{5i\theta}6})
\end{align}
and $F^{\rm subleading}$ is given by \eqref{eq:fasymp}:
\begin{align}
     \begin{array}{l|l|c}
     F^{\rm subleading} & \text{range of $\theta$} & \text{sector}\\\hline
     0
     & (0,\frac{2\pi}5) %
     & 0
     \\
     \exp(-f r^{\frac{5}{6}} e^{\frac{5i(\theta-2\pi)}6} )
     & (\frac{2\pi}5,\frac{4\pi}5) %
     & 1
     \\
     \exp(-f r^{\frac{5}{6}} e^{\frac{5i(\theta-2\pi)}6} )
      +
     \exp(\sqrt 3f  r^{\frac{5}{6}} e^{\frac{5i(\theta-\pi)}6} )
     & (\frac{4\pi}5,\pi) %
     & 2
     \\
     \exp(-f r^{\frac{5}{6}} e^{\frac{5i(\theta+2\pi)}6} )
       +
     \exp(\sqrt 3f  
     r^{\frac{5}{6}} e^{\frac{5i(\theta+\pi)}6} )
     &  (-\pi,-\frac{4\pi}5) %
     & 2
\\
     \exp(-f r^{\frac{5}{6}} e^{\frac{5i(\theta+2\pi)}6} )
     &  (-\frac{4\pi}5,-\frac{2\pi}5) %
     & 3
     \\
     0
     &  (-\frac{2\pi}5,0) %
     & 4
     \\
     \end{array}
\label{eq:fasymp}
\end{align}

The function $F^{\rm asymp}$ is discontinuous at the ``Stokes rays'' at $\theta= \pm 2\pi/5,\pm 4\pi/5$, but continuous elsewhere. On the Stokes rays, the expansion \eqref{eq:LYasympansatz} seems not to hold and we are unable to find any suitable expression in such a simple form.
On the other hand, the leading term is discontinuous at the anti-Stokes ray $\theta=-\pi$ but continuous elsewhere. As the full expression is continuous at $\theta=-\pi$, it provides the missing leading behaviour along the anti-Stokes ray along the negative real axis that we could not deduce in section 
\ref{sec:LY-leading}.
Figure~\ref{fig:YLplots2}(b) shows the imaginary parts of the exponents in $F^{\rm asymp}$ together with the corresponding TCSA results.

\subsection{Summary of results for the Lee-Yang model}

Subject to our assumptions \ref{ass:LY1} and \ref{ass:LY2}, we have found expressions for the leading asymptotic form of the perturbed defect for all values of $\arg(\lambda)$, and for the subleading asymptotic form for all values except $\arg(\lambda) = \pm 2\pi/5,\pm 4\pi/5$. 
These agree in all respects with the TCSA data presented in figures \ref{fig:YLplots1} and \ref{fig:YLplots2}.
These are summarised in Figure \ref{fig:YLsummary}. See the caption for more details. 
It is clear from this plot that the multiplicities $M_n$ in the sectors $0,1,2,3,4$ are $1,2,3,2,1$ respectively.

\begin{figure}[tb]\centering
    \centering
\includegraphics[width=.5\linewidth]{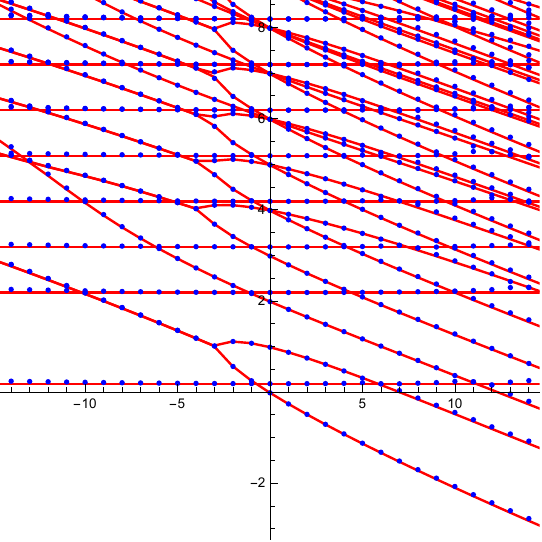}
    \caption{The first 20 eigenvalues  of the Hamiltonian corresponding to 
    $D_\tau(e^{2\pi i/5}\lambda)\times D_\tau(e^{-2\pi i/5}\lambda)$ (blue) and 
    $D_\tau(\lambda) \plus D_1$ (red) plotted against $\lambda$ for $\lambda$ real.
    TCSA for the double perturbation truncated to level 24 with 611 states.  }
    \label{fig:YLfusion}
\end{figure}

Finally, we note that it is possible to  check the fusion rules \eqref{eq:LY-fun-rel} directly 
using TCSA by calculating the spectrum for a strip with two perturbed defects inserted and comparing it with the system with an identity defect and with a single perturbed defect inserted. Technically, the spectrum of the system with boundary conditions $B_\mathbf{1}$ on both sides and two perturbed defects $D_\tau(\lambda_1)D_\tau(\lambda_2)$ is the same as that on the system with the two perturbed boundary conditions $B_\tau(\lambda_1)$ and $B_\tau(\lambda_2)$ and so can also be calculated using the methods of \cite{Dorey:1997yg}.
 The numerical results in Figure \ref{fig:YLfusion} indeed corroborate that the relation holds for all real $\lambda$.

\section{The fusion algebra of \CPTD s}
\label{sec:fusions}
Having demonstrated on the example of Lee-Yang theory how useful fusion relations for chirally deformed defects may be, we would like now to explain how one can calculate such fusions for a general RCFT. More precisely we will restrict ourselves to a class of  RCFTs that includes minimal models. The fusion operation was worked out in \cite{Runkel:2007wd}
and we review and extend it in \cite[Sec.\,2]{maths-paper} in the present notation. 

Let us consider an  RCFT whose chiral algebra irreducible representations are labelled by a finite set ${\cal I}$. We assume that the fusion rule 
\begin{equation}
    a\times b = \sum_{c \in {\cal I}}N_{ab}^{c} \,c \, , \qquad a,b \in {\cal I}
\end{equation}
is such that $N_{ab}^{c}\in\{0,1\}$. Moreover, we assume that all representations are self-conjugate and we have the charge conjugation modular invariant. In this case the elementary topological defects $D_{a}$ are in one-to-one correspondence with the irreducible representations $a\in{\cal I}$ and their construction was described in \cite{Petkova:2000ip,Fuchs:2002cm}. The TFT description underlying the fusion computation below is briefly recalled in \cite[Sec.\,2.1]{maths-paper}.
The fusion rule of the $D_a$ is 
\begin{equation}\label{top_fusion}
    D_{a}\times D_{b} =  \sum_{c \in {\cal I}}N_{ab}^{c} D_{c} \, .
\end{equation}

A general topological defect can be written as a superposition 
\begin{equation} \label{direct_sum_defect}
    D=\sum_{a\in {\cal I}}n_{a} D_{a}
\end{equation}
where $n_{a} \ge 0$ are integers giving the multiplicities of the irreducible defects. We can associate an internal vector space $V_{a}$ of dimension $n_{a}$ with each irreducible component\footnote{In string theory this internal space gives rise to Chan-Paton factors in string amplitudes. }.

We are interested in chiral defect fields transforming in a fixed irreducible representation $x\in {\cal I}$. In this case the  non-vanishing component fields  $\phi^{ a\leftarrow b}_{ij}$ are allowed only if $a\times b$ contains $x$. Under our assumptions on the fusion rule there is at most one such field for fixed $a,b,i,j$ up to normalisation. The field $\phi^{ a\leftarrow b}_{ij}$ is in \eqref{eq:phi_ab_ij_pic}
where we assume our defects are oriented and the orientation is marked by the arrow.

As discussed in Section \ref{subsec:space_of_pert}, 
the most general chiral perturbation of $D$ 
with fixed $x$ is described by the exponential 
\begin{equation} \label{defect_pert}
    {\rm exp}\left( R^{-y}\sum_{a, b \in {\cal I}} %
    \sum_{i=1}^{n_{a}}\sum_{j=1}^{n_{b}}h^{ij}_{ab} 
    \int\!\! ds\, \phi^{ a\leftarrow b}_{ij}(s)\right)
\end{equation}
where the defect line is parameterised by $s$ and $h^{ij}_{ab}$ are the dimensionless coupling constants. The latter 
 specify
 linear maps 
 \begin{equation} \label{hab}
     h_{ab}: V_{b} \to V_{a} \, 
 \end{equation}
and thus transform as matrices in the indices $i,j$ under the change of basis in $V_{a}$ and $V_{b}$.
 A perturbed defect is thus specified by 
 a pair $(V,h)$ where $V$ stands for  the collection of multiplicity spaces $V_{a}$ 
 and $h$ for  the collection of maps $h_{ab}$ between them.
 It is convenient to put the underlying topological defect into the notation as well. If the underlying topological defect is $X$ then the deformed defect is specified by a pair $(V_{X},h)$ with the irreducible components of $V_{X}$ denoted by $V_{X,a}$. 

For a given CFT and a fixed representation $x$ it is convenient to express all possible elementary defect-changing fields (couplings) in terms of a fusion quiver that is a directed graph whose set of vertices is  ${\cal I}$ and two vertices $a,b\in {\cal I}$ are connected by a pair of edges with  opposite orientations when $N_{ab}^{x}=1$, see \cite{schaumann2023fusionquivers} and \cite[Sec.\,2.3]{maths-paper}.

For example for  the Lee-Yang CFT which we considered in Section \ref{sec:LY} the irreducible representations are $\mathbf{1}$ and $\tau$ and the corresponding fusion quiver is 
depicted below 
        \begin{equation}\label{eq:LY-quiver}
            Q_\tau =
\raisebox{-.5\height}{\begin{tikzpicture}[>=latex]
\coordinate (A) at (0,0);
\coordinate (B) at (2,0);

\begin{scope}[very thick,decoration={
    markings,
    mark=at position 0.55 with {\arrow{>}}}
    ] 
\draw[cyan, very thick,postaction={decorate}] (A)  to[bend right] (B);
\draw[cyan, very thick,postaction={decorate}] (B)  to[bend right] (A);
\end{scope}
\begin{scope}[very thick,decoration={
    markings,
    mark=at position 0.8 with {\arrow{>}}}
    ] 
    \node (E2) at (1.9,0) {};
\draw[cyan, very thick,postaction={decorate}] (E2) to[out=-30, in=30, looseness=26] (E2);%
\end{scope}
\fill[black] (A)circle (2pt);
\fill[black] (B)circle (2pt);
\node at (A) [below=2pt] {$\mathbf{1}$} ;
\node at (B) [below=4pt] {$\tau$} ;
\end{tikzpicture}}
        \end{equation}

For a direct sum defect of the form (\ref{direct_sum_defect}) perturbed by defect fields in representation $x$ as in (\ref{defect_pert}) we can assign a representation of the corresponding fusion quiver. 
Namely each vertex labelled by $a\in{\cal I}$ is assigned the vector space $V_{a}$ of dimension $n_{a}$ and each directed edge $(a,b)$ is assigned the map $h_{ba}$ specified by the corresponding matrix of couplings $h_{ba}^{ij}$.

 Let us consider now two chirally deformed topological 
 defects $X, Y$ specified by $(V_{X},g)$ and $(V_{Y},h)$. We choose the defects to be circles placed on the standard bulk quantisation cylinder. Each defect gives rise to a 
 defect operator acting on the cylinder quantisation Hilbert space. We denote the corresponding operators as 
 ${\cal D}_{X}(g)$ and ${\cal D}_{Y}(h)$ and assume ${\cal D}_{Y}(h)$ is acting first.
 Since the perturbations are chiral the defects commute with the bulk Hamiltonian and thus can be fused (put on top of each other). 
 The resulting defect can again be represented by a pair 
 $(V_{Z},f)$ which we now describe in detail. 
The underlying topological defect is $Z=X\times Y$. The multiplicity spaces $V_{Z,a}$ are obtained by taking tensor products and using the fusion rule (\ref{top_fusion}) 
\begin{equation} \label{internal_s_f}
    V_{Z,c} = \bigoplus\limits_{a,b \in {\cal I}}N_{ab}^{\;c} V_{X,a}\otimes V_{Y,b} \, .
\end{equation}
The calculation giving the new coupling matrices acting between the spaces $V_{Z,a}$ uses the 
topological field theory formalism and has been performed in \cite[Sec.\,2.3]{maths-paper} (see also \cite{Runkel:2007wd}). 
Specialising to minimal models and using (\ref{internal_s_f}) the linear maps 
\begin{equation}
    f_{ab}:V_{Z,b} \to V_{Z,a}
\end{equation}
can be expressed as a sum 
\begin{equation}
    f_{ab}=\sum\limits_{c,d,c',d'} (f_{ab})_{cd}^{c'd'} \, , \qquad 
    (f_{ab})_{cd}^{c'd'}:V_{X,c} \otimes V_{Y,d} \to V_{X,c'} \otimes V_{Y,d'}
\end{equation}
where\footnote{In more general RCFTs the $F$-symbols in this formula are replaced by the inverse symbol $G$ with an appropriate permutation of the indices.} 
\begin{equation} \label{fusion_couplings}
  (f_{ab})_{cd}^{c'd'} = \delta_{d}^{d'} F_{c'b}^{(dcx)a} g_{c'c}\otimes 1_{V_{Y,d}} 
  + \delta_{c}^{c'} F^{(cdx)a}_{d'b} \frac{R^{(d'c)a}}{R^{(dc)b}}
  1_{V_{X,c}}\otimes h_{d' d} 
\end{equation}
and $F_{c'b}^{(dcx)a}$, $F_{d'b}^{(cdx)a}$ stand for the fusing matrices, and $R^{(d'c)a}$ for the braiding matrices. Formula (\ref{fusion_couplings}) is valid 
with a specific normalisation of the defect fields 
that is fixed by the following OPE 
\begin{equation}  \label{2pt_norm}
    \phi^{ d\leftarrow c}_{\ell k}(s) \phi^{ b\leftarrow a}_{ji}(0)
    = \delta_{c,b}\, \delta_{k,j} \sum_y F_{by}^{(xxa)d} s^{h_{y}-2h_{x}} \phi^{ d\leftarrow a}_{y;\,\ell i}(0) + \dots 
\end{equation}
where $\phi^{ d\leftarrow a}_{y;\,\ell i}$ is the defect field in the representation $y$ (for $y=x$ we drop the label), and the identity field of the $i$-th copy of $D_{a}$, that we denote as  $1^{a\leftarrow a}_{i}$,  appears with the coefficient 
\begin{equation}
\label{eq:4.12}
\delta_{d,a}\,\delta_{\ell,i}\, \delta_{c,b}\, \delta_{k,j}F_{b 1}^{(xxa)a}\, .
    \end{equation}
A particular instance of this normalisation is formula (\ref{eq:LYcc-conventions}) which we used to normalise the Lee-Yang defect field. 

In the rest of the paper we examine concrete models that are all $A$-series minimal models. We used the fusing and braiding matrices calculated in 
\cite{Runkel:1998he}
in a particular basis of chiral vertex operators. The choice of  (\ref{2pt_norm}) and of the fusing matrices 
is just a matter of convenience. Any other choice is related by an isomorphism. 

Formula (\ref{fusion_couplings}) gives us a concrete way to describe the fused defect in terms of its defect operator 
\begin{equation} \label{fgh}
      {\cal D}_{Z}(f)={\cal D}_{X}(g) {\cal D}_{Y}(h) \, . 
\end{equation}
Of particular interest to us are the situations when 
the defect operator ${\cal D}_Z(f)$ can be written as a  sum of 
defect operators corresponding to deformed topological defects with fewer numbers of components, which, for example,  may look like
\begin{equation}
{\cal D}_{Z}(f) = {\cal D}_{Z_{1}}(f_1) + {\cal D}_{Z_{2}}(f_2)
    \end{equation}
where the multiplicity spaces corresponding to $f_1$ and $f_2$ are taken out of the $Z_{a}$ spaces. Such a splitting may happen for a particular choice of the 
couplings $h_{d'd}$, $g_{c'c}$ when some of the resulting $f_{ab}$ couplings vanish in an appropriate choice of basis.
In this case we call the relation 
\begin{equation}
{\cal D}_{X}(g) {\cal D}_{Y}(h) = {\cal D}_{Z_1}(f_1) + {\cal D}_{Z_{2}}(f_2)
\end{equation}
a {\it fusion relation}. In the case of the Lee-Yang model the fusion relation given in (\ref{eq:LY-fun-rel}) involved only one type of deformed defect. More generally several types of deformed defects  can appear in one relation. When we have several such relations we can combine them   with the goal of having  relations involving a smaller subset of deformed defects. In  sections \ref{sec:Ising}, \ref{sec:examples}  we will illustrate this process in detail for several models and will use  fusion relations to derive the infrared fixed points for the corresponding RG flows. 

\section{General assumptions on the asymptotic behaviour}
\label{sec:gen_asympt}

As argued in \cite[Sec.\,2.5]{Ambrosino:2025pjj} a chiral defect that is simultaneously conformal must be necessarily topological.
Hence both the UV and IR endpoints\footnote{Assuming such end points exist.} of the renormalisation group flow  of a chirally deformed topological defect  are  topological.
While around the UV fixed point such a defect is given by a relevant or marginal perturbation, near the IR endpoint we expect it to be described by some combination of irrelevant perturbations, plus a contribution to the asymptotic free energy density of the defect. The latter can be thought of as perturbing the IR topological defect by the identity field. 

As discussed in the previous section a chirally deformed defect is specified by the underlying topological defect $X$ and a pair $(V, h)$ 
where $h$ is a matrix. Each entry of $h$ can be thought of as a coupling constant. The RG flow thus acts on a multi-dimensional space. 
All of the couplings have the same dimension. Hence, to fix an RG trajectory we can consider the coupling matrix of the form 
  $h=\lambda g$ where $g$ is a fixed numerical matrix and $\lambda$ is the sole flowing parameter.
  
 Let us consider a  chirally deformed defect specified by $(V,\lambda g)$ where the perturbing fields all have  weight $h_{\rm uv}$, $g$ is a fixed numerical matrix  and the coupling constant $\lambda \in \mathbb{C}$. 
As discussed in Section \ref{sec:physicalintro}, based on dimensional analysis we expect the leading asymptotic of the defect operator ${\cal D}_{X}(\lambda g)$ corresponding to $(V,\lambda g)$ to be of the form 
\be \label{leading_gen}
{\cal D}_{X}(\lambda g) \sim e^{-f\lambda^{\frac{1}{y}}}{\cal D}_{\ir}
\ee
where $y=1-h_{\rm uv}$ is the mass dimension (the renormalisation group eigenvalue) of the coupling,  $f$ is a constant, and ${\cal D}_{\ir}$ is the defect operator of the topological defect describing the IR fixed point (to lighten the notation in this section we drop the upper index $0$ which was used in Section \ref{sec:physicalintro} to label the leading topological defect in the asymptotic).

As we have seen in the Lee-Yang example and as we will see in the examples of sections \ref{sec:Ising} and \ref{sec:examples} the asymptotic behaviour of chirally perturbed defects displays a Stokes phenomenon in that it depends on the ray along which $\lambda$ is taken to infinity. This motivates the following general assumption for the one-coupling flows:
\begin{quote}
there are finitely many anti-Stokes rays, and between these rays the asymptotic behaviour is analytic in $\lambda^{\frac{1}{y}}$ and is of the form (\ref{leading_gen}) with a constant $f$. The constant $f$ and the topological defect $D_{\ir}$ may change discontinuously when the coupling crosses the anti-Stokes rays going from one Stokes sector to another.   
\end{quote}
As our derivation of the asymptotic behaviour of chirally deformed defects will depend on this assumption, let us spell it out  in full precision and full notation. We will need a function which maps an angle to a choice of representative,
\begin{equation}
    [ \,\cdot\, ] : \mathbb{R}/2 \pi \mathbb{Z} \to (-\pi,\pi] ~~,\quad
    \theta \mapsto [\theta] \ ,
\end{equation}
where $[\theta]$ is the unique representative of $\theta$ in the range $(-\pi,\pi]$. By abuse of notation, we also write
\begin{equation}
    [ \,\cdot\, ] : \mathbb{R} \to (-\pi,\pi] ~~,\quad
    \theta \mapsto [\theta] \ ,
\end{equation}
where now $[\theta]$ is unique in $(-\pi,\pi]$ such that $\theta = [\theta] \mod 2 \pi$. Note that the second map is the composition of the first map with the projection $\mathbb{R} \to \mathbb{R}/2 \pi \mathbb{Z}$.

\begin{assumption}[{cf.\ \cite[Def.\,3.9]{maths-paper}}]\label{ass:asymp}
Consider a chirally deformed defect $(V,\lambda g)$ with $\lambda = e^{i \theta} r$, $r>0$ and $\theta \in \mathbb{R}/2 \pi \mathbb{Z}$.
There is:
\begin{enumerate}
    \item A finite set $S_{(V,g)} \subset \mathbb{R}/2 \pi \mathbb{Z}$ (the angles of the anti-Stokes rays, and possibly additional exceptional angles; unless $1/y\in\mathbb{Z}$ it contains the angle at which the representative $[\theta]$ in \eqref{eq:defect-asymp} jumps).
    \item A function $\theta \mapsto f(\theta) \in \mathbb{C}$ defined for $\theta \notin S_{(V,g)}$ and constant away from the angles in $S_{(V,g)}$. (This is   the dimensionless asymptotic free energy density). 
    
    \item A function $\theta \mapsto D_{\ir}(\theta)$ defined for $\theta \notin S_{(V,g)}$, where each $ D_{\ir}(\theta)$ is a topological defect operator. The function $ D_{\ir}(\theta)$ is also constant in $\theta$ away from the angles in $S_{(V,g)}$. (This is the topological defect operator corresponding to the IR endpoint of the flow).
\end{enumerate}
Furthermore, in terms of this data:
\begin{itemize}
    \item The matrix elements of the defect operator ${\cal D}_{X}(\lambda g)$ are analytic in a neighbourhood of $\lambda=0$, and for each $\theta \notin S_{(V,g)}$, ${\cal D}_{X}(\lambda g)$ has an analytic continuation to some neighbourhood of the ray $\mathbb{R}_{\ge 0} \, e^{i \theta}$.
    \item 
For each $\theta \notin S_{(V,g)}$, the leading asymptotic behaviour of the defect operator is:
\begin{equation}\label{eq:defect-asymp}
{\cal D}_{X}(r e^{i \theta}  g) ~\underset{r\to\infty}{\sim}~  \exp( -f(\theta) \, e^{i\frac{[\theta]}{y}} r^{\frac{1}{y}} ) {\cal D}_{\ir}(\theta)\ .
\end{equation}
\end{itemize}
\end{assumption}

In particular, the IR endpoint of the renormalisation group flow of 
$D_{X}(\lambda g)$, as a function of the angle $\theta$, is the topological defect with operator ${\cal D}_{\ir}(\theta)$. The fixed choice of representative $[\theta]$ in \eqref{eq:defect-asymp} is necessary as $e^{i\frac{\theta}{y}}$ is not $2 \pi$-periodic, and hence not defined on $\mathbb{R}/2\pi \mathbb{Z}$, 
while the left hand side is. Other choices of fundamental range for $[\theta]$ are of course possible, and the function $f(\theta)$ would change accordingly so that the overall function $f(\theta) \, e^{i\frac{[\theta]}{y}}$ stays the same. The assumption on the analytic continuation along a ray is needed to be able to unambiguously define the $r\to\infty$ asymptotic of  ${\cal D}_{X}(e^{i \theta} r g)$.

Assumption~\ref{ass:asymp} is supported by numerical analysis using the truncated conformal space approach (TCSA) in A-series Virasoro minimal model CFTs, as we describe in more detail in the next section. This assumption generalises assumption~\ref{ass:LY1} for the Lee-Yang theory. One can also formulate a generalisation of assumption~\ref{ass:LY2} that  concerns the subleading terms and the Stokes rays.  We will discuss this in section~\ref{sec:E8_2} where we look at the subleading terms for the Ising model defects.  

 In the fusion relations we typically get defect operators with the coupling constant rescaled by a complex number multiplication.  From \eqref{eq:defect-asymp} we can read off how ${\cal D}_{\ir}(\theta)$ and $f(\theta)$ change. Namely, for $\nu e^{i \sigma} $ with $\nu>0$ we have
\begin{equation}
{\cal D}_{X}(r e^{i \theta}  \, \nu e^{i \sigma}  g) 
= {\cal D}_{X}(r \nu \, e^{i (\theta+\sigma)}  \, g) 
~\underset{r\to\infty}{\sim}~ {\cal D}_{\ir}(\theta+\sigma) \, \exp( -f(\theta+\sigma) \, e^{i\frac{[\theta+\sigma]}{y}} (r\nu)^{\frac{1}{y}} ) \ .
\end{equation}

Combining the ansatz \eqref{eq:defect-asymp} with the functional relations among the perturbed defect operators ${\cal D}_{X}(\lambda g)$ turns out to put strong constraints on the functions ${\cal D}_{\ir}(\theta)$ and $f(\theta)$.
In the companion paper \cite{maths-paper} we recast this idea in terms of an asymptotic semiring, and 
    in \cite[Thm.\,3.13]{maths-paper}
show (under the above assumptions)
that there is a semiring homomorphism from perturbed defect operators ${\cal D}_{X}(\lambda g)$ to this asymptotic semiring. As a consequence, the functional relations one finds among the defects then have to hold also in the asymptotic semiring.

\section{The Ising model}
\label{sec:Ising}

In this section we look at the Ising model defects perturbed by chiral $(1,2)$-fields. 
{It is easy to see that such
fields must be defect-changing fields, and so we are automatically obliged to consider perturbations of superpositions of defects}. 
In general, in an $M(p,q)$ minimal model with $p$-even there is a unique elementary defect ${ D}_{\frac{p}{2},\frac{q-1}{2}}$ that admits a chiral $(1,2)$-field. For $p$-odd, {a chiral $(1,2)$ field} has to be a defect changing field. 
The simplest unitary case of even $p$ is the tricritical Ising model (TIM), $M(4,5)$, which we consider in Section \ref{sec:TCIM}. For TIM the elementary defect ${ D}_{(2,2)}$ has a $(1,2)$ field. 

{Defect flows triggered by $(1,2)$ fields  are believed to be integrable on general grounds through the relation to $A_2^{(2)}$ \cite{Smirnov:1991uw,Fioravanti:1995cq}. In particular the $(1,2)$ flows in the Ising model and TIM are believed to be integrable, 
but the existing TBA descriptions in these two cases are in fact through their realisation in terms of different Lie algebras, namely $E_8$ and $E_7$ respectively - see sections \ref{sssec:Dorey-Lishman} and \ref{ssec:E7lishman}. }

\subsection{Fusion relations and the leading asymptotics}
\label{sec:ising}

For the Ising model we   use the standard notation $1=(1,1)$, $\sigma=(1,2)$, $\epsilon=(1,3)$  for the corresponding primaries.
A general topological defect 
\begin{equation}
{ D}=N_{1}{ D}_{1} + N_{\sigma}{ D}_{\sigma} + N_{\epsilon}{D}_{\epsilon}
    \end{equation}
perturbed by a $(1,2)$-field is described  by a representation for the quiver 
\begin{equation}
    \tikzIsingQuiver
\end{equation}
with vector spaces $V_{1}$, $V_{\sigma}$, $V_{\epsilon}$. 
 We will fix the order of the primaries as $\{1,\sigma,\epsilon\}$ 
 so that the dimension vector for the quiver representation is written as
 $(N_{1},N_{\sigma},N_{\epsilon})$.                                   

 The simplest (1,2)-perturbed defect is ${ D}_{1+\sigma}(\lambda)$
 which we label by the coupling $\lambda=h_{1\sigma}h_{\sigma 1}$  where we assume we fixed a basis in $V_{1}$ and $V_{\sigma}$. 
 We use 
 the normalisations for the elementary defect fields 
 specified in (\ref{2pt_norm}). 
 This pins down the elementary defect fields up to a sign  that is inessential for the asymptotic analysis and determining the IR fixed points, but is important in comparing to the TCSA numerical results. Using the procedure described in Section \ref{sec:fusions} we find the following fusion relations 
\begin{subequations}\label{Ising_rel_all}
\begin{align}
{\cal D}_{1+\sigma}(\zeta^{1/2}\lambda){\cal D}_{1+\sigma}(\zeta^{-1/2}\lambda) = {\cal D}_{1+\sigma}(\zeta^{-1/2}\lambda){\cal D}_{1+\sigma}(\zeta^{1/2}\lambda) &= {\cal D}_{1} + {\cal D}_{1+2\sigma+\epsilon}(\lambda) \, , 
 \label{Ising_rel1}
\\
{\cal D}_{1+\sigma}(\zeta^{5}\lambda){\cal D}_{1+\sigma}(\zeta^{-5}\lambda) = {\cal D}_{1+\sigma}(\zeta^{-5}\lambda){\cal D}_{1+\sigma}(\zeta^{5}\lambda) &=
{\cal D}_{1+\sigma}(\lambda) + {\cal D}_{1+\sigma+\epsilon}
(-\lambda) \, 
\label{Ising_rel4}
\\
{\cal D}_{1+\sigma}(\zeta^{3}\lambda){\cal D}_{1+\sigma}(\zeta^{-3}\lambda) = {\cal D}_{1+\sigma}(\zeta^{-3}\lambda){\cal D}_{1+\sigma}(\zeta^{3}\lambda) &=
{\cal D}_{1+\sigma}(-\lambda) + {\cal D}_{1+\sigma+\epsilon}
(\lambda) \, 
\label{Ising_rel4b}
\end{align}
\end{subequations}
where 
\be
\zeta=e^{i\frac{\pi}{8}} \, .
\ee
Note that \eqref{Ising_rel4} and \eqref{Ising_rel4b} are equivalent upon replacing $\lambda$ by $-\lambda = \zeta^8 \lambda$.

The above relations can be taken as definitions of the defect operators 
${\cal D}_{1+\sigma+\epsilon}(\lambda)$ and ${\cal D}_{1+2\sigma+\epsilon}(\lambda)$ which we are now going to describe.
Starting with ${\cal D}_{1+2\sigma+\epsilon}(\lambda)$ we first consider a defect ${ D}_{1+2\sigma+\epsilon}(T_1,T_\epsilon)$ specified by 
two rank 1 linear maps $T_{1}=h_{\sigma 1}h_{1 \sigma}$, $T_{\epsilon}=h_{\sigma \epsilon}h_{\epsilon \sigma}$. Such two maps are enough to specify the deformed defect because in defining a defect we only care about the (sequences of) maps that start and end in the same vector space. 
In the language of \cite[Rem.\,2.12]{maths-paper}, trace-equivalent quivers give the same defect operator.
For a particular basis choice, which is  explained in Appendix \ref{sec_Appendix_Ising}, we have 
\begin{equation} \label{1+2+1 defect}
    {\cal D}_{1+2\sigma+\epsilon}(\lambda) = {\cal D}_{1+2\sigma+\epsilon}(\lambda t_1,\lambda t_\epsilon)  \, , 
    \end{equation}
where
    \begin{equation} \label{t1teps}
    t_1=(2+\sqrt{2})\,\cos\!\left(\tfrac{\pi}{16}\right)
    \begin{pmatrix}
    1&0\\
    0&0
    \end{pmatrix}
    \, , \quad
    t_{\epsilon} = \frac{ \cos\left(\tfrac{\pi}{16}\right)}{(2a-1)\sqrt{2}} 
\begin{pmatrix}
1&-\sqrt{2(a-1)}\\
-\sqrt{2(a-1)}& 2(a-1)
\end{pmatrix}
    \, ,
\end{equation}
and 
\begin{equation}
    a=\sqrt{1+\frac{1}{\sqrt{2}}} 
    \ .
\end{equation}
Similarly we have
\begin{equation}
     {\cal D}_{1+\sigma+\epsilon}(\lambda) = {\cal D}_{1+\sigma+\epsilon}((1+a)\lambda ,\frac{\lambda }{a2^{3/2}}) 
\end{equation}
where the defect operator ${\cal D}_{1+\sigma+\epsilon}(\lambda_1,\lambda_2)$ 
is specified by $\lambda_1=h_{\sigma 1}h_{1\sigma}$ and  $\lambda_2=h_{\sigma \epsilon}h_{\epsilon\sigma}$.

Note that if one assumes that the defect operators 
${\cal D}_{1+\sigma}(\lambda)$ with different values of the coupling all commute between themselves then  within each pair of relations (\ref{Ising_rel1}), (\ref{Ising_rel4}) or (\ref{Ising_rel4b}) it suffices to choose one ordering of the two operators on the left hand side.   We do not however assume the commutativity and each  relation in  (\ref{Ising_rel1}), (\ref{Ising_rel4}) and (\ref{Ising_rel4b}) was derived independently. 

\begin{figure}[tb]
               \centering
               \includegraphics[width=0.6\linewidth]{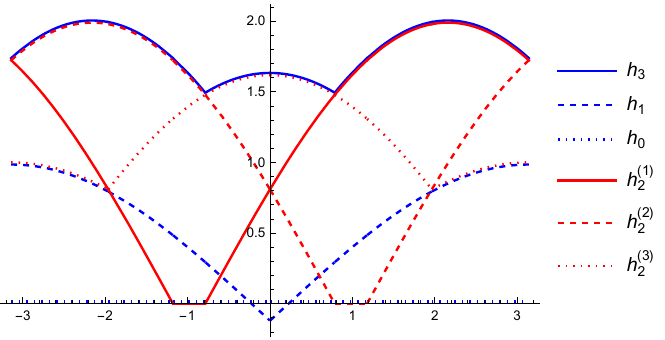}
               \caption{Real parts of the exponentials for the terms in the Ising model cubic relation  \eqref{Ising_rel_cubic} plotted on the interval $\theta\in(-\pi,\pi)$. The blue lines (solid, dashed and dotted) correspond to the exponentials in the left hand side while those in red -- to the right hand side. The top double line demonstrates that the leading exponentials are always balanced on both sides.}
               \label{fig:Ising_reals}
           \end{figure}

Studying the fusion of ${\cal D}_{1+\sigma}(\lambda)$ with ${\cal D}_{1+\sigma+\epsilon}(\lambda')$ we obtain another pair of relations
\begin{subequations}
\begin{align}
    {\cal D}_{1+\sigma}(\lambda){\cal D}_{1+\sigma+\epsilon}(\zeta^9 \lambda) &= {\cal D}_{1+\sigma+\epsilon}(\zeta^6 \lambda) + {\cal D}_{1+2\sigma+\epsilon}(\zeta^{-9/2}\lambda) \, ,
\label{Ising_rel5}
 \\ 
    {\cal D}_{1+\sigma}(\lambda){\cal D}_{1+\sigma+\epsilon}(\zeta^{-9} \lambda) &= {\cal D}_{1+\sigma+\epsilon}(\zeta^{-6} \lambda) + {\cal D}_{1+2\sigma+\epsilon}(\zeta^{9/2}\lambda) \, .
\label{Ising_rel6}
\end{align}
\end{subequations}
Combining (\ref{Ising_rel1}), (\ref{Ising_rel4b}) and (\ref{Ising_rel5}) 
we obtain a closed cubic relation on ${\cal D}_{1+\sigma}(\lambda)$
\begin{align}
   & {\cal D}_{1+\sigma}(\zeta^{-6}\lambda){\cal D}_{1+\sigma}(\lambda){\cal D}_{1+\sigma}(\zeta^6 \lambda)
   \,+\, 
   {\cal D}_{1+\sigma}(-\lambda) 
   \,+\, 
   {\cal D}_{1}\nonumber \\
    &=~ 
    {\cal D}_{1+\sigma}(\zeta^{-6}\lambda){\cal D}_{1+\sigma}(\zeta^{-5}\lambda) 
    \,+\,
    {\cal D}_{1+\sigma}(\zeta^{5}\lambda){\cal D}_{1+\sigma}(\zeta^6 \lambda) 
    \,+\,
    {\cal D}_{1+\sigma}(\zeta^{-3}\lambda){\cal D}_{1+\sigma}(\zeta^3 \lambda) \ .
\label{Ising_rel_cubic}
\end{align}
We next investigate the asymptotic behaviour of (\ref{Ising_rel_cubic}). 
The asymptotic ansatz for the defect operator, which we discussed in Section \ref{sec:physicalintro}, is 
\begin{equation} \label{asympt_Ising1}
    {\cal D}_{1+\sigma}(\lambda) \sim e^{-f\lambda^{8/15}} {\cal D}_{\ir} \, .
\end{equation}
The power is $1/(2y)$ with $y=15/16$, since $\lambda$ is quadratic in the couplings; accordingly $\ell=|\lambda|^{8/15}$ in the TCSA plots of this section.
We adopt a version of assumption \ref{ass:asymp} in which we assume a single anti-Stokes ray  on the negative real axis of the complex $\lambda$-plane. This assumption is supported by the TCSA numerics presented at the end of this section, and by matching the leading exponentials on both sides of 
     the cubic relation (\ref{Ising_rel_cubic}) that should be consistent for all phases of $\lambda$. 
     The numerical asymptotic factors are easy to work out. For example substituting (\ref{asympt_Ising1}) into the cubic term on the left hand side in 
(\ref{Ising_rel_cubic}) we obtain for $\lambda=r e^{i\theta}$
\begin{equation}
    {\cal D}_{1+\sigma}(\zeta^{-6}\lambda){\cal D}_{1+\sigma}(\lambda){\cal D}_{1+\sigma}(\zeta^6 \lambda) \sim {\cal D}_{\ir}^{3} 
    {\rm exp}\left(-fr^{8/15}(e^{i[\theta +\frac{3\pi}{4}]\frac{8}{15}} + e^{i[\theta -\frac{3\pi}{4}]\frac{8}{15}}+e^{i[\theta]\frac{8}{15}} )\right)
\end{equation}
where, as in assumption \ref{ass:asymp}, $[x]$ is the representative of $x$ modulo $2\pi$ in $(-\pi,\pi]$,
     and we assume none of $\lambda$, $\zeta^{6}\lambda$, $\zeta^{-6}\lambda$ are on the branch cut. The asymptotic order of terms depends on the real part of the exponential so we denote, for the cubic term,
     \begin{equation}
h_{3}(\theta)= {\rm Re}\left( e^{i[\theta +\frac{3\pi}{4}]\frac{8}{15}} + e^{i[\theta -\frac{3\pi}{4}]\frac{8}{15}}+e^{i[\theta]\frac{8}{15}}\right) \ .
         \end{equation}
         Similarly we introduce 
         \begin{eqnarray}
          &   h_{2}^{(1)}(\theta)= {\rm Re}\left( e^{i[\theta -\frac{3\pi}{4}]\frac{8}{15}} + e^{i[\theta -\frac{5\pi}{8}]\frac{8}{15}}\right)\, , \quad 
              h_{2}^{(2)}(\theta)= {\rm Re}\left( e^{i[\theta +\frac{3\pi}{4}]\frac{8}{15}} + e^{i[\theta +\frac{5\pi}{8}]\frac{8}{15}}\right)\, , \nonumber \\ 
           &    h_{2}^{(3)}(\theta)= {\rm Re}\left( e^{i[\theta -\frac{3\pi}{8}]\frac{8}{15}} + e^{i[\theta +\frac{3\pi}{8}]\frac{8}{15}}\right)
         \end{eqnarray}
     for the three quadratic terms on the right hand side in (\ref{Ising_rel_cubic}), and 
     \begin{equation}
h_{1}(\theta)={\rm Re}\left( e^{i[\theta +\pi]\frac{8}{15}} \right)\, , \qquad 
h_{0}(\theta)=0 
           \end{equation}
           for the two linear terms on the left hand side. 
           The plots of these six functions are depicted in Figure \ref{fig:Ising_reals}.
Taking $f$ real and negative (for $f>0$ the leading terms of \eqref{Ising_rel_cubic} would not balance), the dominant terms correspond to the maximum value of the 6 functions. On the plot we slightly shifted some of the functions to make it easier to see the coincident ones. We find that the cubic term 
always dominates on the left hand side of the equation while  on the right hand side the second quadratic term dominates for $-\pi<\theta<-\pi/4$, the third quadratic term dominates for $-\pi/4<\theta<\pi/4$ while the first quadratic dominates in the region 
$\pi/4<\theta<\pi$. 
Hence the leading exponentials are always the same on both sides of the cubic relation.
Matching the defect coefficients of the dominant terms in each region we obtain the relation 
\begin{equation}
    {\cal D}_{\ir}^{3}= {\cal D}_{\ir}^2
\end{equation}
that has a unique non-zero solution ${\cal D}_{\ir}={\cal D}_{1}$ -- the identity defect. This analysis covers all arguments of the coupling except for $\theta=\pm \pi/4$ and $\theta=\pi$. (While initially we excluded all points at which the rotated defects are on the branch cut we do not have to worry about the cases when the corresponding term is subdominant.)  We note that the dominant real part of the 6 exponentials is extended to a  continuous function on the entire $\theta$-circle. The imaginary part of the dominant exponentials has 3 isolated discontinuities which are located at exactly  the special points:
$\theta\in\{ \pi/4,-\pi/4, \pi\}$. 

To understand the behaviour at the special points we note that, as in the Lee-Yang example, the asymptotic behaviour of  ${\cal D}_{1+\sigma}(\lambda)$ in a small wedge near the branch cut: $\pi - \epsilon < \theta <   \pi + \epsilon $, can be obtained by combining the two limits: 
\begin{equation}
    {\cal D}_{1+\sigma}(e^{i(\pi + \epsilon)}|\lambda|) \sim {\cal D}_{1}\left[{\rm exp}\left(-te^{i(\frac{8\epsilon}{15}+\frac{7\pi}{15})}   \right) + {\rm exp}\left(-te^{i(\frac{8\epsilon}{15}-\frac{7\pi}{15})}   \right) \right]
\end{equation}
where $t=-fr^{8/15}\to \infty$. This gives 
\begin{equation} \label{Ising_cpair}
    {\cal D}_{1+\sigma}(-|\lambda|) \sim {\cal D}_{1}\left[{\rm exp}\left(-te^{i\frac{7\pi}{15}}   \right) + {\rm exp}\left(-te^{-i\frac{7\pi}{15}}   \right) \right]
\end{equation}
that is the asymptotic that corresponds to a degenerate defect with the free energy density given by a complex conjugate pair. It is now straightforward to use this asymptotic in the cubic relation (\ref{Ising_rel_cubic}) to check that at the special values of $\theta$ all leading terms  match including the imaginary parts in the exponentials\footnote{This boils down to the trigonometric identity $-e^{i\frac{7\pi}{15}}+2\cos\left(\frac{2\pi}{15}\right)=e^{-i\frac{2\pi}{15}}+ e^{-i\frac{\pi}{5}}$}. Hence we have a consistent asymptotic for the entire range of the coupling constant's argument. 

\begin{figure}[htbp!]
\begin{subfigure}{.32\textwidth}
    \centering
\includegraphics[width=.95\linewidth]{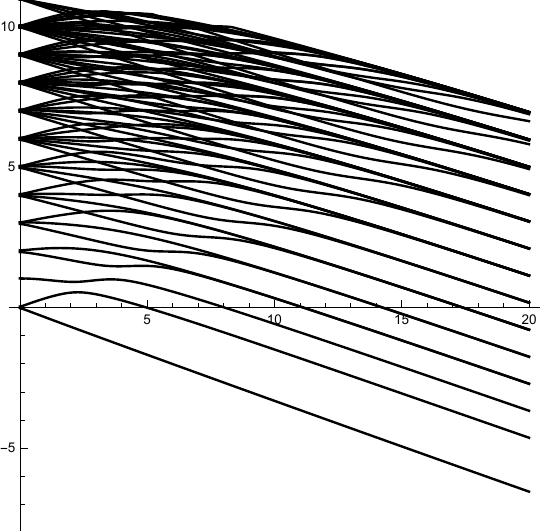}
\caption{Plot for $\lambda$ real and positive\\(the eigenvalues are real)
}
    \label{fig:IsingD110plot13b}
\end{subfigure}
\begin{subfigure}{.32\textwidth}
    \centering
\includegraphics[width=.95\linewidth]{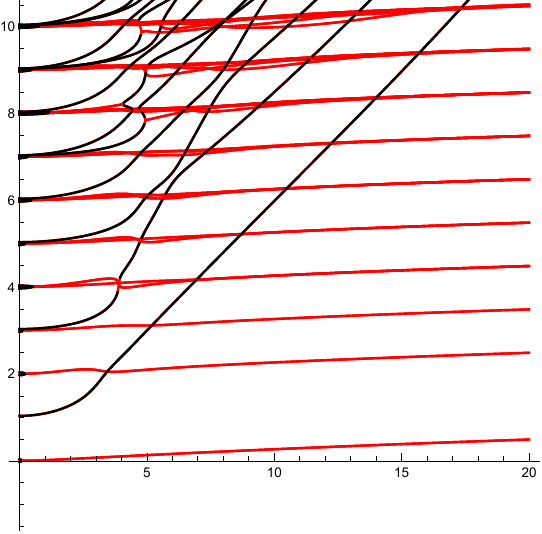}
\caption{Plot for $\lambda$ real and negative: the real parts.
}
    \label{fig:IsingD110plot13a}
\end{subfigure}
\begin{subfigure}{.32\textwidth}
    \centering
\includegraphics[width=.95\linewidth]{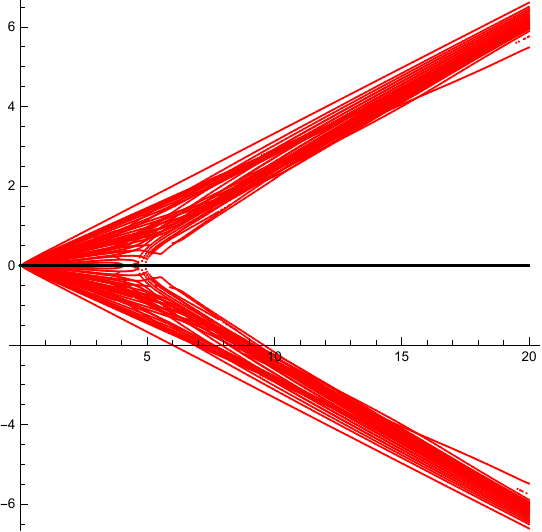}
\caption{Plot for $\lambda$ real and negative: the imaginary parts.
}
    \label{fig:IsingD110plot13c}
\end{subfigure}
    \caption{The real and imaginary parts of the first 77 eigenvalues of the Hamiltonian for the defect $D_{1+\sigma}(\lambda)$ in the strip with $(1,1)$ boundary conditions, plotted against $\ell$.  The  purely real eigenvalues are shown in black, complex eigenvalues in red. TCSA truncated at level 24, dimension 1296.
    }
    \label{fig:IsingD110plot13}
\end{figure}

The above asymptotic solution is corroborated by TCSA numerics. In Figure \ref{fig:IsingD110plot13} we present the low lying TCSA spectrum for the $D_{1+\sigma}(\lambda)$ defect with $\lambda$ on the real line. The spectrum is real for positive  $\lambda$ and has complex pairs for negative $\lambda$ manifesting a spontaneously broken PT symmetry. The asymptotic spectral multiplicities  match the identity defect for $\lambda>0$ and the complex pair (\ref{Ising_cpair}).

Now that we have used the cubic fusion relation (\ref{Ising_rel_cubic}) to find the leading IR asymptotic for ${\cal D}_{1+\sigma}(\lambda)$ we can put it into the quadratic fusion relations  (\ref{Ising_rel1}), (\ref{Ising_rel4b}) to determine the leading asymptotic of ${\cal D}_{1+\sigma+\epsilon}(\lambda)$ and ${\cal D}_{1+2\sigma+\epsilon}(\lambda)$. Our main assumption is that for each of these  two defects there is a single anti-Stokes ray on the negative real axis. 

Considering the first fusion relation (\ref{Ising_rel1}) for real positive $\lambda$ the leading asymptotic on the left hand side is 
\be
{\cal D}_{1+\sigma}(\zeta^{1/2}\lambda){\cal D}_{1+\sigma}(\zeta^{-1/2}\lambda) \sim 
{\cal D}_{1}e^{2t\cos\left(\frac{\pi}{30}\right)}
\ee
where, as before, $t=-fr^{8/15}$. Since this term does not match the ${\cal D}_1$ 
on the right hand side it must give the leading asymptotic of ${\cal D}_{1+2\sigma+\epsilon}(\lambda)$ that implies that this defect flows to the identity defect.

Similarly, taking  equation (\ref{Ising_rel4b}) for real and positive $\lambda$ we have 
\be
{\cal D}_{1+\sigma}(\zeta^{3}\lambda){\cal D}_{1+\sigma}(\zeta^{-3}\lambda) \sim {\cal D}_{1}e^{2t\cos\left(\frac{\pi}{5}\right)}
\ee
     while for the first term on the right hand side we have 
\be
{\cal D}_{1+\sigma}(-\lambda) \sim {\cal D}_{1}\,2\cos\left(t\cos\left(\tfrac{\pi}{30}\right)\right)e^{-t\sin\left(\frac{\pi}{30}\right)}
\ee
The latter term is clearly subdominant with respect to the left hand side. Hence the leading term on the right hand side should come from the leading asymptotic of ${\cal D}_{1+\sigma+\epsilon}(\lambda)$. We conclude that this defect approaches ${ D}_{1}$ in the IR. 

\begin{figure}[htbp!]
\begin{subfigure}{.32\textwidth}
    \centering
\includegraphics[width=.95\linewidth]{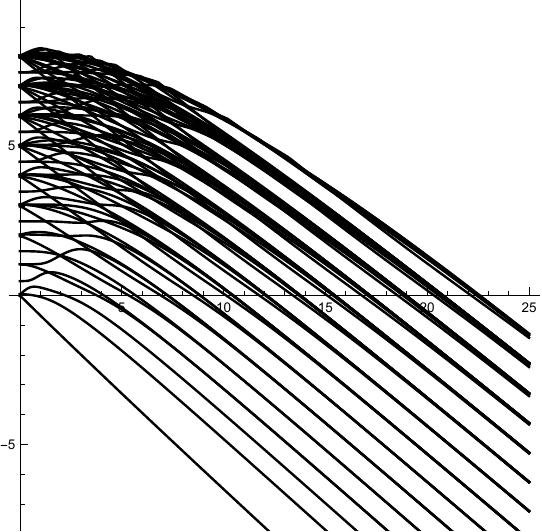}
\caption{Plot for $\lambda$ real and positive\\
(the eigenvalues are real)
}
    \label{fig:IsingD121plot13b}
\end{subfigure}
\begin{subfigure}{.32\textwidth}
    \centering
\includegraphics[width=.95\linewidth]{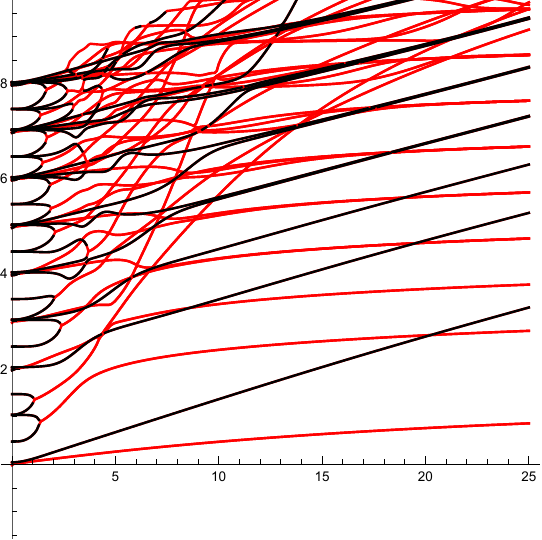}
\caption{Plot for $\lambda$ real and negative: the real parts.
}
    \label{fig:IsingD121plot13a}
\end{subfigure}
\begin{subfigure}{.32\textwidth}
    \centering
\includegraphics[width=.95\linewidth]{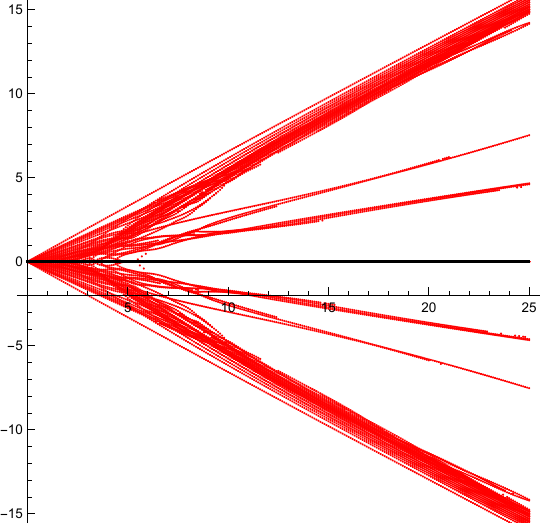}
\caption{Plot for $\lambda$ real and negative: the imaginary parts.
}
    \label{fig:IsingD121plot13c}
\end{subfigure}
    \caption{The real and imaginary parts of the first 82 eigenvalues of the Hamiltonian for the defect $D_{1+2\sigma+\epsilon}(\lambda)$ in the strip with $(1,1)$ boundary conditions, plotted against $\ell$. The  purely real eigenvalues are shown in black, complex eigenvalues in red. TCSA truncated at level 20, dimension 1287.
    }
    \label{fig:IsingD121plot14}
\end{figure}

\begin{figure}[htbp!]
\begin{subfigure}{.32\textwidth}
    \centering
\includegraphics[width=.95\linewidth]{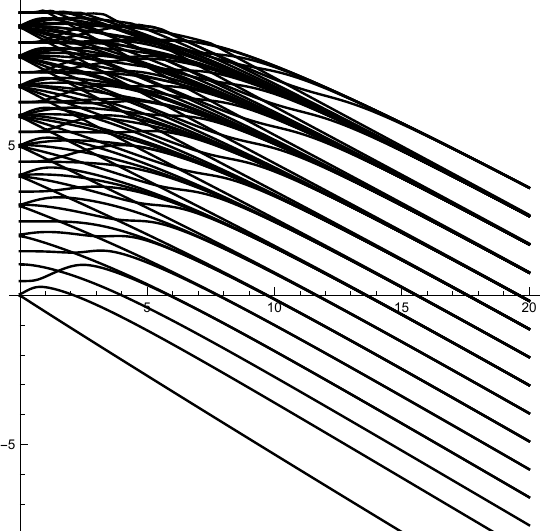}
\caption{Plot for $\lambda$ real and positive\\(the eigenvalues are real)
}
    \label{fig:IsingD111plot13b}
\end{subfigure}
\begin{subfigure}{.32\textwidth}
    \centering
\includegraphics[width=.95\linewidth]{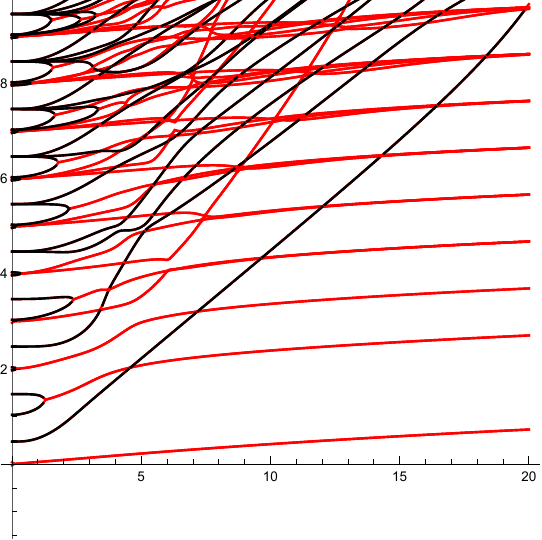}
\caption{Plot for $\lambda$ real and negative: the real parts.
}
    \label{fig:IsingD111plot13a}
\end{subfigure}
\begin{subfigure}{.32\textwidth}
    \centering
\includegraphics[width=.95\linewidth]{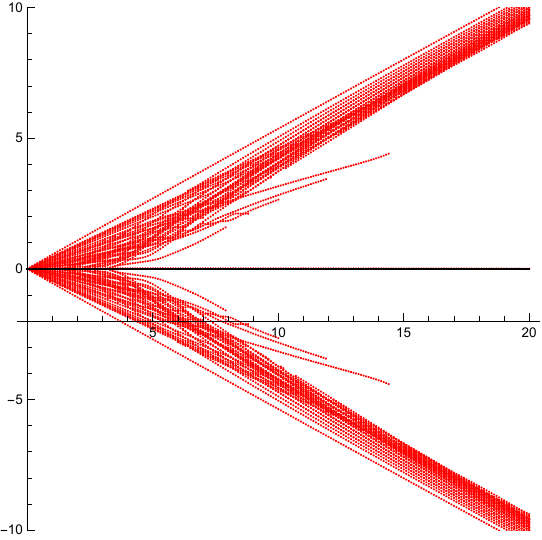}
\caption{Plot for $\lambda$ real and negative: the imaginary parts.
}
    \label{fig:IsingD111plot13c}
\end{subfigure}
    \caption{The real and imaginary parts of the first 82 eigenvalues of the Hamiltonian for the defect $D_{1+\sigma+\epsilon}(\lambda)$ %
    in the strip with $(1,1)$ boundary conditions, plotted against $\ell$. The  purely real eigenvalues are shown in black, complex eigenvalues in red. TCSA truncated at level 26, dimension 2631.
    }
    \label{fig:IsingD111plot13}
\end{figure}

The above conclusions match with  the TCSA numerics that we present in Figure \ref{fig:IsingD121plot14}  and Figure \ref{fig:IsingD111plot13}  
where we see that the  asymptotic spectrum is qualitatively similar to that of ${ D}_{1+\sigma}(\lambda)$ with the PT broken phase observed on the negative real axis. 


\subsection[The \texorpdfstring{$E_{8}$}{E8} T-system from perturbed defects]{\boldmath The $E_{8}$ T-system from perturbed defects\codechecksection{sec:E8_1}}
\label{sec:E8_1}

The fusion relations \eqref{Ising_rel1}, \eqref{Ising_rel4b} and \eqref{Ising_rel5} were enough to pin down the leading IR asymptotics, but they relate a rather disparate collection of wedges in the complex $\lambda$-plane, which makes them hard to use for the subleading asymptotics.  In this section we show that they are part of a larger closed system.  This is spanned by eight perturbed defects, labelled by the nodes of the $E_8$ Dynkin diagram (Figure~\ref{fig:E8}), whose fusions realise the level-2 $E_8$ T-system.
The $E_8$ structure accounts for all the rotations of the coupling that appear in the fusion relations and for the ratios of the IR free energy densities.

We first construct the eight defects, then show that the fusion relations of section~\ref{sec:ising} imply the T-system and, conversely, that the T-system implies them, and finally solve for the leading asymptotics. The relation to the $E_8$ scattering theory, which describes the bulk perturbation of the Ising model by the non-chiral primary field $\sigma$, is discussed separately at the end of the section.

\subsubsection{Constructing the 8 defects}
\begin{figure}[t]
\centering
\begin{tikzpicture}[x=1.75cm,y=1cm,
  nd/.style={circle,draw,thick,minimum size=7mm,inner sep=0pt,font=\small},
  hl/.style={nd,fill=cyan!15,draw=cyan!60!black}]
\node[hl] (n1) at (0,0) {1};
\node[nd] (n3) at (1,0) {3};
\node[nd] (n4) at (2,0) {4};
\node[nd] (n5) at (3,0) {5};
\node[nd] (n6) at (4,0) {6};
\node[hl] (n7) at (5,0) {7};
\node[hl] (n8) at (6,0) {8};
\node[nd] (n2) at (2,1.35) {2};
\draw[thick] (n1)--(n3)--(n4)--(n5)--(n6)--(n7)--(n8); \draw[thick] (n4)--(n2);
\foreach \n/\c in {n1/1{+}\sigma{+}\epsilon, n3/2{+}4\sigma{+}3\epsilon, n4/8{+}12\sigma{+}8\epsilon,
  n5/4{+}6\sigma{+}5\epsilon, n6/2{+}3\sigma{+}3\epsilon, n7/1{+}2\sigma{+}\epsilon, n8/1{+}\sigma}
  {\node[below=2pt,font=\footnotesize] at (\n.south) {$\c$};}
\foreach \n/\m in {n1/m_2, n3/m_6, n5/m_7, n6/m_5, n7/m_3, n8/m_1}
  {\node[above=1pt,font=\small] at (\n.north) {$\m$};}
\node[above right,font=\small] at (n4.north east) {$m_8$};
\node[right=2pt,font=\small] at (n2.east) {$m_4$}; \node[left=2pt,font=\footnotesize] at (n2.west) {$1{+}2\sigma{+}2\epsilon$};
\end{tikzpicture}
\caption{The $E_{8}$ Dynkin diagram  with the topological defect $X_a$ underlying the perturbed defect ${\cal D}_{X_a}(\lambda)$ of each node (below) and the corresponding particle of the $E_8$ scattering theory (above). The three shaded nodes are the defects of section~\ref{sec:ising}.}
\label{fig:E8}
\end{figure}
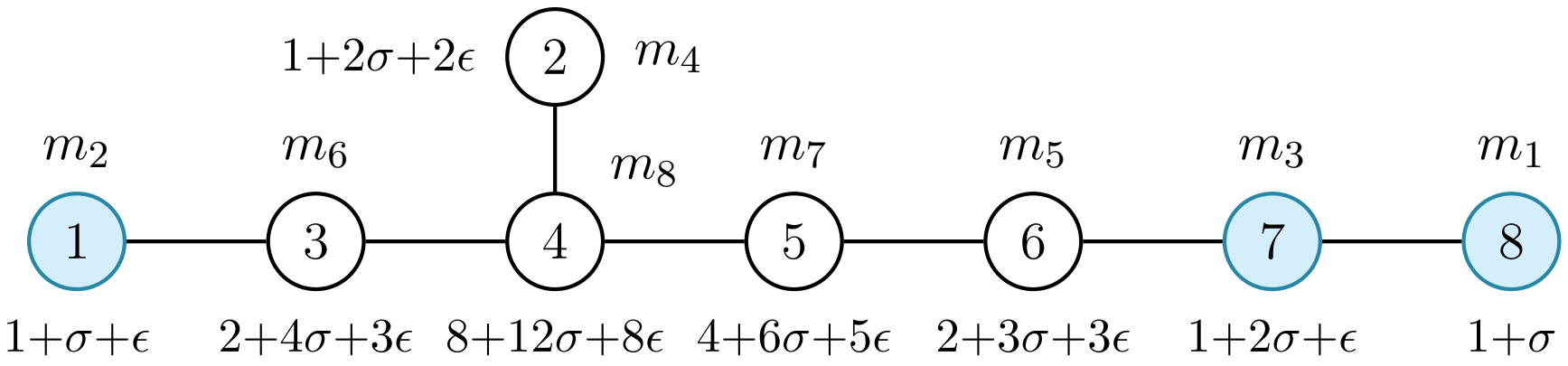

It is convenient to trade the phase of the coupling for a discrete spectral parameter $u$. Fixing a reference coupling $\lambda$, we set
\be\label{eq:Tdef}
T_a(u) := {\cal D}_{X_a}\big(\zeta^{u/2}\lambda\big)\,,\qquad \zeta^{1/2}=e^{i\pi/16}\,,\qquad a=1,\dots,8\,,
\ee
where the (non-simple) topological defects $X_a$ are attached to the nodes of the $E_8$ Dynkin diagram as shown in Figure~\ref{fig:E8}. 
In particular,
\be\label{eq:T871}
T_8(u)={\cal D}_{1+\sigma}(\zeta^{u/2}\lambda)\,,\qquad
T_7(u)={\cal D}_{1+2\sigma+\epsilon}(\zeta^{u/2}\lambda)\,,\qquad
T_1(u)={\cal D}_{1+\sigma+\epsilon}(\zeta^{u/2}\lambda)\,.
\ee
Since $\zeta^{16}=1$ we have
\be\label{eq:Tperiod}
T_a(u+32)=T_a(u)\,.
\ee
A unit step $u\to u+1$ rotates $\arg\lambda$ by $\pi/16$.
It multiplies $\lambda^{8/15}$, which controls the asymptotic behaviour \eqref{asympt_Ising1}, by $e^{i\pi/30}=e^{i\pi/h}$, where $h=30$ is the 
 Coxeter number of $E_8$.
 In this notation the fusion relations of section~\ref{sec:ising} read 
\begin{subequations}\label{eq:T-rel}
\begin{align}
&\eqref{Ising_rel1} : &
T_8(u+1)\,T_8(u-1)&\,=\, 1+T_7(u)
\,,\label{eq:T-rel1}\\
&\eqref{Ising_rel4b}:&
T_8(u+6)\,T_8(u-6)&\,=\, T_8(u+16)+T_1(u)
\,,\label{eq:T-rel4}\\
&\eqref{Ising_rel5}, \eqref{Ising_rel6}:&
T_8(u)\,T_1(u\pm18)&\,=\, T_1(u\pm12)+T_7(u\mp9)
\,,\label{eq:T-rel5}
\end{align}
\end{subequations}
where here and below $1\equiv{\cal D}_1$. The relation \eqref{eq:T-rel4} is not specific to the Ising model. It has the form of the first relation of the $A_2^{(2)}$ T-system \cite{Kuniba:2010ir,Fioravanti:1995cq} for the defect ${\cal D}_{(1,1)+(1,2)}$, here ${\cal D}_{1+\sigma}$: the first term on the right-hand side is the same defect at $-\lambda$, and $T_1={\cal D}_{(1,1)+(1,2)+(1,3)}$ is the next defect of the $A_2^{(2)}$ chain. We expand on this point in Section~\ref{sec:conclusions}.
For completeness, let us also derive the cubic relation  \eqref{Ising_rel_cubic} in the new notation. Eliminating $T_7$ and $T_1$ from \eqref{eq:T-rel1}--\eqref{eq:T-rel5} gives
\begin{align}
T_8(u-12)T_8(u)T_8(u+12)&=T_8(u-12)T_8(u-10)+T_8(u-12)T_1(u+6)\nonumber\\
&=T_8(u-12)T_8(u-10)+T_1(u)+T_7(u+11)\nonumber\\
&=T_8(u-12)T_8(u-10)+T_8(u+6)T_8(u-6)-T_8(u+16)\nonumber\\
&\quad+T_8(u+10)T_8(u+12)-1\,,
\label{eq:cubic-via-T}
\end{align}
where we used, in turn, \eqref{eq:T-rel4} at $u+6$ with $T_8(u+22)=T_8(u-10)$, \eqref{eq:T-rel5} at $u-12$ with $T_7(u-21)=T_7(u+11)$, and then \eqref{eq:T-rel4} and \eqref{eq:T-rel1}.  
 
 To complete the system we need five more perturbed defects, and we obtain them from the same mechanism that produced the fusion relations of section~\ref{sec:ising}.
Let $(V_Z,f)$ be the quiver representation of a fusion ${\cal D}_X(g){\cal D}_Y(h)$, given by \eqref{internal_s_f} and \eqref{fusion_couplings}. Suppose that for a particular ratio of the couplings there are subspaces $W_a\subset V_{Z,a}$ such that $f_{ab}(W_b)\subset W_a$ for all arrows. Then in a basis adapted to $W$ all the maps $f_{ab}$ are block upper-triangular. Every closed path of couplings, and hence every term in the perturbative expansion of the defect operator, is the sum of the contributions of the two diagonal blocks, so that
\be\label{eq:ses}
{\cal D}_X(g)\,{\cal D}_Y(h)={\cal D}_W\big(f|_W\big)+{\cal D}_{V_Z/W}\big(\bar f\big)\,.
\ee
If $W$ is isomorphic to a perturbed defect we already know, the quotient $V_Z/W$ defines a new perturbed defect, with couplings fixed up to a change of basis in the multiplicity spaces. 
See \cite[Lem.\,2.13]{maths-paper} for more on this construction.

Starting from ${\cal D}_{1+\sigma}$ alone, we find the following seven fusion relations, which give all eight nodes in Figure \ref{fig:E8}: 
\begin{subequations}\label{eq:E8-construction}
\begin{align}
&T_7(u):&
{\cal D}_{1+\sigma}(\zeta^{1/2}\lambda)\,{\cal D}_{1+\sigma}(\zeta^{-1/2}\lambda)&={\cal D}_{1}+{\cal D}_{1+2\sigma+\epsilon}(\lambda)\,,\label{eq:c7}\\
&T_6(u):&
{\cal D}_{1+\sigma}(\zeta\lambda)\,{\cal D}_{1+2\sigma+\epsilon}(\zeta^{-1/2}\lambda)&={\cal D}_{1+\sigma}(\zeta^{-1}\lambda)+{\cal D}_{2+3\sigma+3\epsilon}(\lambda)\,,\label{eq:c6}\\
&T_5(u):&
{\cal D}_{1+\sigma}(\zeta^{3/2}\lambda)\,{\cal D}_{2+3\sigma+3\epsilon}(\zeta^{-1/2}\lambda)&={\cal D}_{1+2\sigma+\epsilon}(\zeta^{-1}\lambda)+{\cal D}_{4+6\sigma+5\epsilon}(\lambda)\,,\label{eq:c5}\\
&T_4(u):&
{\cal D}_{1+\sigma}(\zeta^{2}\lambda)\,{\cal D}_{4+6\sigma+5\epsilon}(\zeta^{-1/2}\lambda)&={\cal D}_{2+3\sigma+3\epsilon}(\zeta^{-1}\lambda)+{\cal D}_{8+12\sigma+8\epsilon}(\lambda)\,,\label{eq:c4}\\
&T_1(u):&
{\cal D}_{1+\sigma}(\zeta^{3}\lambda)\,{\cal D}_{1+\sigma}(\zeta^{-3}\lambda)&={\cal D}_{1+\sigma}(-\lambda)+{\cal D}_{1+\sigma+\epsilon}(\lambda)\,,\label{eq:c1}\\
&T_3(u):&
{\cal D}_{1+\sigma+\epsilon}(\zeta^{1/2}\lambda)\,{\cal D}_{1+\sigma+\epsilon}(\zeta^{-1/2}\lambda)&={\cal D}_{1}+{\cal D}_{2+4\sigma+3\epsilon}(\lambda)\,,\label{eq:c3}\\
&T_2(u):&
{\cal D}_{1+\sigma}(\zeta^{5/2}\lambda)\,{\cal D}_{1+\sigma+\epsilon}(\zeta^{-3/2}\lambda)&={\cal D}_{1+\sigma}(\zeta^{-9/2}\lambda)+{\cal D}_{1+2\sigma+2\epsilon}(\lambda)\,.\label{eq:c2}
\end{align}
\end{subequations}

The relations for $T_7(u)$ and $T_1(u)$ 
    are \eqref{eq:T-rel1} and \eqref{eq:T-rel4},
while the other five are new. The topological content of each new defect follows from the Ising fusion rules; for example, in \eqref{eq:c6} we have $(1+\sigma)(1+2\sigma+\epsilon)-(1+\sigma)=2+3\sigma+3\epsilon$. In the notation \eqref{eq:Tdef} the relations \eqref{eq:E8-construction} express every $T_a$ as a polynomial in the rotated fundamental defect $T_8$: 
\begin{subequations}\allowdisplaybreaks
\label{eq:E8-polys}
\begin{align}
T_7(u)&=T_8(u+1)T_8(u-1)-1\,, \label{eq:E8-polys-8}\\ 
T_6(u)&=T_8(u+2)T_7(u-1)-T_8(u-2)\,, \\ T_5(u)&=T_8(u+3)T_6(u-1)-T_7(u-2)\,, \\ T_4(u)&=T_8(u+4)T_5(u-1)-T_6(u-2)\,, \\
T_1(u)&=T_8(u+6)T_8(u-6)-T_8(u+16)\,,\\
T_3(u)&=T_1(u+1)T_1(u-1)-1\,, \label{eq:E8-polys-3}\\
T_2(u)&=T_8(u+5)T_1(u-3)-T_8(u-9)\,.
\end{align}
\end{subequations}

\subsubsection{\boldmath From the fusion relations to the $E_8$ T-system}
We now show that the eight defects commute with each other for all values of the couplings\footnote{All computational statements in this section are reproduced by the code in the companion repository~\cite{defect-flows-code}: the commutativity~\codecheck{e8:commute}, the isomorphisms of quiver representations~\codecheck{e8:t8}, the Gr\"obner basis computation~\codecheck{e8:groebner}, the identities of the T-system~\codecheck{e8:generic} and the root identities~\codecheck{e8:orbits}.}, and that they satisfy
\be\label{eq:E8-Tsystem}
T_a(u+1)\,T_a(u-1)=1+\prod_{b=1}^8 T_b(u)^{I_{ab}}\,,\qquad a=1,\dots,8\,,
\ee
where $I_{ab}\in\{0,1\}$ is the incidence matrix of the $E_8$ Dynkin diagram, $I=2-C$ with $C$ the Cartan matrix. Written out, with $T_a^{\pm}:=T_a(u\pm1)$ and $T_a:=T_a(u)$, these are the eight relations
\begin{align}\label{eq:E8-Tsystem-explicit}
T_8^+T_8^-&=1+T_7\,, & T_7^+T_7^-&=1+T_6T_8\,, & T_6^+T_6^-&=1+T_5T_7\,, & T_5^+T_5^-&=1+T_4T_6\,,\nonumber\\
T_4^+T_4^-&=1+T_2T_3T_5\,, & T_3^+T_3^-&=1+T_1T_4\,, & T_2^+T_2^-&=1+T_4\,, & T_1^+T_1^-&=1+T_3\,.
\end{align}
They form the level 2 restricted T-system of type $E_8$ \cite{Kuniba:1993cn,Kuniba:2010ir}.

Commutativity follows from the fact that the quiver representations of ${\cal D}_{1+\sigma}(\lambda){\cal D}_{1+\sigma}(\mu)$ and ${\cal D}_{1+\sigma}(\mu){\cal D}_{1+\sigma}(\lambda)$ are isomorphic for generic $\lambda,\mu$   (but not for the special values where sub-representations occur). %
Still, the defect operators are analytic in $\lambda$ and $\mu$ on each energy eigenspace, and hence commute. 
Since all the ${\cal D}_{X_a}$ are polynomials in rotated ${\cal D}_{1+\sigma}$, they all commute with each other. 

Five of the eight relations \eqref{eq:E8-Tsystem} hold by construction. The relations at nodes 8 and 1 are \eqref{eq:E8-polys-8} and \eqref{eq:E8-polys-3}. Those at nodes 7, 6 and 5 follow by expressing both sides in terms of $T_8$ with \eqref{eq:E8-polys}.  They are the Desnanot--Jacobi identity for the determinants that solve the four relations along the long arm of the diagram.\footnote{Solving \eqref{eq:c7}--\eqref{eq:c4} gives the tridiagonal determinants $T_{8-n}(u)=\det_{0\le i,j\le n}\big[T_8(u+n-2i)\,\delta_{ij}+\delta_{|i-j|,1}\big]$, $n=0,\dots,4$. These are of the same form as the determinants that generate ${\cal D}_{(1,s)}$ from ${\cal D}_{(1,2)}$ for $\phi_{1,3}$ perturbations \cite{Runkel:2007wd}, and the Desnanot--Jacobi identity for them is the $A_n$ T-system \cite{Kuniba:2010ir}.}
The relations at the trivalent node 4 and at nodes 2 and 3 do not follow from \eqref{eq:E8-polys} alone. They need the information that the long and the short arms of the diagram close up consistently, and this information is contained in the mixed relation \eqref{eq:T-rel5} 
together with the periodicity \eqref{eq:Tperiod}. We have established these three relations in two independent ways.

First, for each node we computed the fusion of ${\cal D}_{X_a}(\zeta^{1/2}\lambda)$ with ${\cal D}_{X_a}(\zeta^{-1/2}\lambda)$ and found a subrepresentation isomorphic to ${\cal D}_1$ whose quotient is isomorphic to the fusion of the neighbouring defects, which by \eqref{eq:ses} is \eqref{eq:E8-Tsystem}. 
The largest case is the branch node, where the fused representation has dimension vector $(272,384,272)$ and the quotient is isomorphic to $({\cal D}_{X_2}{\cal D}_{X_3}){\cal D}_{X_5}$, with dimension vector $(271,384,272)$~\codecheck{e8:t4}.

Second, the eight relations follow from the cubic relation \eqref{eq:cubic-via-T}, together with an invertibility statement.
The $T_a$ in \eqref{eq:E8-polys} are polynomials in the commuting, 32-periodic variables $x(u):=T_8(u)$, so each relation in \eqref{eq:E8-Tsystem} becomes a polynomial identity which can be tested against the cubic relation. 
A direct computation shows that the relations for $a=2,3$ lie in the ideal generated by the sixteen shifts of \eqref{eq:cubic-via-T}. The same holds for the relation at node 4 multiplied by $g=x(v)^2+x(v)+1$, for a suitable shift $v$. At $\lambda=0$, $g$ reduces to the topological defect $(1+\sigma)^2+(1+\sigma)+1=4+3\sigma+\epsilon$, which is invertible in the Ising fusion algebra (over $\mathbb{Q}$),
$(4+3\sigma+\epsilon)^{-1}=\frac{1}{21}(11-9\sigma+4\epsilon)$, so on each finite-dimensional energy eigenspace $g$ is invertible for $\lambda$ near zero and can be cancelled there. Since the matrix elements of the defect operators are analytic in $\lambda$, the relation then holds for all $\lambda$.
The cubic relation, together with the invertibility of $g$, therefore implies all eight T-system relations \eqref{eq:E8-Tsystem-explicit}.

\subsubsection{\boldmath From the $E_8$ T-system to the fusion relations}
Conversely, suppose that the $T_a$ defined by \eqref{eq:E8-polys} satisfy the T-system \eqref{eq:E8-Tsystem}. Then they also satisfy the fusion relations \eqref{eq:T-rel}, and hence the cubic relation \eqref{eq:cubic-via-T}, when the solution is obtained by specialising the Laurent expressions below at invertible initial data. The T-system splits into two decoupled systems, for the $T_a(u)$ with $u+\epsilon_a$ even and odd, respectively, where $\epsilon_a=0$ for $a=1,4,6,8$ and $\epsilon_a=1$ for $a=2,3,5,7$. Each of them is the exchange relation of a cluster algebra of type $E_8$ \cite{Inoue:2008qr,Kuniba:2010ir}, so that all its $T_a(u)$ are Laurent polynomials in eight initial values, one for each node, for instance $T_a(\epsilon_a)$ for the first system. The relation \eqref{eq:T-rel1} is the T-system relation at node 8, while the periodicity \eqref{eq:Tperiod} \cite{Zamolodchikov:1991et,FominZelevinsky:2003Y,Inoue:2008qr} and the relations \eqref{eq:T-rel4} and \eqref{eq:T-rel5} hold as identities between these Laurent polynomials. These polynomial identities persist under such specialisations. The bare recurrence alone admits further solutions. For example, the constant tuple $(T_1,\dots,T_8)=(0,1,-1,0,1,0,-1,0)$ solves \eqref{eq:E8-Tsystem} but violates \eqref{eq:T-rel5} and the cubic relation. It also fails the additional polynomial premise \eqref{eq:E8-polys}, which at $T_8=0$ would give $T_2=0$. For the defects themselves we do not need this argument, since their fusion relations were derived directly in section~\ref{sec:ising}.

\medskip

The fusion relations of section~\ref{sec:ising}, the cubic relation, and the $E_8$ T-system therefore carry the same information. The advantage of the T-system is that it is local both in $u$ and on the Dynkin diagram, so that it only relates neighbouring sectors of the coupling plane. This is what makes it suitable for the analysis of the subleading asymptotics in section~\ref{sec:E8_2}.

At $\lambda=0$ each $T_a$ reduces to the topological defect $X_a$, and \eqref{eq:E8-Tsystem} becomes the identity $X_a^2=1+\prod_bX_b^{I_{ab}}$ in the Ising fusion ring, for instance $(1+\sigma)^2=1+(1+2\sigma+\epsilon)$. On the bulk vacuum $X_a$ acts as its quantum dimension $\dim X_a$ (Table~\ref{tab:E8nodes}), and these numbers form the unique positive constant solution of the level 2 $E_8$ T-system.\footnote{In the coset description ${\rm Ising}=(E_8)_1\times(E_8)_1/(E_8)_2$, the primaries $\sigma$ and $\epsilon$ correspond to the $E_8$ representations $\mathbf{248}$ and $\mathbf{3875}$. Since $E_8$ has no minuscule representation, its smallest Kirillov--Reshetikhin \cite{Kirillov1990} module is $W^{(8)}_1\cong\mathbf{248}\oplus\mathbf1$, which corresponds to $1+\sigma$; this is why the fundamental defect is a superposition rather than an elementary defect.}

\subsubsection{Leading asymptotic solution}
We now turn to the leading asymptotics. Generalising \eqref{asympt_Ising1}  we take
\be\label{eq:E8-leading}
{\cal D}_{X_a}(\lambda)\sim{\cal D}_{\ir,a}\,e^{-f_a\lambda^{8/15}}\,,\qquad f_8=f\,.
\ee
For $|\arg\lambda|<\frac{15\pi}{16}$ the rotated couplings $\zeta^{\pm1/2}\lambda$ do not cross the branch cut, and the left-hand side of \eqref{eq:E8-Tsystem} behaves as ${\cal D}_{\ir,a}^2\exp\!\big(-2\cos\bigl(\frac{\pi}{30}\bigr)\,f_a\lambda^{8/15}\big)$. Here we assume that, as for ${\cal D}_{1+\sigma}$, the only anti-Stokes ray of each ${\cal D}_{X_a}(\lambda)$ is the negative real axis. If moreover $f_a$ has the same sign as $f<0$, this grows exponentially in the whole wedge, the term $1$ on the right-hand side is subleading, and matching the leading terms on both sides gives
\begin{subequations}
\begin{align}\label{eq:PF1}
{\cal D}_{\ir,a}^2&=\prod_b{\cal D}_{\ir,b}^{I_{ab}}\,,\\ 
\label{eq:PF2}2\cos(\tfrac{\pi}{30})f_a&=\sum_bI_{ab}\,f_b\,.
\end{align}
\end{subequations}
Since ${\cal D}_{\ir,8}={\cal D}_1$, the only solution of \eqref{eq:PF1} with non-negative integer multiplicities is ${\cal D}_{\ir,a}={\cal D}_1$ for all $a$, as one checks node by node, so all the defects of the T-system flow to the identity defect.
Moreover, \eqref{eq:PF2} states that $(f_a)$ is an eigenvector of $I$ with eigenvalue $2\cos\frac{\pi}{30}=2\cos\frac{\pi}{h}$. This is the largest eigenvalue of $I$ and 
hence by the Perron--Frobenius theorem it is non-degenerate and has an eigenvector with all-positive entries. In particular $f_a/f>0$ for all $a$, and so all $f_a$ have the same sign, consistent with our assumption.
The ratios $f_a/f$ are listed in Table~\ref{tab:E8nodes}. Two of them were already found in section~\ref{sec:ising}, by matching the leading exponentials in \eqref{Ising_rel1} and \eqref{Ising_rel4b}: $2\cos\frac{\pi}{30}$ for ${\cal D}_{1+2\sigma+\epsilon}$ and $2\cos\frac{\pi}{5}$ for ${\cal D}_{1+\sigma+\epsilon}$. 

The solution also extends to the two wedges $\frac{15\pi}{16}<|{\rm arg}\, \lambda|<\pi$ where one of the coupling rotations crosses the branch cut. In these wedges ${\rm Re}\, \lambda^{8/15}<0$ and  on the right hand side of the T-system relations the identity dominates. On the left-hand side the leading exponentials of the two factors cancel. With $\omega=e^{i\pi/30}$ the factor that multiplies $\lambda^{8/15}$ under $\lambda\to\zeta^{1/2}\lambda$, the factor whose coupling crosses the cut acquires $\omega^{\mp31}$ instead of $\omega^{\pm1}$ (upper sign for $\arg\lambda>0$), and $\omega^{\mp1}+\omega^{\mp31}=0$. The left-hand side therefore tends to ${\cal D}_{\ir,a}^2={\cal D}_1$, which matches the identity.

One step $u\to u+1$ multiplies the leading exponents by $\omega$, so all the exponents generated by \eqref{eq:E8-Tsystem} are integer combinations of the $f_a\omega^k$, and a full turn of $\lambda$, i.e.\ 32 steps, rotates them by $\frac{16\pi}{15}=\pi\frac{h+2}{h}$.

\subsubsection{\boldmath The rotations and the $E_8$ root system}
The particular rotations of the couplings that appear in the fusion relations have a simple origin in the root system of $E_8$. Let $w$ be the bicoloured Coxeter element of the Weyl group, i.e.\ the product of the simple reflections of the nodes $2,3,5,7$ followed by those of the nodes $1,4,6,8$. Its action on the 240 roots has eight orbits $\Omega_a$ of length $h=30$, one for each node, and on the Coxeter plane, the eigenplane of $w$ for the eigenvalue $e^{2\pi i/h}$, it acts as a rotation by $2\pi/h$ \cite{Dorey:1990xa}. In a suitable complex coordinate on this plane, the orbit $\Omega_a$ projects onto the points
\be\label{eq:E8-orbits}
\frac{f_a}{f}\,e^{i\pi u/30}\,,\qquad u\equiv\epsilon_a \bmod 2\,,
\ee
with $\epsilon_a=0$ for $a=1,4,6,8$ and $\epsilon_a=1$ for $a=2,3,5,7$. By 
\eqref{eq:Tdef} and 
\eqref{eq:E8-leading}, these are precisely the leading exponents of the $T_a(u)$ near $\arg\lambda=0$, in units of $-f\lambda^{8/15}$.
Each relation in \eqref{eq:E8-construction} has the form
\be\label{eq:generic-rel}
T_a(u+s)\,T_b(u-r)=T_c(u)+T_d(u+v)\qquad\text{(or $1$ in place of $T_d$)}\,,
\ee
with $s,r\geq0$, and so does \eqref{eq:T-rel5}, written as $T_1(u+6)\,T_8(u-12)=T_1(u)+T_7(u-21)$. Near $\arg\lambda=0$ the leading exponent of the left-hand side must match that of $T_c(u)$, whose exponent is real for real $\lambda$. This gives
\be\label{eq:triangle}
f_a\,e^{i\pi s/30}+f_b\,e^{-i\pi r/30}=f_c\,,
\ee
which is the projection to the Coxeter plane of an identity $\alpha+\beta=\gamma$ between roots $\alpha\in\Omega_a$, $\beta\in\Omega_b$ and $\gamma\in\Omega_c$. The second term on the right-hand side of \eqref{eq:generic-rel} has the same origin. Since $T_a(u+s)=T_a(u+s-32)$, the same product also gives
\be\label{eq:triangle2}
f_a\,e^{i\pi(s-32)/30}+f_b\,e^{-i\pi r/30}=f_d\,e^{i\pi v/30}\,,
\ee
where $v$ is taken modulo 32 when needed (in \eqref{eq:c1}, $T_8(u+16)=T_8(u-16)$ is the defect at $-\lambda$, and $v=-16$). When the second term is $1$, as in \eqref{eq:c7} and \eqref{eq:c3}, the two roots add up to zero. We have checked that, for every $u\equiv\epsilon_c\pmod 2$, both terms of all the relations \eqref{eq:E8-construction} and \eqref{eq:T-rel5} are projections of root identities in this way~\codecheck{e8:orbits}.
Near $\arg\lambda=0$ the first term gives the leading behaviour. The leading term switches to the second one when one of the two factors on the left crosses the anti-Stokes ray at $\theta=\pi$, where the two continuations of its exponent have equal real parts.

\subsubsection{\boldmath Relation to the scattering theory of $E_8$}
\label{sssec:ZamE8}

The bulk perturbation of the Ising model by the  non-chiral
primary field $\sigma=\phi_{1,2}$, i.e.\ by a magnetic field, is described by Zamolodchikov's integrable $E_8$ scattering theory \cite{Zamolodchikov:1989fp}. This is a different problem from ours: there the bulk is massive, while here the bulk stays critical and the perturbation is chiral and localised on the defect. 
Nevertheless, we find that the RG flow of the perturbed bulk theory and the flows of the perturbed defects in the theory where the bulk remains critical are governed by the same integrable structures.\footnote{This is in line with the relation between chirally perturbed defects and the commuting operators of \cite{Bazhanov:1994ft}, and with the boundary TBA equations of \cite{Dorey:2005ak}, which are derived for the massive scattering theory and conjectured to describe massless boundary flows, and to which we return in section~\ref{sssec:Dorey-Lishman}.}

First, the Perron--Frobenius eigenvector of the $E_8$ incidence matrix is the vector of masses of the $E_8$ scattering theory \cite{Zamolodchikov:1989fp,Klassen:1989ui,Braden:1989bu}. Hence \eqref{eq:PF2} gives
\be\label{eq:fa-masses}
\frac{f_a}{f}=\frac{m_{i(a)}}{m_1}\,,
\ee
where $m_{i(a)}$ is the mass of the particle attached to node $a$, shown above the node in Figure~\ref{fig:E8}, with the masses labelled in increasing order, $m_1<m_2<\dots<m_8$.

Moreover, the commuting operators \begin{equation}Y_a(u):=\prod_bT_b(u)^{I_{ab}}
\end{equation}satisfy\begin{equation}1+Y_a(u)=T_a(u+1)T_a(u-1),\end{equation} and as a consequence of \eqref{eq:E8-Tsystem}
\be\label{eq:E8-Ysystem}
Y_a(u+1)\,Y_a(u-1)=\prod_{b=1}^8\big(1+Y_b(u)\big)^{I_{ab}}\,.
\ee
This is Zamolodchikov's Y-system \cite{Zamolodchikov:1991et} for the $E_8$ scattering theory, and the periodicity \eqref{eq:Tperiod} is the periodicity $h+2=32$ of its solutions.

Furthermore, the root identities behind \eqref{eq:triangle} and \eqref{eq:triangle2} are Dorey's fusing rule \cite{Dorey:1990xa}. The particle of node $c$ appears as a bound state in the scattering of the particles of nodes $a$ and $b$ precisely when $\alpha+\beta=\gamma$ for some roots $\alpha\in\Omega_a$, $\beta\in\Omega_b$, $\gamma\in\Omega_c$. Since the $f_a$ are proportional to the masses, \eqref{eq:triangle} is the mass triangle of the bound state,
\be
f_c^2=f_a^2+f_b^2+2f_af_b\cos U_{ab}^c\,,\qquad U_{ab}^c=\frac{\pi(s+r)}{30}\,,
\ee
with $i\pi s/30$ and $-i\pi r/30$ the imaginary rapidities of the constituents in the rest frame of the bound state. In other words, the relative rotation of the two defects in each fusion relation is the fusing angle of a bound-state pole of the $E_8$ S-matrix \cite{Zamolodchikov:1989fp,Braden:1989bu}, and the term $T_c(u)$ is the bound state. The second term corresponds to $a$ and $b$ fused at the complementary angle $\pi(32-s-r)/30=\pi\frac{h+2}{h}-U_{ab}^c$; when it is $1$, the angle is $\pi$ and $a$ and $b=a$ annihilate into the vacuum, whose exponent is zero. For example, the two channels of \eqref{eq:c1} are $m_2$ at $\frac{2\pi}{5}$ and $m_1$ at $\frac{2\pi}{3}$, the latter being \eqref{Ising_rel4}, and those of \eqref{eq:c6} are $m_5$ at $\frac{\pi}{10}$ and $m_1$ at $\frac{29\pi}{30}$.

\begin{table}[t]
\centering
\footnotesize
\setlength{\tabcolsep}{3pt}
\renewcommand{\arraystretch}{1.25}
\begin{tabular}{@{}c c c c c l@{}}
\toprule
node & $X_a$ & $\dim X_a$ & $f_a/f$  & constructed by & bootstrap fusion\\
\midrule
8 & $1+\sigma$ & $1+\sqrt2$ & $1$  & -- & --\\
1 & $1+\sigma+\epsilon$   & $2+\sqrt2$  & $2\cos\frac{\pi}{5}$  & \eqref{eq:c1}& $m_1m_1\to m_2,\ U=\frac{2\pi}{5}$ \\
7 & $1+2\sigma+\epsilon$  & $2+2\sqrt2$ & $2\cos\frac{\pi}{30}$ & \eqref{eq:c7} & $m_1m_1\to m_3,\ U=\frac{\pi}{15}$ \\
2 & $1+2\sigma+2\epsilon$ & $3+2\sqrt2$ & $2\frac{m_2}{m_1}\cos\frac{7\pi}{30}$ &  \eqref{eq:c2} & $m_1m_2\to m_4$, $U=\frac{4\pi}{15}$\\
6 & $2+3\sigma+3\epsilon$ & $5+3\sqrt2$ & $2\frac{m_2}{m_1}\cos\frac{2\pi}{15}$ & \eqref{eq:c6} & $m_1m_3\to m_5$, $U=\frac{\pi}{10}$\\
3 & $2+4\sigma+3\epsilon$ & $5+4\sqrt2$ & $2\frac{m_2}{m_1}\cos\frac{\pi}{30}$ & \eqref{eq:c3} & $m_2m_2\to m_6$, $U=\frac{\pi}{15}$\\
5 & $4+6\sigma+5\epsilon$ & $9+6\sqrt2$ & $4\frac{m_2}{m_1}\cos\frac{\pi}{5}\cos\frac{7\pi}{30}$ & \eqref{eq:c5} & $m_1m_5\to m_7$, $U=\frac{2\pi}{15}$\\
4 & $8+12\sigma+8\epsilon$ & $16+12\sqrt2$ & $4\frac{m_2}{m_1}\cos\frac{\pi}{5}\cos\frac{2\pi}{15}$ &  \eqref{eq:c4} & $m_1m_7\to m_8$, $U=\frac{\pi}{6}$\\
\bottomrule
\end{tabular}
\caption{The eight perturbed defects of the $E_8$ T-system, ordered by mass,
so that the $k$-th row corresponds to the particle $m_k$ (cf.\ Figure~\ref{fig:E8}). $X_a$ is the underlying topological defect, $\dim X_a$ its quantum dimension (the constant solution of \eqref{eq:E8-Tsystem}), and $f_a/f$ the ratio of IR free energy densities, equal to $m_i/m_1$ with $m_i$ the mass at node $a$ \eqref{eq:fa-masses}. The last two columns give the fusion relation that constructs the defect and its interpretation as a bound state, with fusing angle $U=U_{ab}^c$, cf.\ \eqref{eq:triangle}.}
\label{tab:E8nodes}
\end{table}
In particular, the three relations \eqref{Ising_rel1}, \eqref{Ising_rel4b} and \eqref{Ising_rel4} of ${\cal D}_{1+\sigma}$ with itself have $u$-separations $2$, $12$ and $20$, and they are the three bound-state poles of $S_{11}(\theta)$ at $\theta=\frac{i\pi}{15},\frac{2\pi i}{5},\frac{2\pi i}{3}$, in the channels $m_3$, $m_2$ and $m_1$. Similarly, ${\cal D}_{1+\sigma}(\mu){\cal D}_{1+\sigma+\epsilon}(\nu)$ is reducible exactly at $\nu/\mu=\zeta^{-4},\zeta^{-7},\zeta^{-9},\zeta^{-12}$, which correspond to $u$-separations $8,14,18,24$. These are the four bound-state poles of $S_{12}(\theta)$, at $U_{12}^c=\frac{4\pi}{15},\frac{7\pi}{15},\frac{3\pi}{5},\frac{4\pi}{5}$ in the channels $m_4$, $m_3$, $m_2$ and $m_1$. The mixed relations \eqref{Ising_rel5}, \eqref{Ising_rel6} are the $m_2$ channel and \eqref{eq:c2} is the $m_4$ channel.

\subsubsection{\boldmath Relation to the \texorpdfstring{$E_8$}{E8} TBA}
\label{sssec:Dorey-Lishman}
We now compare our results with the TBA analysis of Dorey et al.\ in \cite{Dorey:2005ak}.
This paper actually considers perturbed conformal boundary conditions and the change in the boundary $g$-function, but as we have already mentioned, there is an immediate connection with chiral perturbations of defects, and the change in the defect $g$-function (we restrict to unitary theories in this section).

If $\defop_a(\lambda)$ is the deformation of topological defect of type $a$ by a relevant field, then we can define a defect $g$-function by
\begin{align}
    g^D_a(\lambda)
    = \langle 0 |\, \defop_a(\lambda)\,|0\rangle\;.
\end{align}
Here, as is standard for $g$-functions, the non-universal factor $e^{-f_a\lambda^{8/15}}$ of \eqref{eq:E8-leading} is removed.
We assume there is an ``identity'' boundary condition with boundary state $|\!| B_1 \rangle$, and that we can define perturbed boundary conditions by the action of $\defop_a(\lambda)$,
\begin{align}
    |\!| B_a(\lambda) \rangle
= \defop_a(\lambda) \, |\!| B_1 \rangle
\;,
\end{align}
and a corresponding boundary $g$-function
\begin{align}
    g^B_a(\lambda) = \langle 0 |\!| B_a(\lambda)\rangle
\end{align}
In the special case of chiral perturbation of topological defects, we have
\begin{align}
    g^D_a(\lambda)
    = \frac{  g^B_a(\lambda) }{g^B_1 }\;,
\end{align}
and so the TBA equations for the defect $g$-function are trivially related to TBA equations for the boundary $g$-functions.

In \cite{Dorey:2005ak}, the authors proposed boundary TBA equations for the $g$-functions of a set of perturbed boundary conditions for the Ising model. They obtained these from boundary reflection factors in the massive $E_8$ scattering theory of Section \ref{sssec:ZamE8}, and conjectured that they also describe massless boundary flows.
They found one reflection factor for each of the eight particles of the scattering theory (indexed by the labels of the $E_8$ particles, ordered by mass). 
From the boundary reflection factors, they calculated the UV values of the boundary $g$-function for these perturbed boundary conditions.

The conjectured IR limit is in all cases a single boundary condition with boundary $g$-value $g_0$.
The UV limits are given in~\cite[Table 5]{Dorey:2005ak} as non-negative  integer combinations of $g_0$ and $g_{\rho_1}=\sqrt 2 g_0$.
This means that the corresponding IR value of the defect $g$-functions is 1, but the UV limits are non-negative integer combinations of $g_0/g_0 = 1$ and $g_{\rho_1}/g_0 = \sqrt 2$; these UV limits are the quantum dimensions of the UV defects $\defop_a$. 

Since the quantum dimensions of the Ising defects are 
$\dim D_1= \dim D_\epsilon=1$, $\dim D_\sigma=\sqrt 2$, this does not allow a complete identification of the UV defect, but the values in~\cite[Table 5]{Dorey:2005ak} are in exact agreement, particle by particle, with the dimensions in Table \ref{tab:E8nodes}.

It should be possible to refine the calculations in \cite{Dorey:2005ak} to calculate the overlaps of the UV boundary states with other conformal bulk states, in particular with $|\sigma\rangle$, and so verify complete agreement, but at the moment the best we can say is that the results in \cite{Dorey:2005ak} are consistent with our proposed defect flows. %

\subsection[Subleading asymptotic defects]{Subleading asymptotic defects\codechecksection{sec:E8_2}}
\label{sec:E8_2}

The $E_{8}$ T-system (\ref{eq:E8-Tsystem}) has a number of known properties that we can exploit to construct the complete subleading asymptotic solution for the Ising model defects of the kind we explicitly constructed in Section \ref{sec:LY-subleading} for the Lee-Yang defects. As discussed in the previous section the level $l=2$ $E_{8}$ system has periodicity 32 
\cite{Zamolodchikov:1991et,Inoue:2008qr}. 
We thus break up the complex $\lambda$-plane into 32 Stokes sectors labelled by $n=0,\dots, 31$. In each sector we set $\lambda=\lambda_{n} = re^{i\theta_{n}}$ with 
\be \label{Ising_sectors}
n\frac{\pi}{16} < \theta_{n} < (n+1)\frac{\pi}{16} %
\ee
where we choose now  the phase of the coupling so that $\theta\in [0,2\pi]$
that will be more convenient for comparison with TCSA results. 

We set up an asymptotic ansatz for all defects present in the T-system
\begin{align}
{\cal D}^{\rm asymp}_{k}(\lambda_{n}) ~=~& \sum_{i} N_{ink}^{1}{\cal D}_{\mathbf{1}}e^{-fb_{1}(i,n,k)r^{8/15}e^{i\theta_{n}\frac{8}{15}}}
\nonumber\\
&+~ 
\sum_{j} N_{jnk}^{\epsilon}{\cal D}_{\epsilon}e^{-fb_{\epsilon}(j,n,k)r^{8/15}e^{i\theta_{n}\frac{8}{15}}} 
~+~ 
\sum_{l} N_{lnk}^{\sigma}{\cal D}_{\sigma}e^{-fb_{\sigma}(l,n,k)r^{8/15}e^{i\theta_{n}\frac{8}{15}}} \ ,
\label{Ising_sub_exp2}
\end{align} 
where $f$ as before stands for the vacuum energy density constant for the leading asymptotic of ${\cal D}_{8}(\lambda)\equiv {\cal D}_{1+\sigma}(\lambda)$ and 
$b_{1}(1,0,8)=1$. The indices $i,j,l$ in (\ref{Ising_sub_exp2}) run over multiplicity sets for each type of defect that in general are different for each sector label $n$. We assume that each value $b_{a}(i,n,k)$, $a=1,\epsilon,\sigma$ is distinct for fixed $n,k$ and different $i$, and the positive integers $N_{ink}^{a}$ give their multiplicities.
In the conventions of appendix~\ref{app:conventions} all structure constants and ratios of couplings are real, so that ${\cal D}_k(\bar\lambda)$ is the complex conjugate of ${\cal D}_k(\lambda)$. For our choice of interval for $\theta$ this gives the conjugation rule 
\be \label{bconj2}
b_{1}(i,n,k) \,=\, \omega^{28} \, \overline{b_{1}(i,31-n,k)} \, \,  , \quad   
N^{1}_{ink}=N^{1}_{i(31-n)k}
\ee
where $\omega=e^{i\frac{\pi}{30}}$ and the bar stands for complex conjugation. Similar conditions are imposed on $b_{\epsilon}$, $b_{\sigma}$ and their multiplicities. 
We seek a solution of the formal $E_{8}$ T-system
\eqref{eq:E8-Tsystem} of the form \eqref{Ising_sub_exp2}. As in assumption~\ref{ass:LY2} for the Lee-Yang model, we assume that away from the Stokes rays the expansions \eqref{Ising_sub_exp2}, without power law corrections, satisfy \eqref{eq:E8-Tsystem} exactly.

Our main assumption in generating a suitable solution is that in the sector labelled by 0 there are no subleading defects. By  conjugation condition (\ref{bconj2}) this also fixes the  solution in wedge 31. As the formal T-system solution can be fixed by providing the data in any two neighbouring wedges, we have a unique solution satisfying our assumption\footnote{This is assuming the uniqueness of the leading solution which we do not prove in this paper.}. As the initial data in the sectors 0 and 31 only contains the identity defect the same is true for all 32 sectors. The multiplicity sets for 
the exponents $b_{\epsilon}$ and $b_{\sigma}$ are thus empty and only the first sum is present in (\ref{Ising_sub_exp2}).

To demonstrate that the resulting solution is of the form (\ref{Ising_sub_exp2}) we use some results from the theory of cluster algebras. 
 To that end we first  note that there are two independent subsystems in our T-system. 
 One subsystem contains the functions  $T_{k}(u)$ with  $k\in \{1,4,6,8\}$  in even $n$ sectors and $T_{k}(u)$ with  $k\in \{2,3,5,7\}$ in odd $n$ sectors. The second subsystem contains the same functions in the sectors with complementary parity. In each of the two subsystems, the solution is given by the cluster variables of a bipartite belt (in the sense of \cite[Def.\,8.2]{Fomin:2006ca4}) of the coefficient-free cluster algebra of type $E_{8}$. 
Furthermore, it follows from the  well known results  \cite{Fomin:2001rc} that any solution satisfies the Laurent property, i.e.\ $T_{k}(u)$ in any sector is expressed as a Laurent polynomial in the initial data. 
Since the initial data are all single exponentials we will have a sum of exponentials in each sector. 
Positivity of the Laurent coefficients \cite{Nakajima:2009qv,Lee:2013pos} gives positive integer multiplicities. Each copy contributes $\mathcal D_1$, and contributions at the same free energy density must be added. For example, the fundamental defect has a term of multiplicity two in sectors 15 and 16. With the specified initial data in sectors 0 and 31 the Laurent recurrence fixes the formal expansion \eqref{Ising_sub_exp2}~\codecheck{e8:march}.

\begin{table}[tb]
\centering
\footnotesize
\setlength{\tabcolsep}{2.5pt}
\begin{tabular}{@{}l*{16}{r}@{}}
\toprule
$n$ & $0$ & $1$ & $2$ & $3$ & $4$ & $5$ & $6$ & $7$ & $8$ & $9$ & $10$ & $11$ & $12$ & $13$ & $14$ & $15$ \\
\midrule
$t_1$ & 1 & 2 & 3 & 3 & 5 & 8 & 13 & 34 & 58 & 37 & 39 & 63 & 102 & 165 & 166 & 103 \\
$t_2$ & 1 & 2 & 3 & 5 & 13 & 36 & 60 & 103 & 167 & 285 & 474 & 809 & 811 & 816 & 1{,}320 & 2{,}137 \\
$t_3$ & 1 & 2 & 5 & 14 & 23 & 64 & 271 & 753 & 1{,}257 & 2{,}261 & 2{,}330 & 3{,}977 & 10{,}394 & 16{,}931 & 16{,}994 & 17{,}097 \\
$t_4$ & 1 & 2 & 9 & 38 & 179 & 779 & 3{,}707 & 10{,}019 & 29{,}354 & 79{,}157 & 230{,}564 & 384{,}413 & 660{,}143 & 1{,}070{,}519 & 1{,}743{,}791 & 2{,}820{,}839 \\
$t_5$ & 1 & 2 & 5 & 23 & 99 & 288 & 480 & 1{,}403 & 3{,}778 & 10{,}503 & 27{,}552 & 47{,}307 & 48{,}819 & 83{,}322 & 134{,}618 & 134{,}632 \\
$t_6$ & 1 & 2 & 5 & 13 & 37 & 61 & 109 & 181 & 502 & 1{,}315 & 2{,}155 & 3{,}499 & 5{,}971 & 6{,}139 & 6{,}433 & 6{,}425 \\
$t_7$ & 1 & 2 & 5 & 8 & 8 & 14 & 23 & 39 & 63 & 103 & 167 & 272 & 440 & 461 & 293 & 307 \\
$t_8$ & 1 & 2 & 3 & 3 & 3 & 3 & 5 & 8 & 8 & 8 & 13 & 21 & 21 & 21 & 22 & 14 \\
\bottomrule
\end{tabular}
\caption{Multiplicities of the subleading defects in the Ising model defects T-system. Only the values over the half-period are given; the conjugation symmetry fixes the rest by $t_{k}[31-n]=t_{k}[n]$.}
\label{tab:solutionII}
\end{table}

\begin{figure}[p]
(a)\par\vspace{-3em}
\begin{center}
\includegraphics[width=0.8\linewidth]{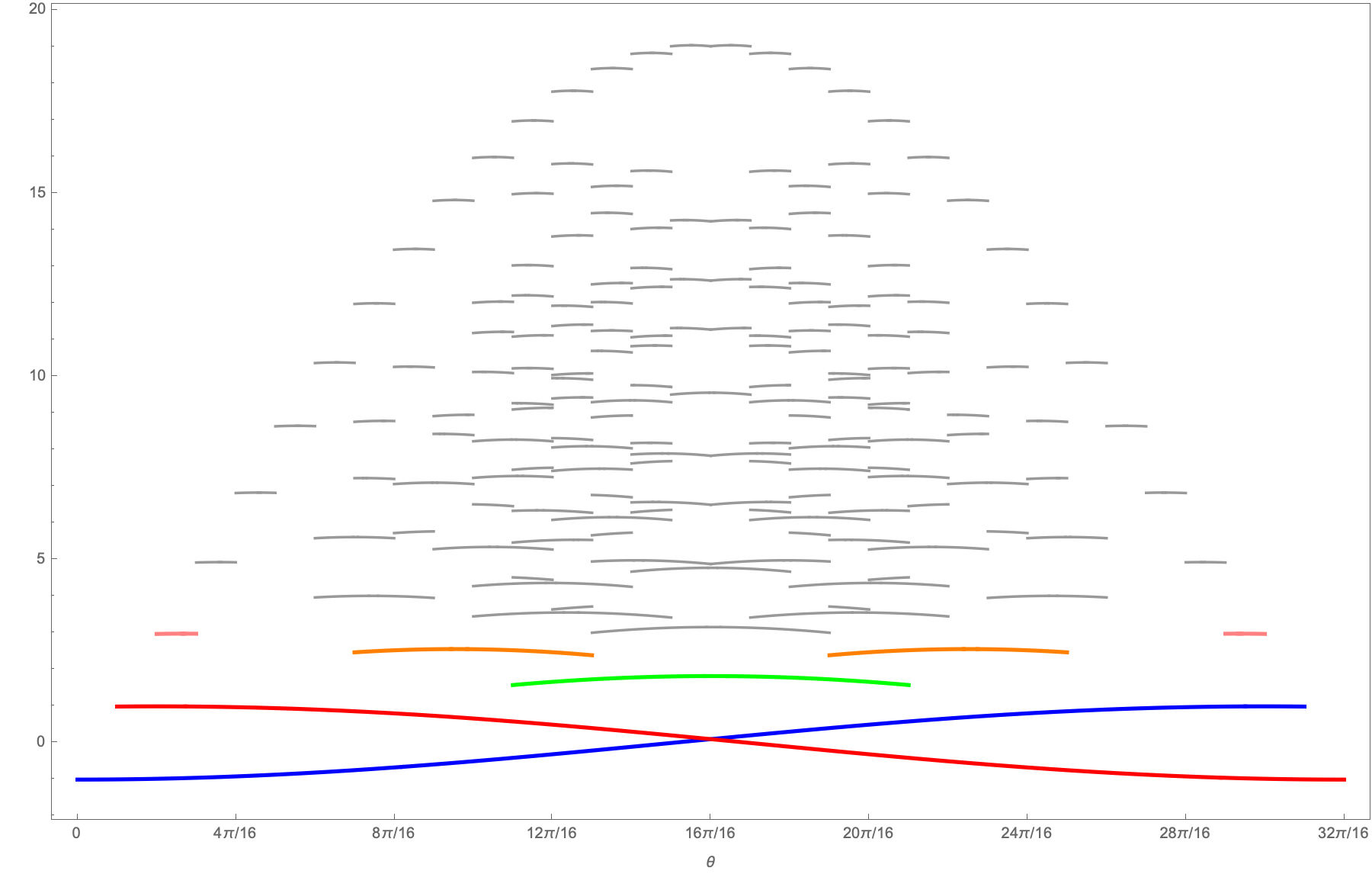}
\end{center}
(b)\par\vspace{-3em}
\begin{center}
\includegraphics[width=0.8\linewidth]{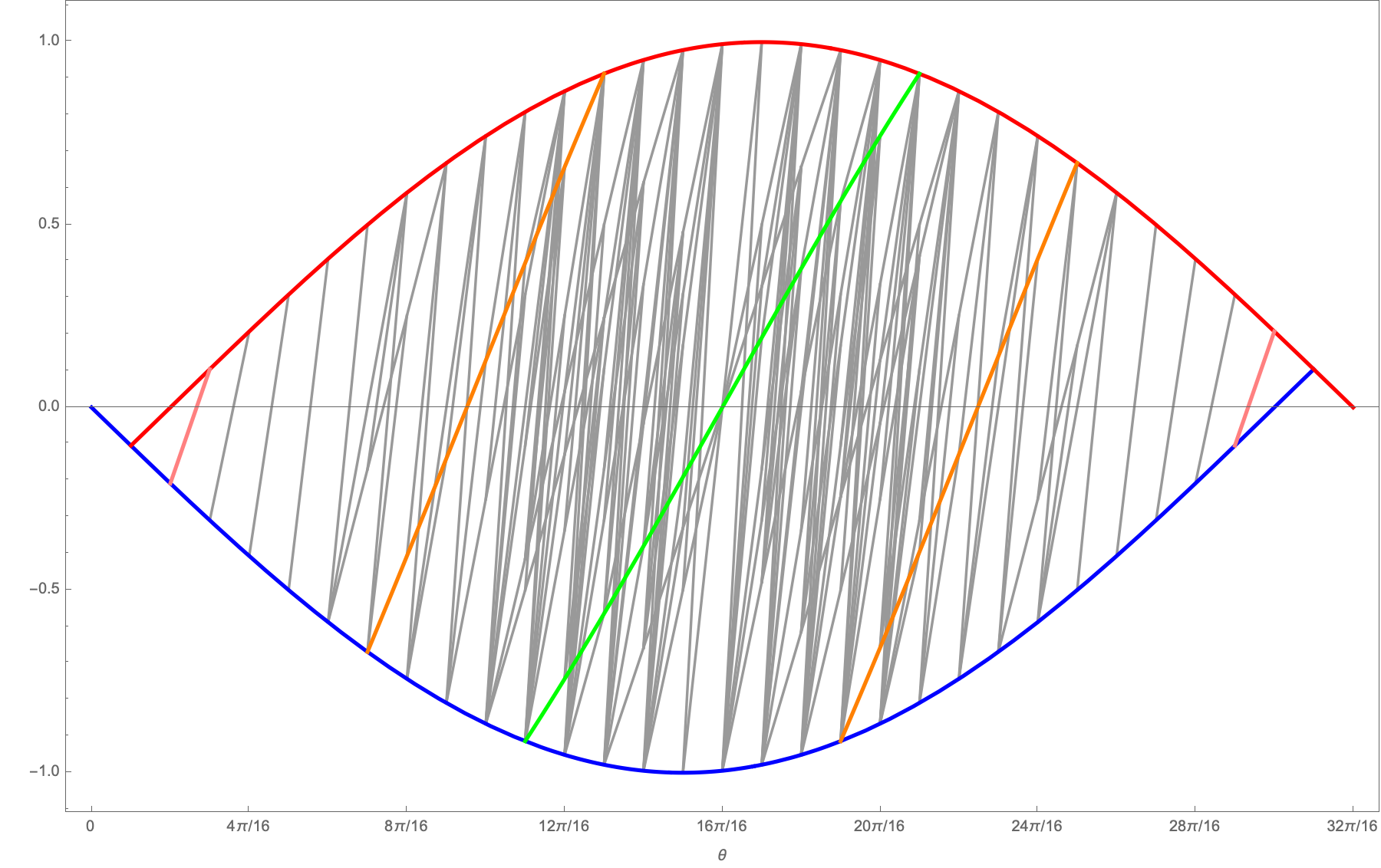}
\end{center}
\caption{The free energy density for the subleading asymptotic defects of $D_{1+\sigma}(\lambda)$ 
in the Ising model plotted on the interval $\theta\in(0,2\pi)$. The plot shows  all of the 168 subleading defects (170 including the two leading ones) with the ones identified using TCSA data shown in colour, cf.\ Figure \ref{fig:Ising_sub1}.
\\
(a) Real part: the White Tower \minastirith.
(b) Imaginary part: the Eye of Sauron \sauroneye.}
\label{fig:complete_Sauron}
\end{figure}

The solution thus generated contains finitely many exponentials. To illustrate the complexity of the solution we give in Table \ref{tab:solutionII}  the multiplicities 
\begin{equation}
    t_{k}[n] = \sum_{i} N_{ink}^{1}
\end{equation}
 of the subleading defects in the 16 sectors of the upper half plane.
The multiplicities for each of the two subsystems come from an $E_{8}$ positive integer frieze pattern (see \cite{MorierGenoud2015} for a review) generated by a seed cluster of 1's.  
The $E_{8}$ friezes are  constructed to satisfy the mesh rule of Assem–Reutenauer–Smith \cite{Assem:2010friezes}:
\be \label{T-mult}
t_{k}[n+1]\,t_{k}[n-1] \;=\; 1+\prod_{l\sim k} t_{l}[n]
\ee
where $\sim$ stands for adjacency relation in the $E_{8}$ Dynkin diagram.
For the ${\cal D}_{1+\sigma}(\lambda)$ the multiplicities are the smallest across the 8 defects. 

\begin{figure}[tb]
  \centering
  \begin{minipage}[t]{0.49\textwidth}
    \centering
    \safeincludegraphics[width=\linewidth]{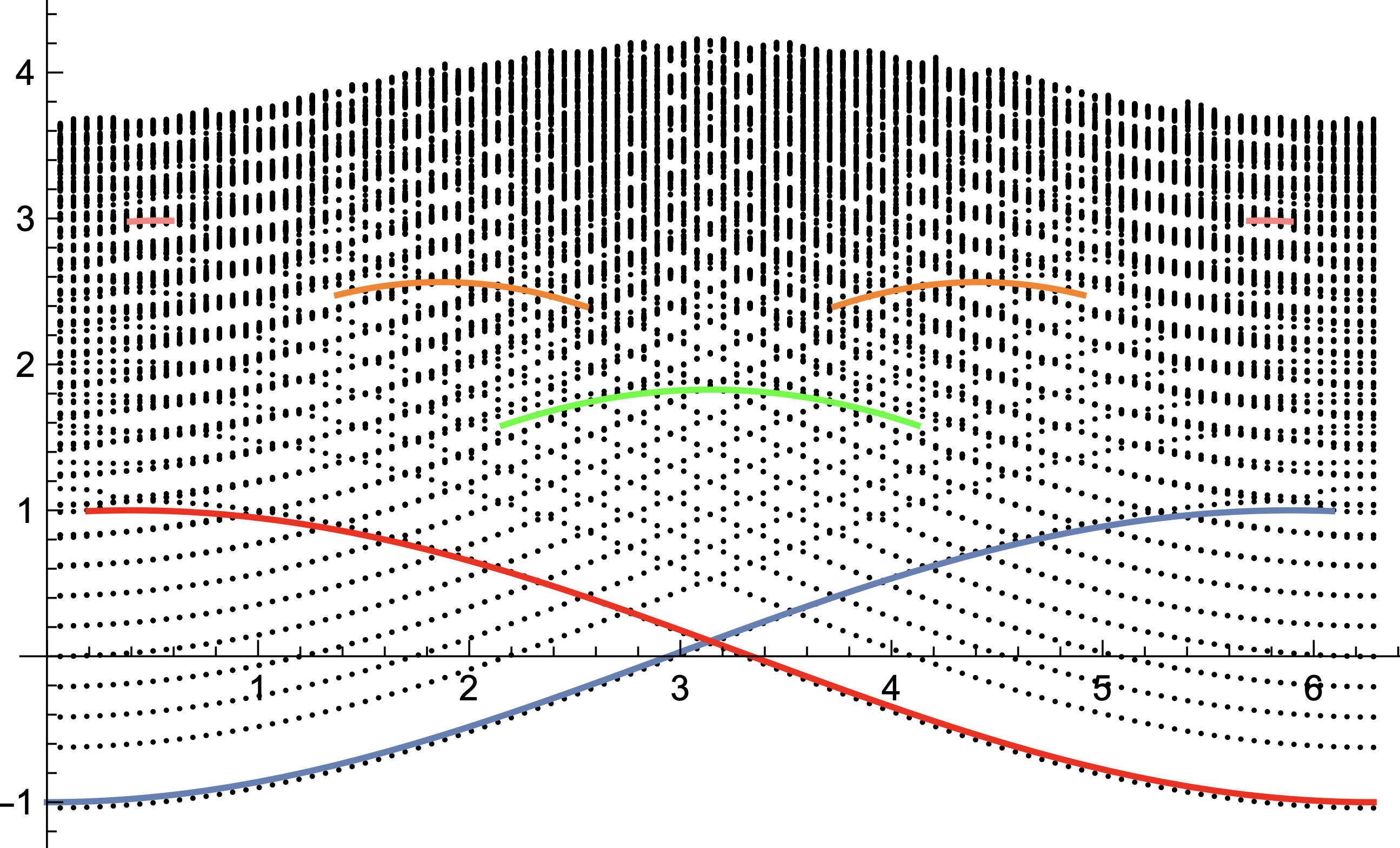}%
  \end{minipage}%
  \hfill
  \begin{minipage}[t]{0.49\textwidth}
    \centering
    \safeincludegraphics[width=\linewidth]{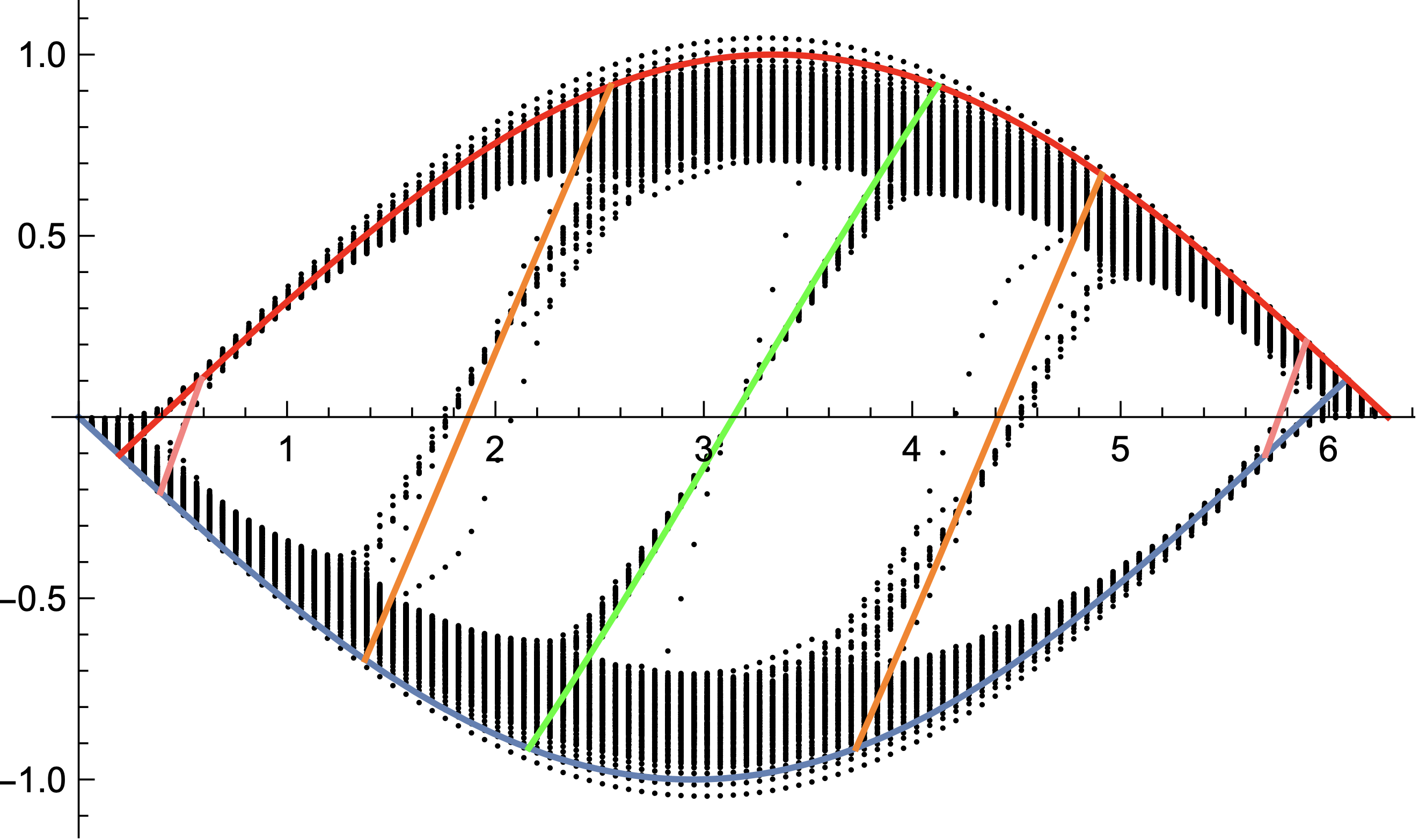}%
  \end{minipage}

  \legendabovecaption
  {%
    \legendentry{legBlack}{TCSA}
    \legendentry{legBlue}{The leading/subleading solution:
      $b_1^{(8)} = 1$,
      $0 < \theta < \tfrac{31\pi}{16}$}
    \legendentry{legRed}{The leading/subleading solution:
      $b_2^{(8)} = \omega^{28}$,
      $\tfrac{\pi}{16} < \theta < 2\pi$}
    \legendentry{legGreen}{Second subleading:
      $b_3^{(8)} = \omega^{10} + \omega^{18}$,
      $\tfrac{11\pi}{16} < \theta < \tfrac{21\pi}{16}$}
  }%
  {%
    \legendentry{legOrange}{Third subleading (left):
      $b_4^{(8)} = \omega^{16} + \omega^{18} + \omega^{28}$,
      $\tfrac{7\pi}{16} < \theta < \tfrac{13\pi}{16}$}
    \legendentry{legOrange}{Third subleading (right):
      $b_5^{(8)} = 1 + \omega^{10} + \omega^{12}$,
      $\tfrac{19\pi}{16} < \theta < \tfrac{25\pi}{16}$}
    \legendentry{legPink}{Fourth subleading (left):
      $b_6^{(8)} = \omega^{26} + 2\omega^{28}$,
      $\tfrac{2\pi}{16} < \theta < \tfrac{3\pi}{16}$}
    \legendentry{legPink}{Fourth subleading (right):
      $b_7^{(8)} = 2 + \omega^{2}$,
      $\tfrac{29\pi}{16} < \theta < \tfrac{30\pi}{16}$}
  }

  \caption{
    Real (left) and imaginary (right)  parts of the first 400 eigenvalues of $D_{1+\sigma}(\lambda)$
               in the Ising model
                plotted on the interval $\theta\in(0,2\pi)$ with subleading lines fitted; $l=14.2$, truncation level 31, dimension 4037.  %
                }
  \label{fig:Ising_sub1}%
\end{figure}

In figure \ref{fig:complete_Sauron}
we show the imaginary and real parts for all of the subleading defects of ${\cal D}_{1+\sigma}(\lambda)$. 
We observe that the functions  $b(i,n,k)$ we find have some continuity properties  in $n$ -- they exist in some interval of the coupling phase, between a pair of Stokes rays,  in which the values of $b(i,n,k)$ are independent of $n$. It is more convenient then to label the subleading terms by the interval of $\theta$ and by a collection of  constants $b_{s}^{(k)}$ where $s$ is a label running over a separate label set that depends on $k$. These constants are all polynomials in $\omega$. For ${\cal D}_{1+\sigma}(\lambda)$ in total there are 170 distinct values of $b_{s}^{(8)}$ each coming with an interval of existence. All of these values have multiplicity 1 except for one that has multiplicity 2. (For the other 7 defects there are many instances of high multiplicities for some values.)  
Ordering the asymptotic terms by the absolute value of $b_{s}^{(8)}$ the expansion starts as  
\begin{eqnarray}
&& \mathcal{D}_{1+\sigma}(\lambda) \sim \mathcal{D}_1\bigl[ 
\chi_{0,31}(\theta)\exp(-f\lambda^{\frac{8}{15}}) + \chi_{1,32}(\theta)\exp(-f\omega^{28}\lambda^{\frac{8}{15}}) \nonumber \\
&& + \chi_{11,21}(\theta)\exp(-f(\omega^{10} +\omega^{18})\lambda^{\frac{8}{15}}) + \chi_{7,13}(\theta)\exp(-f(\omega^{16} +\omega^{18}+\omega^{28})\lambda^{\frac{8}{15}})
\nonumber \\
&&  + \chi_{19,25}(\theta)\exp(-f(1 +\omega^{10}+\omega^{12})\lambda^{\frac{8}{15}})  + \text{(165 further exponentials)} \Bigr]
\end{eqnarray}
where 
\begin{equation}
\chi_{n,m}(\theta) = \begin{cases} 
      1 & \text{when } \frac{n\pi }{16}<\theta < \frac{m\pi}{16} \\
      0 & \text{otherwise} 
   \end{cases}
  \end{equation}
(there is one exponent with degeneracy 2 in the same interval).

\begin{figure}[tb]
  \centering
  \begin{minipage}[t]{0.49\textwidth}
    \centering
    \safeincludegraphics[width=\linewidth]{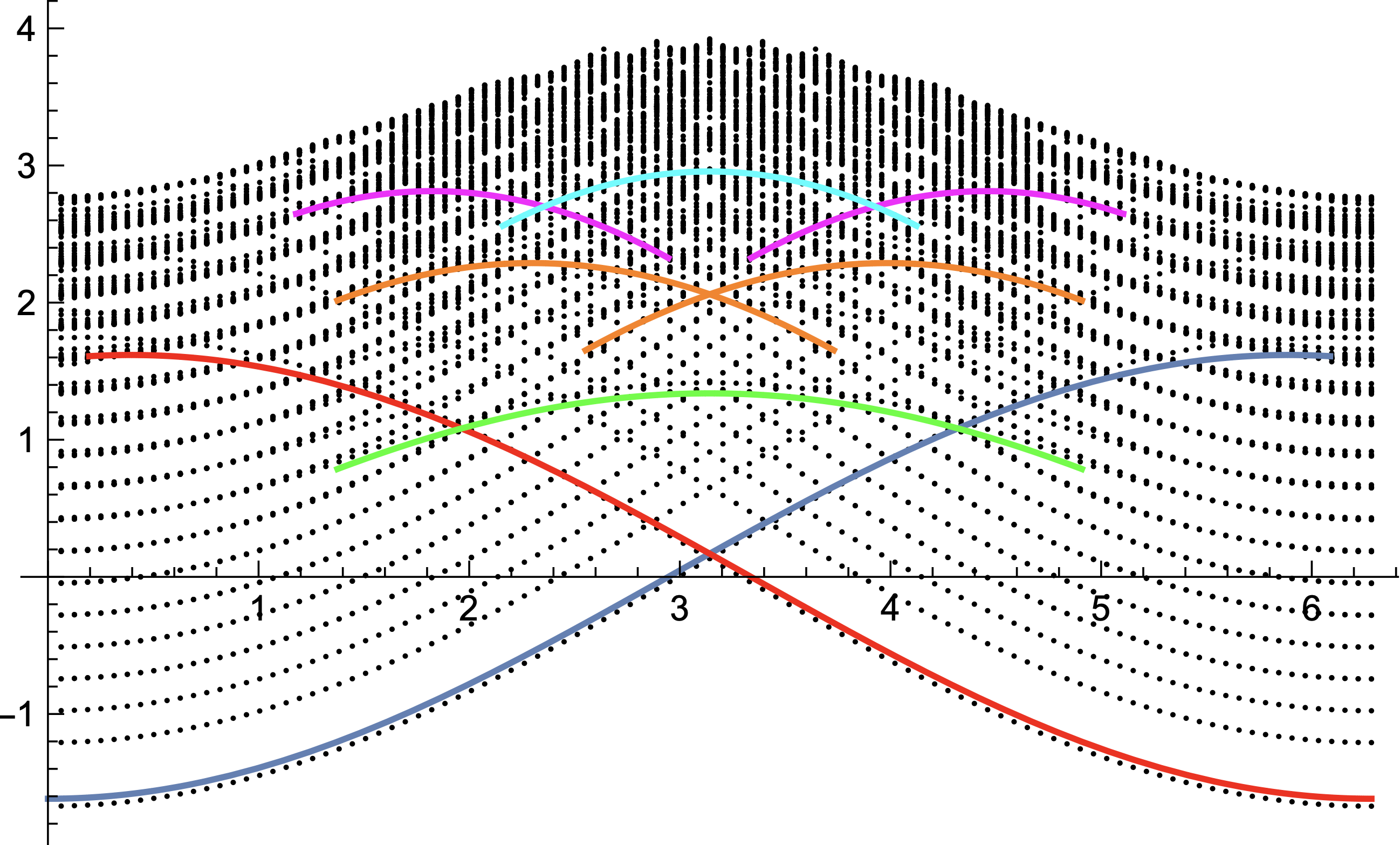}%
  \end{minipage}%
  \hfill
  \begin{minipage}[t]{0.49\textwidth}
    \centering
    \safeincludegraphics[width=\linewidth]{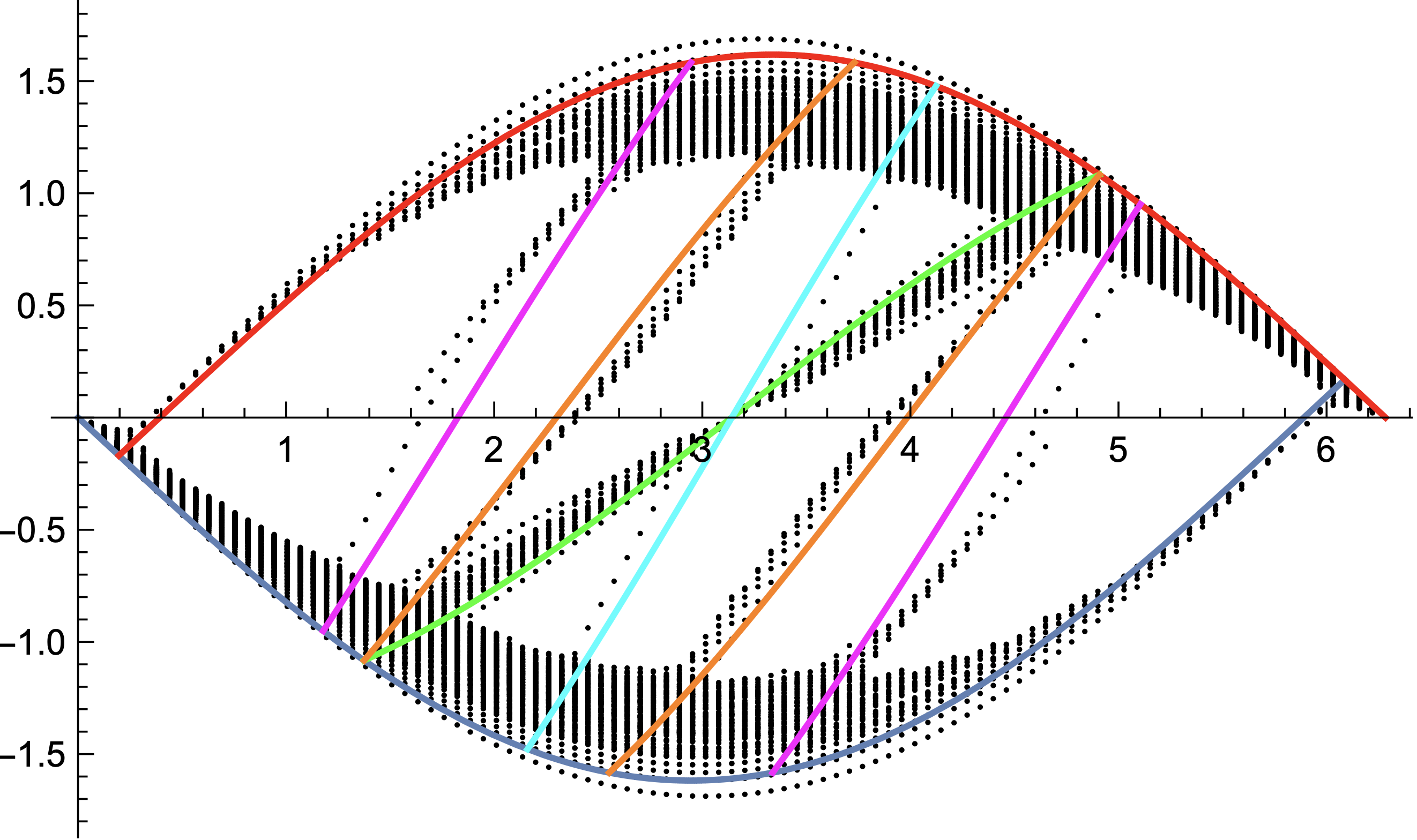}%
  \end{minipage}

  \legendabovecaption
  {%
    \legendentry{legBlack}{TCSA}
    \legendentry{legBlue}{The leading/subleading solution:
      $b_1^{(1)} = \omega^{6} + \omega^{54}$,
      $0 < \theta < \tfrac{31\pi}{16}$}
    \legendentry{legRed}{The leading/subleading:
      $b_2^{(1)} = \omega^{22} + \omega^{34}$,
      $\tfrac{\pi}{16} < \theta < 2\pi$}
    \legendentry{legGreen}{Second subleading:
      $b_3^{(1)} = \omega^{6} + \omega^{22}$,
      $\tfrac{7\pi}{16} < \theta < \tfrac{25\pi}{16}$}
    \legendentry{legOrange}{Third subleading (left):
      $b_4^{(1)} = \omega^{12} + \omega^{16} + \omega^{28}$,
      $\tfrac{7\pi}{16} < \theta < \tfrac{19\pi}{16}$}
  }%
  {%
    \legendentry{legOrange}{Third subleading (right):
      $b_5^{(1)} = 1 + \omega^{12} + \omega^{16}$,
      $\tfrac{13\pi}{16} < \theta < \tfrac{25\pi}{16}$}
    \legendentry{legMagenta}{Fourth subleading (left):
      $b_6^{(1)} = \omega^{16} + \omega^{22} + \omega^{24}$,
      $\tfrac{6\pi}{16} < \theta < \tfrac{15\pi}{16}$}
    \legendentry{legMagenta}{Fourth subleading (right):
      $b_7^{(1)} = \omega^{4} + \omega^{6} + \omega^{12}$,
      $\tfrac{17\pi}{16} < \theta < \tfrac{26\pi}{16}$}
    \legendentry{legCyan}{Fifth subleading:
      $b_8^{(1)} = \omega^{12} + \omega^{14} + \omega^{16}$,
      $\tfrac{11\pi}{16} < \theta < \tfrac{21\pi}{16}$}
  }

  \caption{%
    Real (left) and imaginary (right) parts of the first 200 eigenvalues of $D_{1+\sigma+\epsilon}(\lambda)$ 
    in the Ising model plotted on the interval $\theta\in(0,2\pi)$ with subleading lines fitted; $l=12$, truncation level 30, dimension 5001.
  }
  \label{fig:Ising_sub2}%
\end{figure}

The complete sets of exponents $b(i,n,k)$  are produced by a Mathematica notebook included in the ancillary files. Further properties of the solutions, which do not appear to be readily explainable in terms of cluster algebras, are the fact that the imaginary parts of the subleading defect ground energies are all located between the leading solution and the complex conjugated one that gives the first subleading solution~\codecheck{e8:towers}. Moreover, for ${\cal D}_{1+\sigma}$ all intersections of the real parts are at multiples of $\pi/16$.

\begin{figure}[tb]
  \centering
  \begin{minipage}[t]{0.49\textwidth}
    \centering
    \safeincludegraphics[width=\linewidth]{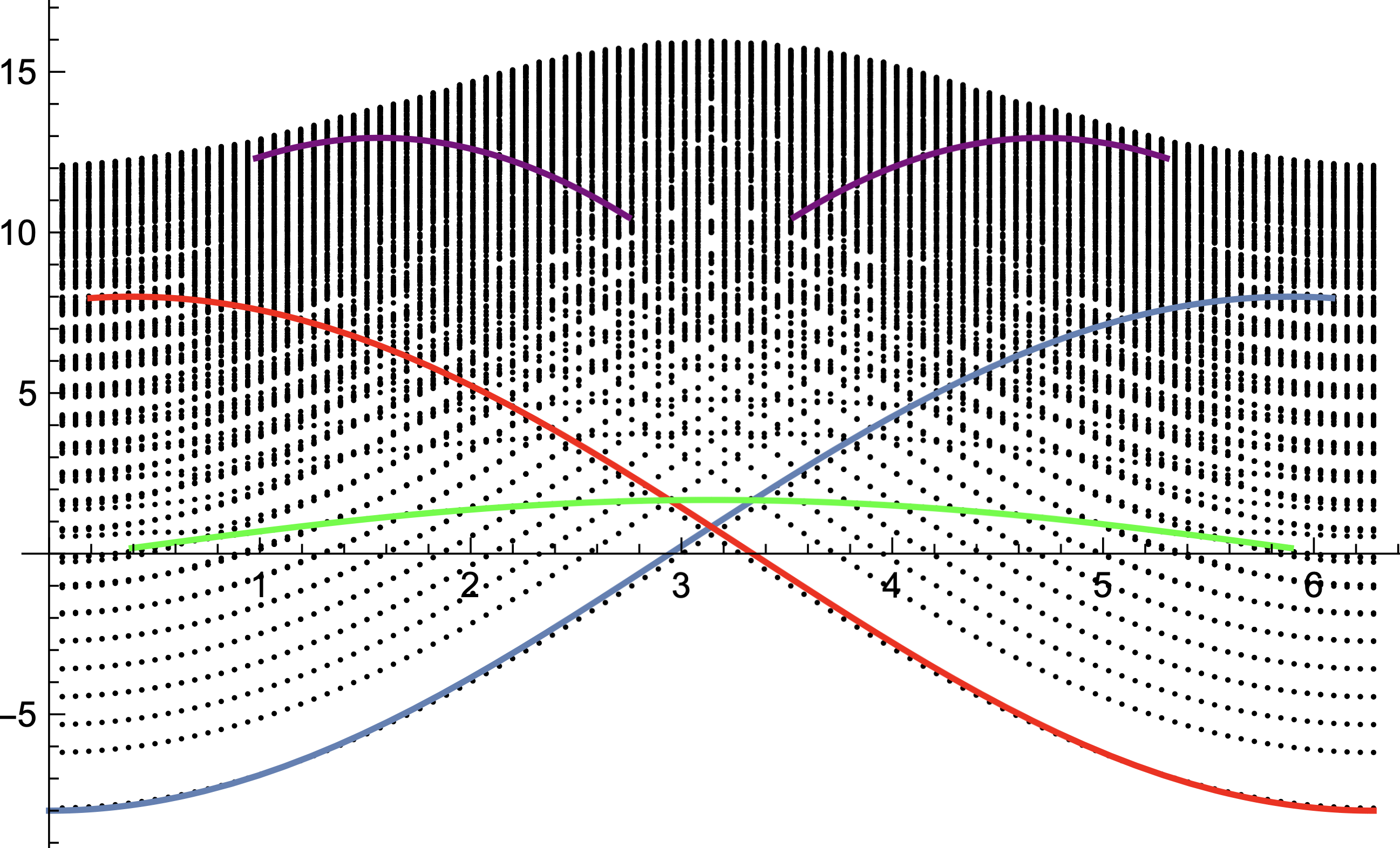}%
  \end{minipage}%
  \hfill
  \begin{minipage}[t]{0.49\textwidth}
    \centering
    \safeincludegraphics[width=\linewidth]{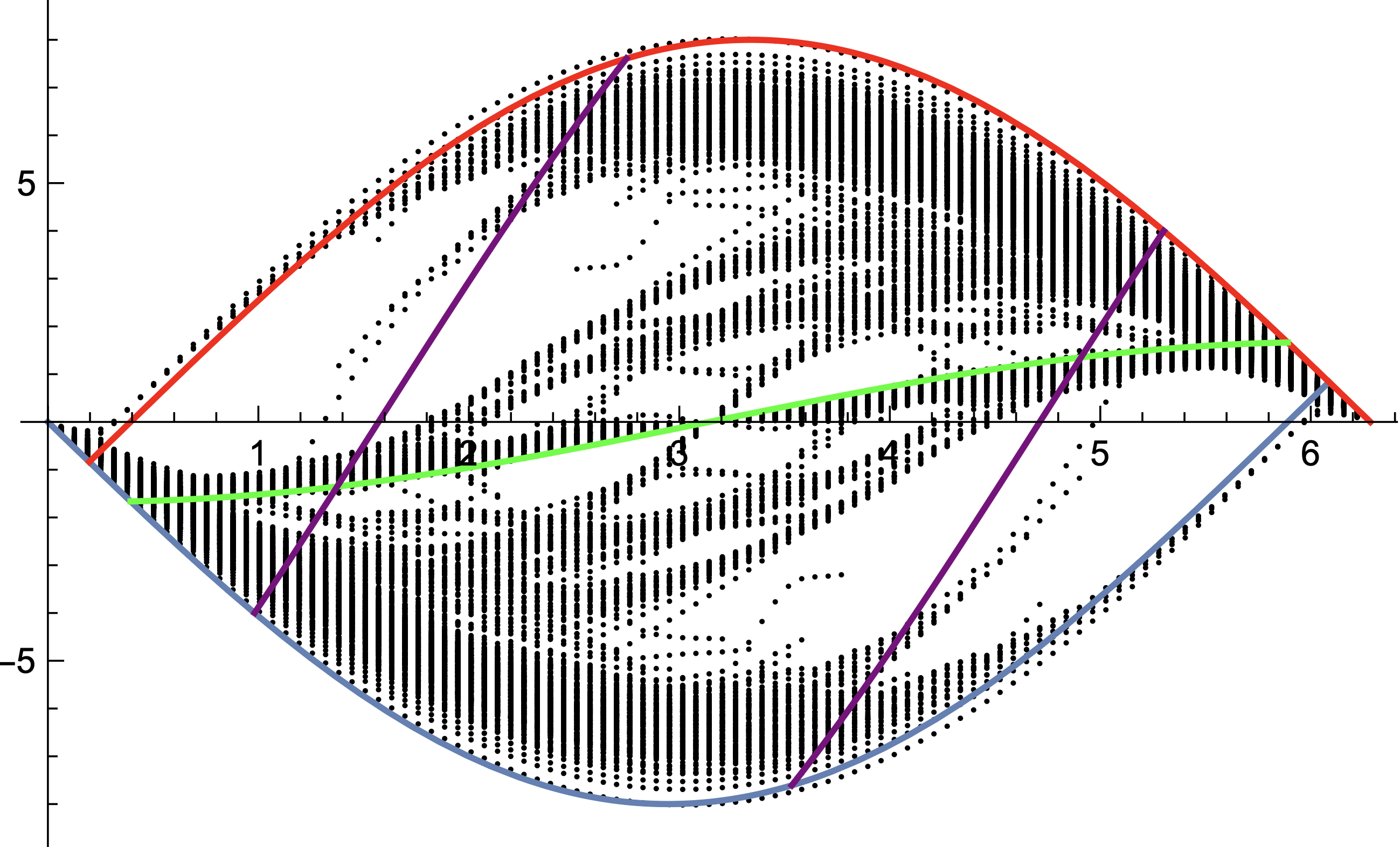}%
  \end{minipage}

  \legendabovecaption
  {%
    \legendentry{legBlack}{TCSA}
    \legendentry{legBlue}{The leading/subleading solution:
      $b_1^{(7)} = \omega + \omega^{-1}$,
      $0 < \theta < \tfrac{31\pi}{16}$}
    \legendentry{legRed}{The leading/subleading:
      $b_2^{(7)} = \omega^{27} + \omega^{29}$,
      $\tfrac{\pi}{16} < \theta < 2\pi$}
  }%
  {%
    \legendentry{legGreen}{Second subleading:
      $b_3^{(7)} = \omega + \omega^{27}$,
      $\tfrac{\pi}{8} < \theta < \tfrac{15\pi}{8}$}
    \legendentry{legPurple}{Third subleading (left):
      $b_4^{(7)} = \omega^{11} + \omega^{23} + \omega^{25} + \omega^{27}$,
      $\tfrac{5\pi}{16} < \theta < \tfrac{14\pi}{16}$}
    \legendentry{legPurple}{Third subleading (right):
      $b_5^{(7)} = \omega + \omega^{3} + \omega^{5} + \omega^{17}$,
      $\tfrac{18\pi}{16} < \theta < \tfrac{27\pi}{16}$}
  }

  \caption{%
    Real (left) and imaginary (right) parts of the first 400 eigenvalues of $D_{1+2\sigma+\epsilon}(\lambda)$ 
    in the Ising model plotted on the interval $\theta\in(0,2\pi)$ with subleading lines fitted; $l=12$, truncation level 24, dimension 2639.
  }
  \label{fig:Ising_sub3}%
\end{figure}

We tested the above theoretical solution for the subleading defects on TCSA numerics. 
In figures \ref{fig:Ising_sub1}, \ref{fig:Ising_sub2}, \ref{fig:Ising_sub3} 
we present TCSA results next to the theoretical fits for the three defects introduced in Section \ref{sec:ising} -- those  with the $E_{8}$ labels $1,7,8$.
On the plots  we only put in the subleading lines that we could clearly identify  in the TCSA data.
As the real parts of $f_{i}$ get larger it becomes harder to identify them from TCSA data as in general TCSA errors grow with the energy level.  

From the plots for imaginary parts it is easy to identify the leading and the first subleading exponents (the blue and the red lines). While the two lines are continuous their roles as the leading and the first subleading defects swap 
at the anti-Stokes ray $\theta=\pi$. This can be clearly seen 
from the plots of the real parts. Further subleading defects  appear as lines that start or finish on the leading and  the first subleading solutions. Since the imaginary part of the free energy density is the same for the entire tower of states in the  defect Hamiltonian we find the plots for the imaginary parts more useful for the identification of the subleading defects than the plots of the real parts. 
The apparent  thickening of such lines in the TCSA data should be attributed to the finite size and truncation corrections. 

\section{Further examples}
\label{sec:examples}

\subsection{Two coupling flows in Lee-Yang model}
\label{sec:LY-2par}

There are at least two apparently different physical set-ups in which we can have two parameter (= two coupling) flows in Lee-Yang. 

These are the composition of two defects of type $D_\tau$, each with a one-parameter family of flows, that is  
$D_\tau(\lambda) \cdot D_\tau(\lambda')$, or the flows on the superposition of 
a defect of type $1$ and a defect of type $D_\tau$, $D_1 \plus D_\tau$, where the two parameters are the coupling to a defect-changing operator acting between the two simple defects, as well as the coupling to the separate perturbation of the $D_\tau$ defect.

These are in fact the same space, and we can identify the parameters as follows. Calculating the fusion ${\cal D}_\tau(\lambda) {\cal D}_\tau(\lambda')$ by applying (\ref{fusion_couplings}) we obtain 
\begin{eqnarray}
&&\lambda_{\tau\tau} = \frac{1+\sqrt{5}}{2}(\lambda + \lambda') \, , \nonumber \\
&& \Lambda_{1\tau}=\lambda_{1\tau}\lambda_{\tau 1} = c_{\phi\phi}^\mathbf{1}\Bigl(\lambda^2 + (\lambda')^2 +  \frac{1+\sqrt{5}}{2}\lambda\lambda'\Bigr)
    \end{eqnarray}
where $\lambda_{\tau\tau}$, $\lambda_{\tau 1}$, $\lambda_{1\tau}$ are the couplings in the perturbed 
 defect $D_{1+\tau}(\Lambda_{1\tau}, \lambda_{\tau\tau})$, where for brevity we mark the underlying topological defect  $D_1 \plus D_\tau$ by $1+\tau$. Also in the above the constant $c_{\phi\phi}^\mathbf{1}$ is given in (\ref{eq:LYcc-conventions}). 
The inverse map is (up to interchanging $\lambda$ and $\lambda'$)
\begin{equation}
    \lambda = \frac{a+ \sqrt{a^2 - 4b}}{2} \, , \quad 
     \lambda' = \frac{a- \sqrt{a^2 - 4b}}{2}
\end{equation}
where 
\begin{equation}
a=\frac{2\lambda_{\tau\tau}}{1+\sqrt{5}} \, , \quad 
b=-\frac{2\Lambda_{1\tau}}{c_{\phi\phi}^\mathbf{1}(3-\sqrt{5})} + \lambda_{\tau\tau}^2 \, . 
    \end{equation}
Knowing the IR fixed points for each of the fused defects translates into a phase diagram for the $D_{1+\tau}(\Lambda_{1\tau}, \lambda_{\tau\tau})$ defect. Generically it flows to the identity defect except for the following cases. On the parabola 
\begin{equation}
\Lambda_{1\tau} =  \frac{c_{\phi\phi}^\mathbf{1}}{2}(3-\sqrt{5})\lambda^{2}_{\tau\tau}
    \end{equation}
either $\lambda=0$ or $\lambda'=0$ and the fused defect flows to ${\cal D}_{\tau}$.
Similarly, the conditions ${\rm Arg}(\lambda)=\pi$, ${\rm Arg}(\lambda')=\pi$ define two subspaces on which the fused defect asymptotes to a degenerate identity defect with the vacuum energies given by a complex conjugate pair. 
These subspaces have a non-trivial intersection on which the vacuum contains two conjugate pairs. 

\begin{figure}[tb]
\begin{subfigure}{.3\textwidth}
    \centering
\includegraphics[width=.9\linewidth]{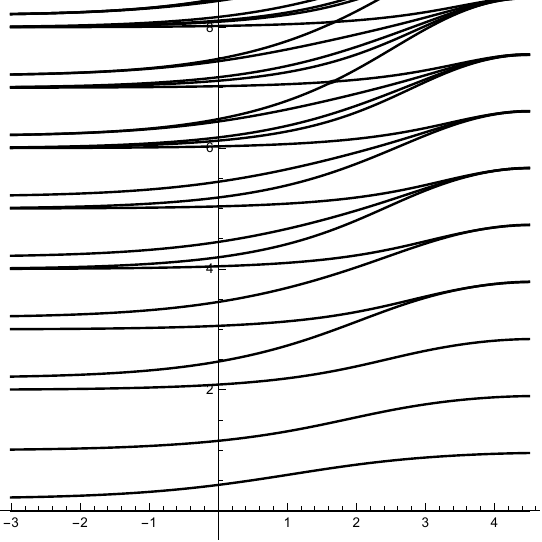}
\caption{$\lambda'=0$
}
    \label{fig:LYplot3a}
\end{subfigure}
\begin{subfigure}{.3\textwidth}
    \centering
\includegraphics[width=.9\linewidth]{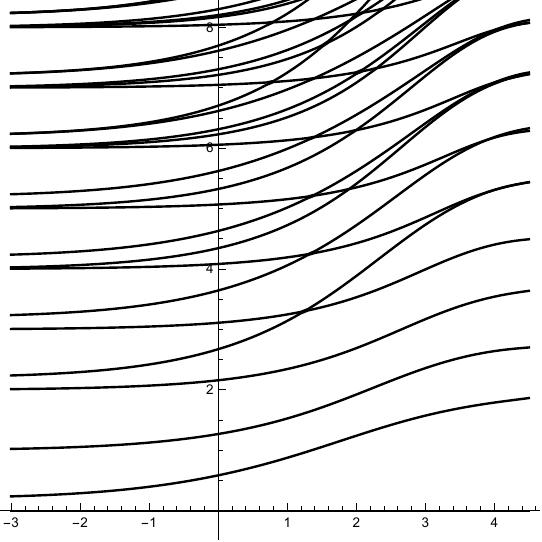}
\caption{$\lambda'=\lambda$
}
    \label{fig:LYplot3b}
\end{subfigure}
\begin{subfigure}{.3\textwidth}
    \centering
\includegraphics[width=.9\linewidth]{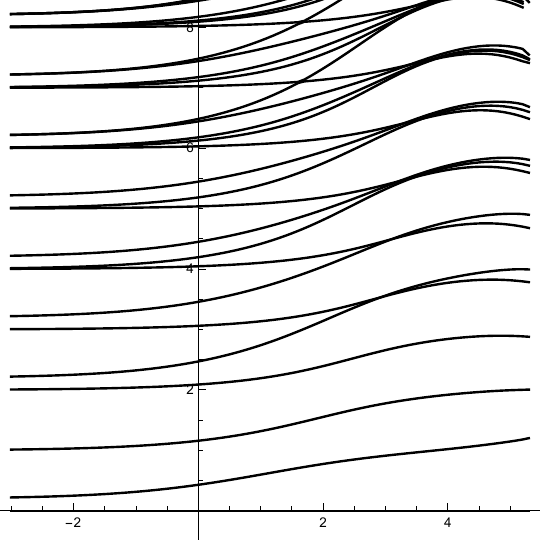}
\caption{$\lambda'=\lambda/10$
}

    \label{fig:LYplot3c}
\end{subfigure}
    \caption{The first 30 eigenvalues (with ground state subtracted) of the Hamiltonian for 
    $D_\tau(\lambda)\cdot D_\tau(\lambda')$ on a strip with boundary conditions $(1,1)$ plotted against $\log(\lambda)$.
    TCSA truncated to level 24 with 611 states. }
    \label{fig:YLplots3}
\end{figure}

The fusion of ${ D}_\tau(\lambda)$ with ${ D}_\tau(\lambda')$ can be 
also studied using TCSA.
When we place the fused defect  on a strip with $(1,1)$ boundary conditions we obtain a TCSA Hamiltonian acting on the space $V_1 \plus V_\tau$. In Figure \ref{fig:YLplots3} 
we see three cases: when $\lambda'=0$, the flow is to the ${ D}_{\tau}$ defect; when $\lambda=\lambda'$ the flow is to the ${ D}_{1}$ defect, when $0<\lambda'<\lambda$, the flow has a crossover region. The latter is visible in Figure \ref{fig:LYplot3c}, where the spectrum first approaches that of the $\tau$ defect, and then flows further to the $1$ defect, which we interpret as an RG flow which approaches close to the ${ D}_{\tau}$ fixed point but then is attracted to the ${ D}_{1}$ defect.

\subsection{The tricritical Ising model and \texorpdfstring{$E_7$}{E7}}
\label{sec:TCIM}

\begin{table}[b] 
\centering
\begin{tabular}{|c|c|c|c|c|c|c|c|}
\hline
\rule{0pt}{4ex}  \rule[-3ex]{0pt}{0pt} Kac table indices $(r,s)$  & (1,1) & (1,2) &(1,3)& (1,4)&(2,2)&(2,1)\\
\hline
\rule{0pt}{4ex}  \rule[-3ex]{0pt}{0pt} Symbol  &1 & $\epsilon$ & $\epsilon'$ & $\epsilon''$ & $\sigma$ & $\sigma'$\\
\hline
\end{tabular}
\caption{Primary field labels in tricritical Ising model.}
\label{table:TIM}
\end{table}

We next take up $(1,2)$-defect flows in the tricritical Ising model that is $M(4,5)$. For this model, like for the Ising model, we will  use the special notation for the primary fields that is summarised in Table \ref{table:TIM}. 
The thermodynamic primaries $1,\epsilon,\epsilon',\epsilon''$ form a fusion subring, these primaries all transform as  doublets under the simple current $\epsilon''$. The two magnetic primaries: $\sigma$, $\sigma'$ each transform as a singlet under the action of $\epsilon''$. 

The quiver for a generic  topological defect perturbed by $(1,2)$-fields is given by:
\begin{equation}
    \centering
   \begin{tikzpicture}[>=latex]
\coordinate (A) at (0,0);
\coordinate (B) at (2,0);
\coordinate (B2) at (2,-0.1);
\coordinate (C) at (4,0);
\coordinate (D) at (6,0); 
\coordinate (E) at (9,0);
\coordinate (E3) at (9,-0.1);
\coordinate (F) at (11,0);

\begin{scope}[very thick,decoration={
    markings,
    mark=at position 0.55 with {\arrow{>}}}
    ] 

\draw[cyan, very thick,postaction={decorate}] (A)  to[bend right] (B);
\draw[cyan, very thick,postaction={decorate}] (B)  to[bend right] (C);
\draw[cyan, very thick,postaction={decorate}] (B)  to[bend right] (A);
\draw[cyan, very thick,postaction={decorate}] (C)  to[bend right] (B);
\draw[cyan, very thick,postaction={decorate}] (C)  to[bend right] (D);
\draw[cyan, very thick,postaction={decorate}] (D)  to[bend right] (C);
\draw[cyan, very thick,postaction={decorate}] (F)  to[bend right] (E);
\draw[cyan, very thick,postaction={decorate}] (E)  to[bend right] (F);
\end{scope}
\begin{scope}[very thick,decoration={
    markings,
    mark=at position 0.8 with {\arrow{>}}}
    ] 

    \node (E2) at (9.1,0) {};
\draw[cyan, very thick,postaction={decorate}] (E2) to[out=210, in=150, looseness=26] (E2);%

\end{scope}
\fill[black] (A)circle (2pt);
\fill[black] (B)circle (2pt);
\fill[black] (C)circle (2pt);
\fill[black] (D) circle (2pt);
\fill[black] (E)circle (2pt);
\fill[black] (F)circle (2pt);
\node at (A) [below left] {$1$} ;
\node at (B2) [below] {$\epsilon$} ;
\node at (C) [below ] {$\epsilon'$} ;
\node at (D) [below ] {$\, \, \, \, \epsilon''$} ;
\node at (E3) [below ] {$\, \sigma$} ;
\node at (F) [below] {$\, \, \, \, \sigma'$} ;
\end{tikzpicture}
\end{equation}
It has two disconnected parts due to the  ${\mathbb Z}_{2}$-charge selection rules. 
The coupling maps for a quiver representation are denoted as 
 \begin{equation}
     h_{ij}:V_{j} \to V_{i} \, , \quad i,j\in \{1,\epsilon,\epsilon',\epsilon'',\sigma,\sigma'\}\, .
 \end{equation}
The ${\mathbb Z}_{2}$ symmetry charge is the topological defect $D_{\epsilon''}$. The defect $D_{\sigma}$ is invariant under fusion with $D_{\epsilon''}$. 
In particular, in the terminology of \cite{Antinucci:2024izg}, $D_{\sigma}$ is symmetry reflecting as it allows a junction with $D_{\epsilon''}$. 
The $(1,2)$-defect field $\psi_{\epsilon}^{\sigma\leftarrow \sigma}$ 
is odd under this charge. Let us denote the defect operator corresponding to $D_{\sigma}$ deformed by  $\psi_{\epsilon}^{\sigma\leftarrow \sigma}$ 
 as ${\cal D}_{\sigma}(\lambda)$. 
The  boundary flow corresponding to ${\cal D}_{\sigma}(\lambda)$ has been known for some time \cite{Affleck_2000, Fredenhagen:2002qn, Fredenhagen:2003xf}, but to the best of our knowledge, apart from the exact $g$-function of \cite{Dorey:2005ak} (Section~\ref{ssec:E7lishman}), has not been described analytically. In this section we will show how one can find the IR fixed point for this flow using fusion relations. The latter will also involve  a $(1,2)$ chiral deformation of  $D_{1}\plus D_{\epsilon}$ for which we will also obtain the IR fixed point. We denote the corresponding perturbed defect operator as ${\cal D}_{1+\epsilon}(\lambda')$ where $\lambda' = h_{1\epsilon}h_{\epsilon 1}$. Throughout, $\lambda$ denotes the coupling of ${\cal D}_\sigma$ and $\lambda'$ that of ${\cal D}_{1+\epsilon}$.

 The $\mathbb{Z}_{2}$ action in our normalisations, for both defects is given by 
 \begin{equation} \label{TIM_reflection1}
    {\cal D}_{\epsilon''} {\cal D}_{\sigma}(\lambda) =  {\cal D}_{\sigma}(-\lambda) \ ,
\quad
      {\cal D}_{\epsilon''} {\cal D}_{1+\epsilon}(\lambda') =  {\cal D}_{\epsilon'' + \epsilon'}\left(\tfrac{3}{7}\lambda'\right) \ ,
\end{equation}
where the deformed defect operator ${\cal D}_{\epsilon'' + \epsilon'}(\nu)$ is specified by the coupling $\nu=h_{\epsilon''\epsilon'}h_{\epsilon'\epsilon''}$. The factor $\tfrac37$ is a ratio of fusing matrix elements, and it refers to the normalisation \eqref{2pt_norm} of the defect fields. In the fusion relations we prefer to keep ${\cal D}_{\epsilon''}$ as a separate factor to make the identical deformed defects visible and to make the fusion of the entire relation with ${\cal D}_{\epsilon''}$ more easily implementable.
We are going to derive a closed set of fusion relations for the two defect operators: ${\cal D}_{\sigma}(\lambda)$, ${\cal D}_{1+\epsilon}(\lambda')$. Using our general method we first derive the following relations which are presented
in pairs of conjugate relations 
\begin{subequations}\label{TIMrel_all}
\begin{align} 
{\cal D}_{\sigma}(\lambda) {\cal D}_{\sigma}(\pm i\lambda) 
&= {\cal D}_{1+\epsilon}(\pm iC\lambda^2) + {\cal D}_{\epsilon''}{\cal D}_{1+\epsilon}(\mp iC\lambda^2) \, ,
\label{TIMrel1}
\\
{\cal D}_{\sigma}(\lambda) {\cal D}_{\sigma}(e^{\mp i\frac{9\pi}{10}}\lambda) 
&= 
{\cal D}_{1} + {\cal D}_{\epsilon''}{\cal D}_{1+\epsilon+\epsilon'}(d_1 e^{\pm i\frac{\pi}{10}}\lambda^2, d_2 e^{\pm i\frac{\pi}{10}}\lambda^2)\, , 
\label{TIMrel3}
\\
    {\cal D}_{1+\epsilon}(\lambda') {\cal D}_{1+\epsilon}(e^{\pm i\frac{4\pi}{5}}\lambda') 
&= 
{\cal D}_{1+\epsilon}(e^{\mp i\frac{3\pi}{5}}\lambda') + 
 {\cal D}_{1+\epsilon+\epsilon'}(2e^{\pm i\frac{2\pi}{5}}\lambda', Be^{\pm i\frac{2\pi}{5}}\lambda') \, ,
\label{TIMrel5}
\end{align}
\end{subequations}
where ${\cal D}_{1+\epsilon+\epsilon'}(\mu_1, \mu_2) $  is specified by 
$\mu_{1}=h_{1\epsilon}h_{\epsilon 1}$, $\mu_{2}=h_{\epsilon'\epsilon}h_{\epsilon\epsilon'}$ and 
\begin{equation}
C=\frac{\sqrt{5}\Gamma^{2}(3/5)}{2^{2/5}\sqrt{\pi}\Gamma(7/10)}
\ , \quad
d_1=2C
\ , \quad
d_2=\frac{\sqrt{20-8\sqrt{5}}}{3}
\ , \quad
B=\frac{2d_2}{d_1}=\frac{\sqrt{20-8\sqrt{5}}}{3C}
\ .
\end{equation}

We can combine relations (\ref{TIMrel3}) and (\ref{TIMrel5}) to exclude the operator ${\cal D}_{1+\epsilon+\epsilon'}(\mu_1, \mu_2) $. This gives the relation 
\begin{equation} \label{TIM_rel_combo}
    {\cal D}_{\sigma}(\lambda) {\cal D}_{\sigma}(\lambda e^{-i\frac{9\pi}{10}}) +{\cal D}_{\epsilon''}{\cal D}_{1+\epsilon}( e^{-i\frac{9\pi}{10}} C\lambda^2) = {\cal D}_{1} + {\cal D}_{\epsilon''}{\cal D}_{1+\epsilon}( e^{-i\frac{3\pi }{10}} C\lambda^2)
{\cal D}_{1+\epsilon}( i C\lambda^2)  \, .
\end{equation}

We now focus on relations (\ref{TIMrel1}) and (\ref{TIM_rel_combo}) that involve only two types of deformed defects: ${\cal D}_{\sigma}(\lambda)$, ${\cal D}_{1+\epsilon}(\lambda')$. We analyse the asymptotic behaviour of these two operators under the assumption that the asymptotic free energy density for ${\cal D}_{1+\epsilon}(\lambda')$ has a single branch cut on the negative real axis while  for ${\cal D}_{\sigma}(\lambda)$ we have two branch cuts that give the complete imaginary axis on the $\lambda$-plane. These assumptions 
give rise to the  asymptotic ansatz 
\begin{equation} \label{TIM_ansatz1}
    {\cal D}_{1+\epsilon}(r e^{i\theta})\sim  {\cal D}^{1+\epsilon}_{\ir} e^{\tau e^{i\frac{5[\theta]}{9}}} \, , \quad \tau = b r^{5/9} \to \infty %
\end{equation}
where ${\cal D}^{1+\epsilon}_{\ir}$ is a topological defect operator and $b$ is real and positive. The ansatz for the  other defect operator is 
\begin{equation} \label{TIM_ansatz2}
    {\cal D}_{\sigma}(r e^{i\theta}) \sim 
    \begin{cases} 
    {\cal D}_{\ir}^{+}\exp\big(te^{i\frac{10\theta}{9}}\big) & \theta \in \left(-\frac{\pi}{2},\frac{\pi}{2}\right) \\
  {\cal D}_{\ir}^{-}\exp\big(te^{i\frac{10(\theta-\pi)}{9}}\big) & \theta \in \left(\frac{\pi}{2},\pi\right) \\
   {\cal D}_{\ir}^{-}\exp\big(te^{i\frac{10(\theta+\pi)}{9}}\big) & \theta \in \left(-\pi,-\frac{\pi}{2}\right)
    \end{cases}
   \, ,  \quad t=ar^{10/9} \to \infty
\end{equation}
where ${\cal D}_{\ir}^{\pm}$ correspond to topological defects and $a$ is real and positive. It follows from (\ref{TIM_reflection1}) 
that 
\be
{\cal D}_{\epsilon''}{\cal D}_{\ir}^{-}={\cal D}_{\ir}^{+} \, .
\ee

\begin{figure}
               \centering
               \includegraphics[width=0.6\linewidth]{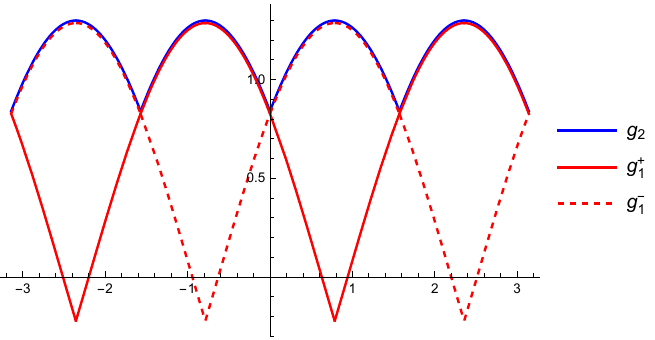}
               \caption{Real parts of the exponentials for the terms in the TIM  relation (\ref{TIMrel1}) plotted on the interval $\theta\in(-\pi,\pi)$. The blue line corresponds to the exponential on the left hand side and the two red lines (solid and dashed) to the two terms on the right hand side. The top line is a double line with red/blue colouring that demonstrates that the leading exponents are always the same on both sides of the equation.  }
               \label{fig:TIM_reals1}
           \end{figure}

As in the Ising model case we first target finding the asymptotics in the case when all defects in the fusion relations are away from the branch cuts.
Substituting the ans\"atze given by (\ref{TIM_ansatz1}) and (\ref{TIM_ansatz2}) into (\ref{TIMrel1}) and matching the leading terms we obtain the relation for the free energy density constants $a$ and $b$ 
\begin{equation}
    \label{mat_cond}
bC^{5/9}=2\cos\left(\tfrac{5\pi}{18}\right)a \,  .
\end{equation}
When (\ref{mat_cond}) is satisfied the real parts of the exponentials 
in (\ref{TIMrel1}) are given by the functions of $\theta={\rm arg}(\lambda)$ 
\begin{equation}
    g_{2}(\theta)=\cos\left(\tfrac{5}{9}[2\theta]\right) +\cos\left(\tfrac{5}{9}[2\theta+\pi]\right)\, , \qquad 
    g_{1}^{\pm}(\theta)=2\cos\left(\tfrac{5\pi}{18}\right)\cos\left(\tfrac{5}{9}\left[2\theta\pm\tfrac{\pi}{2}\right]\right)
\end{equation}
where, for the upper sign in \eqref{TIMrel1}, $g_{2}$ corresponds to the quadratic term on the left-hand side and $g_{1}^{\pm}$ to the terms ${\cal D}_{1+\epsilon}(\pm iC\lambda^2)$ on the right-hand side. These functions are depicted in Figure \ref{fig:TIM_reals1}.
The dominant terms correspond to the maximum function that is depicted by 
a thicker line on the plot. We see from the colouring of this line that the leading exponentials are balanced on both sides of the equation for all values of $\theta$. Matching the topological defect terms in front of the dominant exponentials we obtain the following relations 
\begin{align}
({\cal D}_{\ir}^{+})^2 &= {\cal D}^{1+\epsilon}_{\ir} \quad &&\text{  for  } -\frac{\pi}{2}<\theta <0 \, ,  
\nonumber \\
({\cal D}_{\ir}^{-})^2 &= {\cal D}^{1+\epsilon}_{\ir} \quad &&\text{  for  } \frac{\pi}{2}<\theta <\pi \, ,  
\nonumber \\
{\cal D}_{\ir}^{+} {\cal D}_{\ir}^{-}&= {\cal D}_{\epsilon''} {\cal D}^{1+\epsilon}_{\ir} \quad 
&&\text{  for  } \theta\in (-\pi,-\pi/2)\cup (0,\pi/2) \, .  
\end{align}

\begin{figure}[tb]
    \centering
    \includegraphics[width=0.6\linewidth]{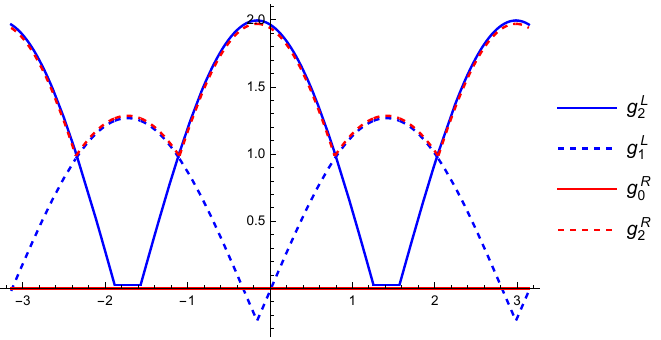}
    \caption{Real parts of the exponentials for the terms in the TIM  relation (\ref{TIM_rel_combo}) plotted on the interval $\theta\in(-\pi,\pi)$. The blue lines correspond to the terms on the left hand side and the red -- to the right hand side. The top line being a double colour demonstrates that the leading exponentials on both sides are the same.  }
    \label{fig:TIM_reals2}
\end{figure}

These relations are still not enough to pin down the asymptotic defects. 
To obtain more relations we next turn to analysing the asymptotic of (\ref{TIM_rel_combo}). The real parts of the exponentials for the four terms 
in this relation are given by 
\begin{equation}
\begin{split}
   & g_{2}^{L}(\theta)=\cos\left(
   \tfrac{5}{9}
   \left[2\theta\right]
   \right) + \cos\left(\tfrac{5}{9}\left[2\theta - \tfrac{9\pi}{5}\right]\right) \, , \\
   &g_{1}^{L}(\theta)
   =2\cos\left(\tfrac{5\pi}{18}\right)
   \cos\left(
   \tfrac{5}{9}\left[2\theta-\tfrac{9\pi}{10}\right]
   \right) \,, \qquad 
   g_{0}^{R}(\theta)=0 \, ,  \\
   & g_{2}^{R}(\theta)=2\cos\left(\tfrac{5\pi}{18}\right)
   ( \cos\left(
   \tfrac{5}{9}
   \left[2\theta-\tfrac{3\pi}{10}\right]
   \right) +  \cos\left( 
   \tfrac{5}{9}\left[2\theta+\tfrac{\pi}{2}\right]\right)\,)\;,
\end{split}
\end{equation}
where the top index refers to the side of the equation and the bottom to the number of perturbed defects fused in the corresponding term. 
The  plots of these functions are presented in Figure \ref{fig:TIM_reals2}. 
Matching the topological defects at the dominant terms we obtain 
\begin{equation}
\begin{split}
{\cal D}_{\ir}^{+} {\cal D}_{\ir}^{-}= {\cal D}_{\epsilon''} ({\cal D}^{1+\epsilon}_{\ir})^2 \quad &\mbox{  for  } \theta\in \left(-\pi,-\tfrac{15\pi}{20}\right)\cup\left(-\tfrac{7\pi}{20},\tfrac{\pi}{4}\right)\cup\left(\tfrac{13\pi}{20},\pi\right)\, ,
\\
{\cal D}_{\epsilon''} \big(({\cal D}^{1+\epsilon}_{\ir})^2 - {\cal D}^{1+\epsilon}_{\ir} \big) = 0 \quad &\mbox{  for  } \theta\in\left(-\tfrac{15\pi}{20},-\tfrac{7\pi}{20}\right)\cup\left(\tfrac{\pi}{4},\tfrac{13\pi}{20}\right) \, .
\end{split}
\end{equation}
The last relation implies 
\begin{equation} \label{TIMD1eps}
{\cal D}^{1+\epsilon}_{\ir} = {\cal D}_{1} 
\end{equation}
that pins down the end point of the flow for ${\cal D}_{1+\epsilon}(\lambda')$.
Substituting (\ref{TIMD1eps}) into  the rest of the relations gives two possible assignments for ${\cal D}_{\sigma}^{\pm}$
\begin{equation} \label{TIM_sig_asymp}
{\cal D}_{\ir}^{+} = {\cal D}_{1}\, , \enspace {\cal D}_{\ir}^{-}= {\cal D}_{\epsilon''} \quad \mbox{ or } \quad
{\cal D}_{\ir}^{-} = {\cal D}_{1}\, , \enspace {\cal D}_{\ir}^{+}= {\cal D}_{\epsilon''}  \, .
\end{equation}
Note that the above fusion relations are indifferent to the choice of sign of the coupling $\lambda$. Once the sign is fixed only one of the above  two alternatives is chosen.  The same IR fixed points for  ${\cal D}_{\sigma}(\lambda)$ have been proposed  in \cite{Affleck_2000, Fredenhagen:2002qn, Fredenhagen:2003xf}. The fixed points are also confirmed by TCSA numerics presented in Appendix \ref{appendix:TIM}.

The above analysis covers all arguments of $\lambda$ except for the subset 
\begin{equation} \label{TIM_except}
    \theta\in \big\{0,\pm \tfrac{\pi}{2},\pi \big\}\cup \big\{-\tfrac{15\pi}{20}, -\tfrac{7\pi}{20},\tfrac{\pi}{4},  \tfrac{13\pi}{20} \big\} 
\end{equation}
where the first subset on the right hand side are the exceptional values for (\ref{TIMrel1}) while the second subset contains those for (\ref{TIM_rel_combo}). 
The imaginary parts of the dominant exponentials have discontinuities at these points while at the same time one of the defects involved in the relations is put on the branch cut. Thus, to complete the solutions we put in separate ans\"atze for the asymptotic behaviour at the branch cuts:
\begin{equation}
\begin{split}
    {\cal D}_{1+\epsilon}(-C|\lambda|^2) 
    &\sim {\cal D}_{1}
    \left[{\rm exp}\left(2\cos\left(\frac{5\pi}{18}\right)te^{i\frac{5\pi}{9}}   \right) + {\rm exp}\left(2\cos\left(\frac{5\pi}{18}\right)te^{-i\frac{5\pi}{9}}   \right) \right] \, , 
 \\ 
     {\cal D}_{\sigma}(i|\lambda|) 
     &\sim {\cal D}_{\ir}^{+}\exp\left(te^{i\frac{5\pi}{9}}\right) +  {\cal D}_{\ir}^{-}\exp\left(te^{-i\frac{5\pi}{9}}\right) \, , 
 \\ 
     {\cal D}_{\sigma}(-i|\lambda|) 
     &\sim {\cal D}_{\ir}^{+}\exp\left(te^{-i\frac{5\pi}{9}}\right) +  {\cal D}_{\ir}^{-}\exp\left(te^{i\frac{5\pi}{9}}\right) \, . 
 \end{split}
 \end{equation}
Using these modified ans\"atze it is straightforward to check that at the exceptional points listed in (\ref{TIM_except}) the dominant terms match exactly including the imaginary parts of the free energy density.

The above asymptotics of RG flows are corroborated by the TCSA numerics which we put into Appendix \ref{appendix:TIM}.

\subsubsection[The \boldmath $E_7$ T-system]{The \boldmath $E_7$ T-system\codechecksection{sec:E7}}
 \label{sec:E7}
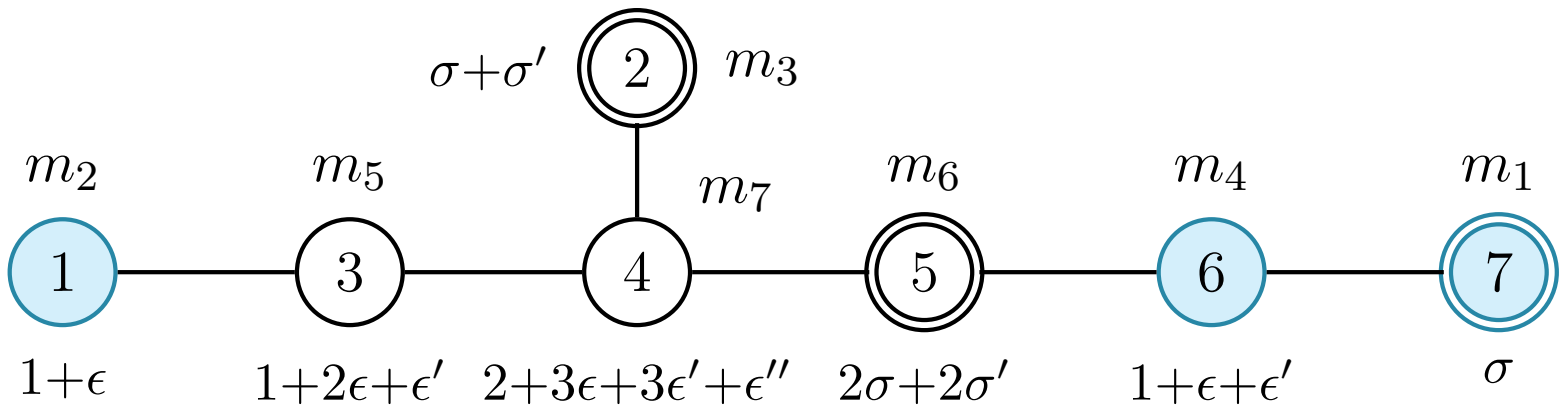
\begin{figure}[t]
\centering
\begin{tikzpicture}[x=1.9cm,y=1cm,
  nd/.style={circle,draw,thick,minimum size=7mm,inner sep=0pt,font=\small},
  hl/.style={nd,fill=cyan!15,draw=cyan!60!black},
  tw/.style={double,double distance=1.1pt}]
\node[hl] (n1) at (0,0) {1};
\node[nd] (n3) at (1,0) {3};
\node[nd] (n4) at (2,0) {4};
\node[nd,tw] (n5) at (3,0) {5};
\node[hl] (n6) at (4,0) {6};
\node[hl,tw] (n7) at (5,0) {7};
\node[nd,tw] (n2) at (2,1.35) {2};
\draw[thick] (n1)--(n3)--(n4)--(n5)--(n6)--(n7); \draw[thick] (n4)--(n2);
\foreach \n/\c in {n1/1{+}\epsilon, n3/1{+}2\epsilon{+}\epsilon', n4/2{+}3\epsilon{+}3\epsilon'{+}\epsilon'',
  n5/2\sigma{+}2\sigma', n6/1{+}\epsilon{+}\epsilon', n7/\sigma}
  {\node[below=2pt,font=\footnotesize] at (\n.south) {$\c$};}
\foreach \n/\m in {n1/m_2, n3/m_5, n5/m_6, n6/m_4, n7/m_1}
  {\node[above=1pt,font=\small] at (\n.north) {$\m$};}
\node[above right,font=\small] at (n4.north east) {$m_7$};
\node[right=2pt,font=\small] at (n2.east) {$m_3$}; \node[left=2pt,font=\footnotesize] at (n2.west) {$\sigma{+}\sigma'$};
\end{tikzpicture}
\caption{The $E_7$ Dynkin diagram with the topological defect $X_a$ underlying the perturbed defect $T_a$ of each node (below) and the corresponding particle of the $E_7$ scattering theory (above). The three shaded nodes are the defects ${\cal D}_\sigma$, ${\cal D}_{1+\epsilon}$ and ${\cal D}_{1+\epsilon+\epsilon'}$ of section~\ref{sec:TCIM}. The double circles mark the nodes with $n_a=1$ in \eqref{eq:E7-Tsystem}, whose defects are odd under $\lambda\to-\lambda$.}
\label{fig:E7}
\end{figure}

The fusion relations 
\eqref{TIMrel_all}
are part of a larger closed system, just as their Ising counterparts were found in section~\ref{sec:E8_1} to close to the $E_8$ T-system.
Applying the same procedure,
we find seven perturbed defects, labelled by the nodes of the $E_7$ Dynkin diagram (figure~\ref{fig:E7}), whose fusions realise the level 2 T-system of type $E_7$, twisted by the $\mathbb{Z}_2$ charge ${\cal D}_{\epsilon''}$. This parallels the Ising case. The bulk perturbation of the tricritical Ising model by the non-chiral primary field $\epsilon=\phi_{1,2}$ is described by the $E_7$ scattering theory \cite{Christe:1989ah,Fateev:1990hy,Klassen:1989ui,Klassen:1990dx}, and the model has the coset description
$M(4,5)\simeq \frac{(E_7)_1\times(E_7)_1}  {(E_7)_2}$.

As in \eqref{eq:Tdef}, we set
\be\label{eq:E7-Tdef}
T_7(u):={\cal D}_\sigma\big(e^{i\pi u/20}\lambda\big)\,,\qquad J:={\cal D}_{\epsilon''}\,,
\ee
so that \eqref{TIM_reflection1} reads $T_7(u+20)=J\,T_7(u)$. Since the asymptotics \eqref{TIM_ansatz2} depend on $\lambda^{10/9}$, a unit step $u\to u+1$ multiplies the exponent by $e^{i\pi/18}=e^{i\pi/h}$, where $h=18$ is the Coxeter number of $E_7$.
For the other nodes, $T_a(u)$ is obtained from $T_a(0)$ by multiplying every coupling by $e^{i\pi u/20}$. The defects supported on the component $\{1,\epsilon,\epsilon',\epsilon''\}$ of the quiver depend on the couplings only through products of an even number of them, hence on $e^{i\pi u/10}\lambda^2$. In particular,
\be\label{eq:E7-T16}
T_1(u)={\cal D}_{1+\epsilon}\big(Ce^{i\pi u/10}\lambda^2\big)\,,\qquad
T_6(u)={\cal D}_{1+\epsilon+\epsilon'}\big(d_1e^{i\pi u/10}\lambda^2,\,d_2e^{i\pi u/10}\lambda^2\big)\,.
\ee
Starting from ${\cal D}_\sigma$, the mechanism \eqref{eq:ses} gives the six fusion relations
\begin{subequations}\label{eq:E7-construction}
\begin{align}
&T_6(u):&
T_7(u+1)\,T_7(u-1)&=J+T_6(u)\,,\label{eq:E7c6}\\
&T_1(u):&
T_7(u+5)\,T_7(u-5)&=T_1(u)+J\,T_1(u+10)\,,\label{eq:E7c1}\\
&T_5(u):&
T_7(u+2)\,T_6(u-1)&=J\,T_7(u-2)+T_5(u)\,,\label{eq:E7c5}\\
&T_4(u):&
T_7(u+3)\,T_5(u-1)&=J\,T_6(u-2)+T_4(u)\,,\label{eq:E7c4}\\
&T_3(u):&
T_1(u+1)\,T_1(u-1)&=1+T_3(u)\,,\label{eq:E7c3}\\
&T_2(u):&
T_7(u+4)\,T_1(u-3)&=J\,T_7(u-8)+T_2(u)\,,\label{eq:E7c2}
\end{align}
\end{subequations}
where $1\equiv{\cal D}_1$. The relations for $T_6$ and $T_1$ are \eqref{TIMrel3}, multiplied by $J$, and \eqref{TIMrel1}, while the other four are new. The topological content of each new defect follows from the fusion rules; for example, in \eqref{eq:E7c5} we have $\sigma(1+\epsilon+\epsilon')-\sigma=2\sigma+2\sigma'$. The defects on the nodes $2,5,7$ are supported on the component $\{\sigma,\sigma'\}$ of the quiver and are odd under $\lambda\to-\lambda$. They sit at exactly the nodes whose fundamental representation is odd under the centre $\mathbb{Z}_2$ of the simply connected group $E_7$, such as the $\mathbf{56}$ at node $7$.

With these seven defects at hand, we find that they commute and satisfy
\be\label{eq:E7-Tsystem}
T_a(u+1)\,T_a(u-1)=J^{\,n_a}+\prod_{b=1}^7T_b(u)^{I_{ab}}\,,\qquad n_a=\begin{cases}1\,,&a=2,5,7\,,\\0\,,&a=1,3,4,6\,,\end{cases}
\ee
where $I_{ab}$ is the incidence matrix of the $E_7$ Dynkin diagram.   Explicitly, with $T_a^\pm:=T_a(u\pm1)$ and $T_a:=T_a(u)$,
\begin{align}\label{eq:E7-Tsystem-explicit}
T_7^+T_7^-&=J+T_6\,, & T_6^+T_6^-&=1+T_5T_7\,, & T_5^+T_5^-&=J+T_4T_6\,, & T_4^+T_4^-&=1+T_2T_3T_5\,,\nonumber\\
T_3^+T_3^-&=1+T_1T_4\,, & T_2^+T_2^-&=J+T_4\,, & T_1^+T_1^-&=1+T_3\,. &&
\end{align}
As for $E_8$, we established each of these relations directly: the fusion of $T_a(u+1)$ with $T_a(u-1)$ has a subrepresentation isomorphic to $J^{\,n_a}$, whose quotient is isomorphic to the fusion of the neighbouring defects (see the companion website~\codecheck{e7:t7}).
On states where $J$ acts as $1$  \eqref{eq:E7-Tsystem} is the untwisted level 2 $E_7$ T-system \cite{Kuniba:1993cn,Kuniba:2010ir}. The periodicity
\be\label{eq:E7-period}
T_a(u+20)=J^{\,n_a}\,T_a(u)
\ee
is Zamolodchikov's period $h+2=20$ \cite{Zamolodchikov:1991et}.
In this notation \eqref{TIMrel5} reads
\be\label{eq:E7-TIMrel5}
T_1(u-4)\,T_1(u+4)=T_1(u+10)+T_6(u)\,.
\ee
Here \eqref{eq:E7-TIMrel5} is the first relation of the $A_2^{(2)}$ system for $\mathcal D_{1+\epsilon}$, see \eqref{eq:concl-A22} below for more on this. Its shifts in $u$ are $\pm4$, since the coupling is quadratic in that of $\mathcal D_\sigma$. In Ising the corresponding shifts in \eqref{eq:T-rel4} are $\pm6$. The unit shifts in \eqref{eq:E7c3} and \eqref{eq:T-rel1} give additional relations of the exceptional systems. Continuing the $A_2^{(2)}$ chain gives a quartic relation analogous to the cubic \eqref{Ising_rel_cubic}. For this quartic, write $\lambda'=C e^{i\pi u/10}\lambda^2$ as in \eqref{eq:E7-T16} and set $X_k:=T_1(u+2k)=\mathcal D_{1+\epsilon}(e^{i\pi k/5}\lambda')$. Then
\begin{align}\label{eq:TIMq2}
&X_{-4}X_{-2}X_2X_4+X_{-4}+X_4+X_{-1}X_1+J\,(X_{-2}X_{-1}+X_1X_2)\nonumber\\
&\qquad=J+J\,X_{-1}X_1X_5+X_{-2}X_{-1}X_4+X_{-4}X_1X_2+X_{-4}X_4X_5\,.
\end{align}
It is the truncation $T^{(4)}(\lambda')=J\,T^{(3)}(-\lambda')$ of this chain. We checked the quartic as an exact identity of the Laurent solution of \eqref{eq:E7-Tsystem} at all shifts in both sectors $J=\pm1$~\codecheck{e7:quartic}.
The leading asymptotics follow as in \eqref{eq:PF1}, \eqref{eq:PF2}. Near $\theta=\arg\lambda=0$ we take
\be\label{eq:E7-leading}
T_a(0)\sim{\cal D}_{\ir,a}\,\exp\!\Big(\frac{f_a}{f_7}\,t\,e^{i\tfrac{10}{9}\theta}\Big)={\cal D}_{\ir,a}\,\exp\big(f_a\,\lambda^{10/9}\big)\,,
\ee
with $t$ as in \eqref{TIM_ansatz2} and $f_7$ equal to the constant $a$ there (note the sign convention, opposite to that of \eqref{eq:E8-leading}). Assuming, as for ${\cal D}_\sigma=T_7$, that no $T_a$ has an anti-Stokes ray for $|\theta|<\pi/2$, and that all $f_a$ have the same sign as $f_7>0$, the term $J^{\,n_a}$ is then subleading, and matching the leading terms gives $2\cos\frac{\pi}{18}\,f_a=\sum_bI_{ab}f_b$ and ${\cal D}_{\ir,a}^2=\prod_b{\cal D}_{\ir,b}^{I_{ab}}$. The first relation fixes
\be\label{eq:E7-masses}
\frac{f_a}{f_7}=\frac{m_{i(a)}}{m_1}\,,
\ee
where $m_{i(a)}$ is the mass of the particle of the $E_7$ scattering theory \cite{Christe:1989ah,Fateev:1990hy,Braden:1989bu,Klassen:1989ui} attached to node $a$, shown above the node in Figure~\ref{fig:E7}.
For node 1 this is \eqref{mat_cond}. With ${\cal D}_{\ir,1}={\cal D}_1$ from \eqref{TIMD1eps} and ${\cal D}_{\ir,7}$ from \eqref{TIM_sig_asymp}, the second relation gives
\be\label{eq:E7-IR}
{\cal D}_{\ir,1}={\cal D}_{\ir,3}={\cal D}_{\ir,4}={\cal D}_{\ir,6}={\cal D}_1\,,\qquad {\cal D}_{\ir,2}={\cal D}_{\ir,5}={\cal D}_{\ir,7}\in\{{\cal D}_1,{\cal D}_{\epsilon''}\}\,.
\ee
The four even defects flow to the identity defect, and the three odd ones flow to the same invertible defect as ${\cal D}_\sigma$.
As for $E_8$, the rotations in \eqref{eq:E7-construction} are fusing angles of the scattering theory: a relation $T_a(u+s)\,T_b(u-r)=T_c(u)+\dots$ corresponds to the bound state $c$ of $a$ and $b$ at $U^c_{ab}=\pi(s+r)/18$ (Table~\ref{tab:E7nodes})~\codecheck{e7:orbits}. For example, ${\cal D}_\sigma(\mu)\,{\cal D}_\sigma(\lambda)$ is reducible exactly at $\mu/\lambda=e^{\pm i\pi/10},e^{\pm i\pi/2}$ and at their images under $\mu\to-\mu$~\codecheck{e7:scan77}. These are the two bound-state poles of $S_{11}$, at $\theta=\frac{i\pi}{9}$ and $\frac{5i\pi}{9}$, in the channels $m_4$ and $m_2$, that is, \eqref{TIMrel3} and \eqref{TIMrel1}.

\begin{table}[t]
\centering
\footnotesize
\setlength{\tabcolsep}{3pt}
\renewcommand{\arraystretch}{1.25}
\begin{tabular}{@{}c c c c c l@{}}
\toprule
node & $X_a$ & $\dim X_a$ & $f_a/f_7$ & constructed by & bootstrap fusion\\
\midrule
7 & $\sigma$ & $\sqrt2\,\varphi$ & $1$ & -- & --\\
1 & $1+\epsilon$ & $1+\varphi$ & $2\cos\frac{5\pi}{18}$ & \eqref{eq:E7c1} & $m_1m_1\to m_2$, $U=\frac{5\pi}{9}$\\
2 & $\sigma+\sigma'$ & $\sqrt2\,(1+\varphi)$ & $2\cos\frac{\pi}{9}$ & \eqref{eq:E7c2} & $m_1m_2\to m_3$, $U=\frac{7\pi}{18}$\\
6 & $1+\epsilon+\epsilon'$ & $1+2\varphi$ & $2\cos\frac{\pi}{18}$ & \eqref{eq:E7c6} & $m_1m_1\to m_4$, $U=\frac{\pi}{9}$\\
3 & $1+2\epsilon+\epsilon'$ & $1+3\varphi$ & $4\cos\frac{\pi}{18}\cos\frac{5\pi}{18}$ & \eqref{eq:E7c3} & $m_2m_2\to m_5$, $U=\frac{\pi}{9}$\\
5 & $2\sigma+2\sigma'$ & $2\sqrt2\,(1+\varphi)$ & $4\cos\frac{\pi}{9}\cos\frac{2\pi}{9}$ & \eqref{eq:E7c5} & $m_1m_4\to m_6$, $U=\frac{\pi}{6}$\\
4 & $2+3\epsilon+3\epsilon'+\epsilon''$ & $3+6\varphi$ & $4\cos\frac{\pi}{18}\cos\frac{\pi}{9}$ & \eqref{eq:E7c4} & $m_1m_6\to m_7$, $U=\frac{2\pi}{9}$\\
\bottomrule
\end{tabular}
\caption{The seven perturbed defects of the $E_7$ T-system, ordered by mass, so that the $k$-th row corresponds to the particle $m_k$ (cf.\ Figure~\ref{fig:E7}), with $\varphi=\frac{1+\sqrt5}{2}$. The columns are as in Table~\ref{tab:E8nodes}, with $f_a/f_7$ equal to $m_{i(a)}/m_1$ by \eqref{eq:E7-masses}.}
\label{tab:E7nodes}
\end{table}

\paragraph{Subleading solutions.} Exactly as for the case of $E_8$ also all the subleading tower corrections can be uniquely fixed using the $E_7$ T-system. We present the solution on the companion website~\codecheck{e7:towers}.

{
\subsubsection{\boldmath Relation to the $E_7$ TBA}
\label{ssec:E7lishman}

As with $E_8$ and the Ising model, there are proposals in \cite{Dorey:2005ak} for boundary TBA equations in the tricritical Ising model in terms of the $E_7$ system.
There are seven proposed flows, one for each of the particles in the massive $E_7$ scattering theory.
The IR endpoint of each flow is a single fixed boundary condition, $(-)$ or $(+)$, and the UV values of the various boundary $g$-functions are given in~\cite[Table 5]{Dorey:2005ak} (again labelled by the particle label).

As they point out in \cite{Dorey:2005ak}, 
it is again not possible to determine the UV boundary condition (and hence the UV defect) simply from the $g$-values, but their results are entirely consistent with those in Table \ref{tab:E7nodes},
with the quantum dimension of the defect labelled by particle $a$ agreeing with the ratio of the UV and IR boundary $g$-functions for the reflection matrix derived from the S-matrix for the same particle.
}

\subsection{\texorpdfstring{$M(p,q)$}{M(p,q)} minimal models perturbed by \texorpdfstring{$\phi_{1,3}$}{phi(1,3)}}
\label{ssec:M(p,q)}

The $\phi_{1,3}$ perturbations of the Virasoro minimal models $M(p,q)$ are amongst the most studied in the literature, in all contexts (bulk, boundary and defect perturbations). This is for many reasons, a few being: they are found as reductions of the Sine-Gordon model; the unitary models are susceptible to perturbative analysis; the $M(2,q)$ series have an especially simple particle content and fusion algebra. 

The companion paper \cite{maths-paper} gives a solution for the leading behaviour of the
$(1,3)$-perturbed defects $D_{1,s}(\lambda)$ in all minimal models $M(p,q)$ with
$p/q<3/4$. (This excludes the unitary models, which have $p/q\ge 3/4$.) The result can be stated in elementary terms. Write
$\lambda=|\lambda|e^{i\theta}$ and
\begin{equation}
  \alpha=\frac{1}{1-h_{1,3}}=\frac{q}{2(q-p)}\,,\qquad
  \beta=\frac{\pi p}{2(q-p)}\,.
\end{equation}
For each $s$ let $n_s=\lfloor sp/q\rfloor$, let $r_s^+$ ($r_s^-$) be the odd (even)
member of $\{n_s,n_s+1\}$, and set
\begin{equation}
  \theta_s=\pi\,\Big|\frac{sp}{q}-r_s^-\Big|\;\in(0,\pi)\,,
\end{equation}
i.e.\ the distance of $\pi sp/q$ to the nearest multiple of $2\pi$. Then, for $|\lambda|\to\infty$
and $2 \le s \le q-2$ 
\begin{equation}
  D_{1,s}(\lambda)\simeq
  \begin{cases}
    D_{r_s^+,1}\,\exp\!\big(a_s^+\,\lambda^{\alpha}\big)\,, & |\theta|<\theta_s\,,\\[3pt]
    D_{r_s^-,1}\,\exp\!\big(a_s^-\,(-\lambda)^{\alpha}\big)\,, & \theta_s<|\theta|\le\pi\,,
  \end{cases}
  \label{eq:lead13}
\end{equation}
with 
\begin{equation}
  a_s^\pm=\frac{\kappa}{\cos\beta}\,
  \sin\!\Big((s-r_s^\pm)\beta-(r_s^\pm-1)\frac{\pi}{2}\Big)\,,\qquad \kappa>0\,.
  \label{eq:lead13amp}
\end{equation}
In each of the two regions, separated by an anti-Stokes ray, $|\theta|<\theta_s$ and $\theta_s<|\theta|\le\pi$ the leading behaviour is thus a single exponential multiplying a single topological defect. If $r_s^+$ or $r_s^-$ equals $0$ or $p$, there is no corresponding defect $D_{r,1}$ and that channel is absent with the other channel dominating over the entire region and a single anti-Stokes ray either on the positive or on the negative real axis.

The solutions in \cite[Sec.\,4]{maths-paper} are determined only up to an automorphism of the fusion rules, or equivalently, a complex rotation of the coupling constant $\lambda$. This can be fixed by the behaviour of the ground state energy of the defect $D_{1,2}(\lambda)$ for real $\lambda$, and in particular the value of $\lambda$ for which $\tilde f_0$ is real and negative.
This is in turn determined by the choice of sign of the perturbing field. In addition to the general discussion of section~\ref{sec:fusions}, this choice depends on the conventions for the fusing matrices and the field normalisations. For the $D_{1,2}(\lambda)$ defect we use 
the TFT set of conventions from \cite{Fuchs:2004xi} with the fusing and braiding matrices as given in  \cite{Runkel:1998he}.\footnote{For the other defects $D_{1,s}(\lambda)$ there is an extra factor $\eta^{ab}$ in the normalisation of the perturbing field \cite{Runkel:2007wd}.} %

It follows from \cite{Bazhanov:1994ft} that, with these conventions, $\tilde f_0$ is real and negative for $\lambda$ along the positive real axis for $p/q<1/2$ (for which $h<0$) 
 and real and positive along the negative real axis for $1/2<p/q<2/3$ (for which $0<h<1/3$).
For $2/3<p/q<3/4$ (for which $1/3<h<1/2$) it is again real and negative along the positive real axis.
For further details, see Appendix \ref{app:f0}. Knowing this, the particular choice of solution given in \cite[Sec.\,4.3]{maths-paper} is fixed.
Equation \eqref{eq:lead13} then holds as it stands for $p/q<1/2$ and for $2/3<p/q<3/4$, and with $\lambda\to-\lambda$ for $1/2<p/q<2/3$.

We have checked these results in a wide range of examples, and here we present the TCSA analysis of one example from each of the ranges $p/q<1/2$ and $p/q>1/2$.
These are $M(4,9)$ \cite[Example 4.13]{maths-paper} and $M(5,9)$ \cite[Remark 4.19]{maths-paper}, which we discuss in the next two sections.
In each case the perturbing field is normalised as in 
\cite[Sec.\,4.1]{maths-paper}
so that the fusion algebra takes the simple form
\begin{equation}
D_{1,2}(\lambda)
D_{1,s}(\zeta^{s} \lambda)
= 
D_{1,s-1}(\zeta^{s+1}\lambda)
+
D_{1,s+1}(\zeta^{s-1}\lambda)
\;,
\end{equation}
with 
$\zeta=e^{4i\pi/9}$ for $M(4,9)$ and 
$\zeta=e^{5i\pi/9}$ for $M(5,9)$ respectively.

\subsubsection{\boldmath $M(4,9)$ minimal model}
\label{sec:M49}

The fundamental defects which admit a perturbation are $D_{1,s}$ with $2\leq s \leq 7$, and the fundamental defects with no relevant chiral perturbations are $D_{r,1}$ with $1\leq r \leq 3$. %
The prediction of \cite{maths-paper} gives the leading asymptotic behaviour for each perturbed defect $D_{1,s}(\lambda)$, and in particular the 
positions of the anti-Stokes rays and the  IR endpoint inside each sector; in each case this is a defect of type $(r,1)$.

\begin{figure}[tb]
\centering
\begin{subfigure}{.32\textwidth}
    \centering
\includegraphics[width=.95\linewidth]{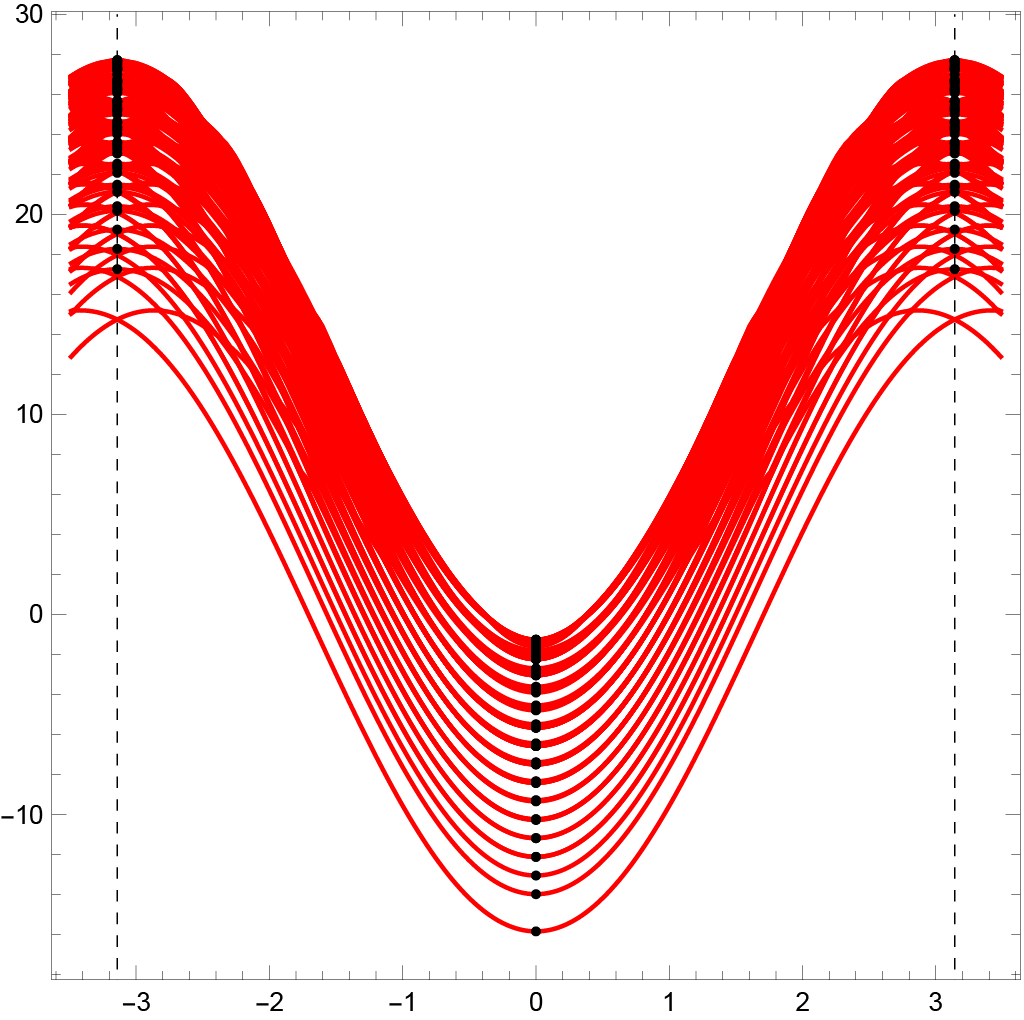}
\caption{$D_{1,2}$}
    \label{fig:M49plotD12}
\end{subfigure}
\hfill
\begin{subfigure}{.32\textwidth}
    \centering
\includegraphics[width=.95\linewidth]{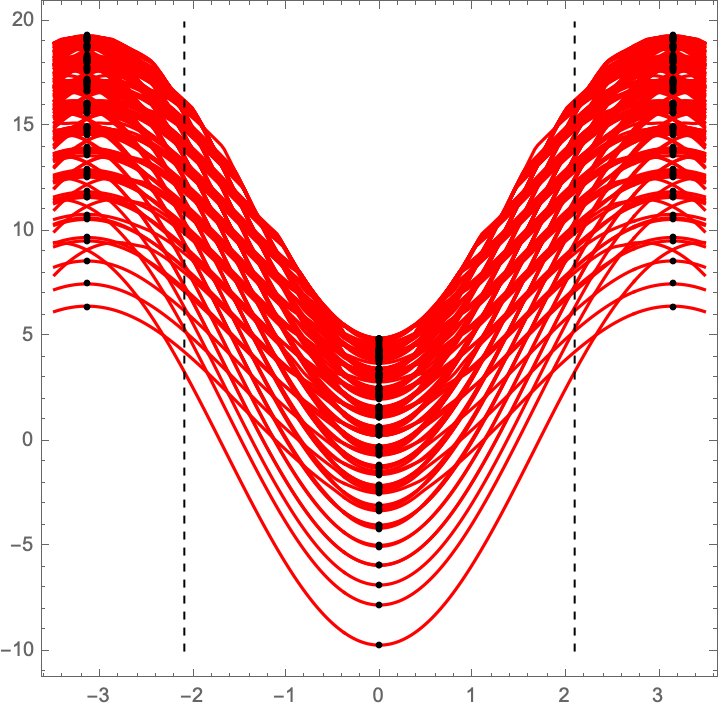}
\caption{$D_{1,3}$}
    \label{fig:M49plotD13}
\end{subfigure}
\hfill
\begin{subfigure}{.32\textwidth}
    \centering
\includegraphics[width=.95\linewidth]{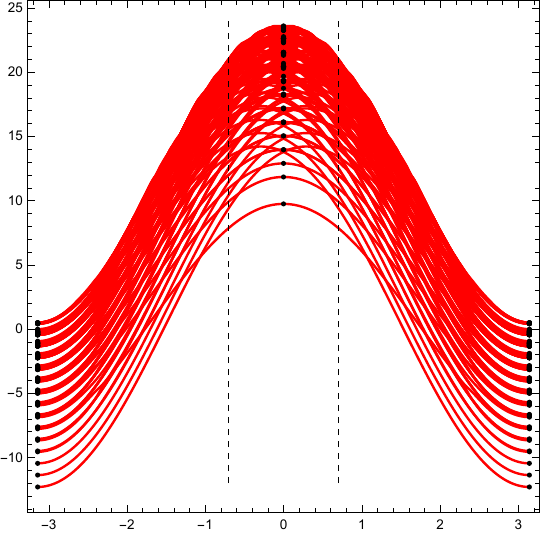}
\caption{$D_{1,4}$}
    \label{fig:M49plotD14}
\end{subfigure}
\par\medskip
\begin{subfigure}{.32\textwidth}
    \centering
\includegraphics[width=.95\linewidth]{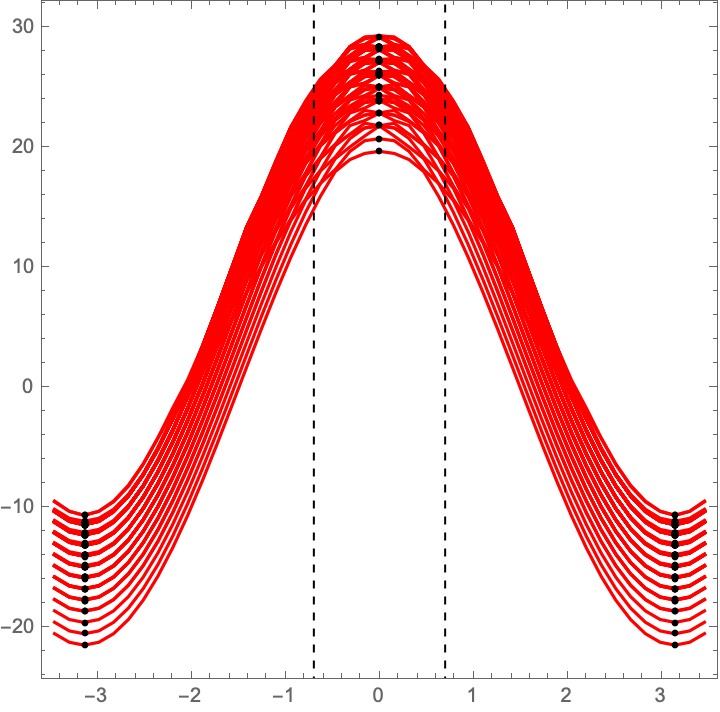}
\caption{$D_{1,5}$}
    \label{fig:M49plotD15}
\end{subfigure}
\hfill
\begin{subfigure}{.32\textwidth}
    \centering
\includegraphics[width=.95\linewidth]{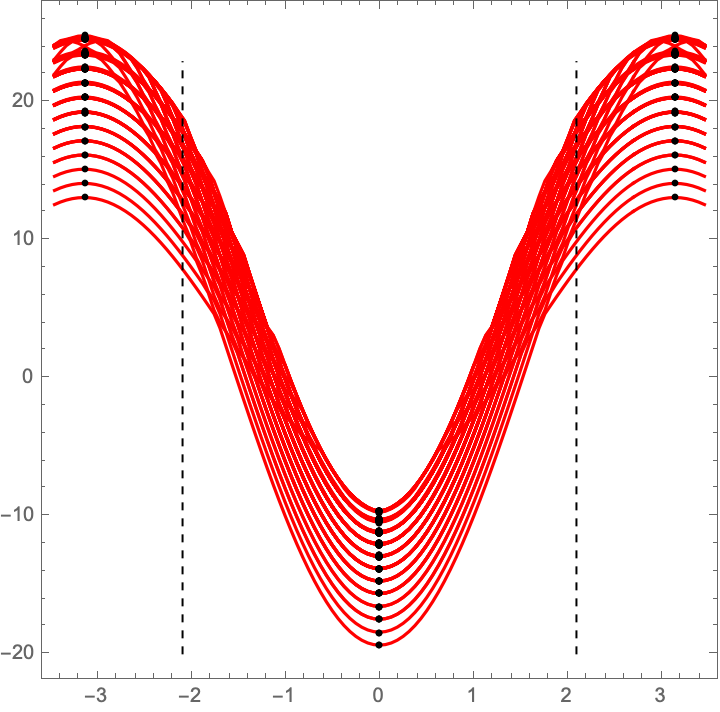}
\caption{$D_{1,6}$}
    \label{fig:M49plotD16}
\end{subfigure}
\hfill
\begin{subfigure}{.32\textwidth}
    \centering
\includegraphics[width=.95\linewidth]{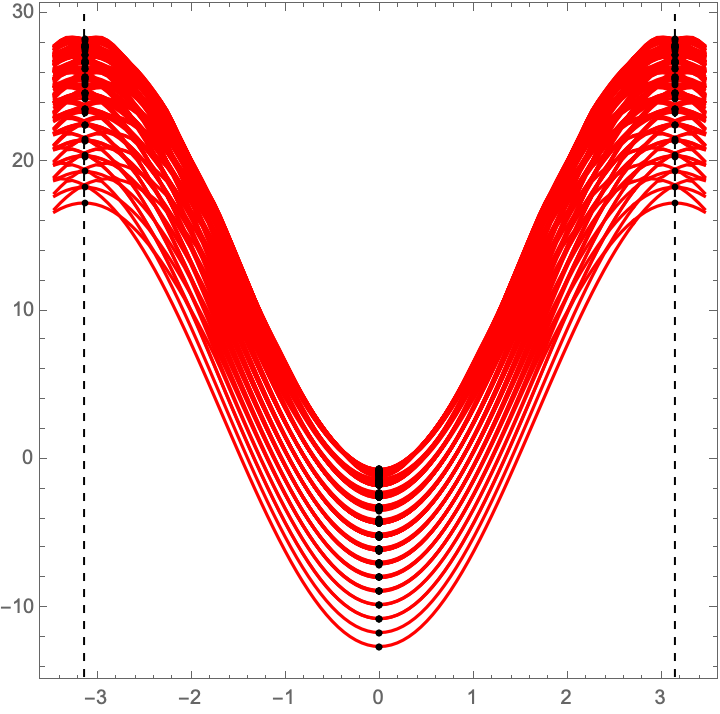}
\caption{$D_{1,7}$}
    \label{fig:M49plotD17}
\end{subfigure}
    \caption{The real parts of the first 200 eigenvalues of the Hamiltonians for the defect $D_{1,s}(\lambda)$ in the model $M(4,9)$ in the strip with $(1,1)$ boundary conditions, plotted against $\theta=\arg(\lambda)$ with $\theta\in[-10\pi/9,10\pi/9]$. The  purely real eigenvalues are shown in black, complex eigenvalues in red. 
    The predicted locations of  anti-Stokes rays are shown as dashed lines.
    TCSA truncation level is 20 for all systems except $D_{1,7}$ where it is 18, with $|\lambda|\pi^{-y}=20$ for $D_{1,2}$, $D_{1,3}$, $D_{1,4}$ and $D_{1,7}$, $35$ for $D_{1,5}$ and $50$ for $D_{1,6}$.
    }
    \label{fig:M49plots}
\end{figure}

Figure \ref{fig:M49plots} has plots of the TCSA spectrum at fixed, large $|\lambda|$ plotted against $\theta=\arg(\lambda)$ for the defects $D_{1,s}(\lambda)$. 
From these plots 
we can read off various properties of the IR endpoints of the flows, as well as see some limitations of the TCSA method.

We observe that,
in each case, the spectrum is arranged in towers of states with multiplicities consistent with irreducible Virasoro representations. 
There are clear ground state crossovers for $D_{1,s}$ with $s<7$, with one anti-Stokes ray for $s=2$ at $|\theta|=\pi$ and two anti-Stokes rays at $\theta=\pm \theta_s$ for $3\leq s\leq 6$.

We find  a ground-state crossover (anti-Stokes ray) for $D_{1,7}(\lambda)$ at a value near $\theta=\pi$. Also  for $D_{1,s}$ with $3\leq s \leq 6$ the ground-state crossover lines appear  some distance away from the predicted values (shown by dashed rays).
The reasons for the shifts in  positions of crossover are clear -- there are two sources of error in the TCSA plots: firstly there are truncation errors, and secondly the TCSA plots are at a finite value of $|\lambda|$, whereas the anti-Stokes rays are determined at 
$|\lambda| = \infty$. 

We have checked that increasing both truncation level and $|\lambda|$ improves the fits to the predicted exact result, and that extrapolation in level and/or $|\lambda|$ brings the TCSA values very close to the predicted values.

Finally, we can attempt to identify the IR defect from the TCSA spectrum. By  counting the degeneracies of the TCSA spectrum  we can clearly identify $D_{1,1}$ and $D_{3,1}$, but with this level of truncation we cannot distinguish $D_{1,2}$ from $D_{2,1}$. The results are in Table \ref{tab:m49results} and in agreement with the results in \cite[Fig.\,4\,\&\,Tab.\,1]{maths-paper}, within TCSA accuracy.

\begin{table}[tb]
\centering
\begin{tabular}{c|c|c|c|c|c|c}
   
&  \multicolumn{4}{c|}{ IR defect for}
\\
   $D_{1,s}$ 
&  \multicolumn{2}{c|}{ $0<|\theta|<\theta_s$ }
&  \multicolumn{2}{c|}{ $\theta_s<|\theta|<\pi$}
& \multicolumn{2}{c|}{$\theta_s$}
\\
$(1,s)$ & observed & predicted & observed & predicted & observed & predicted
\\\hline
(1,2) & (1,1) &(1,1) & --- & --- & $\pi$ & $\pi$ 
\\
(1,3) & (1,1) & (1,1)& (1,2)/(2,1) & (2,1) &
2.3
& $\tfrac{2\pi}3 = 2.09$ 
\\
(1,4) & (1,1) & (1,1) & (1,2)/(2,1) & (2,1)&
1.1
& $\tfrac{2\pi}9 = 0.698$
\\
(1,5) & (3,1) &(3,1) & (1,2)/(2,1) &(2,1)&
0.60
& $\tfrac{2\pi}9 = 0.698$ 
\\
(1,6) & (3,1) & (3,1) & (1,2)/(2,1) & (2,1) &
1.7
& $\tfrac{2\pi}3 = 2.09$ 
\\
(1,7) & (3,1) & (3,1) &
(1,2)/(2,1) & ---
& 2.7 & $\pi$ 
\\\hline
\end{tabular}
    \caption{The TCSA results for the IR behaviour of the defects $D_{1,s}(\lambda)$ in the model $M(4,9)$. In the column headings, $\theta_s$ denotes the position of the anti-Stokes ray.
    }
    \label{tab:m49results}
\end{table}

\subsubsection{\boldmath $M(5,9)$ minimal model}
\label{sec:M59}

This example is very similar to the previous one: the fundamental defects which admit a perturbation are $D_{1,s}$ with $2\leq s \leq 7$, and the fundamental defects with no relevant chiral perturbations are $D_{r,1}$ with $1\leq r\leq 4$.
The prediction of \cite{maths-paper} gives the leading asymptotic behaviour for each perturbed defect $D_{1,s}(\lambda)$, and in particular the 
positions of the anti-Stokes rays and the  IR endpoint inside each sector; in each case this is a defect of type $(r,1)$.

\begin{figure}[tb]
\centering
\begin{subfigure}{.32\textwidth}
    \centering
\includegraphics[width=.95\linewidth]{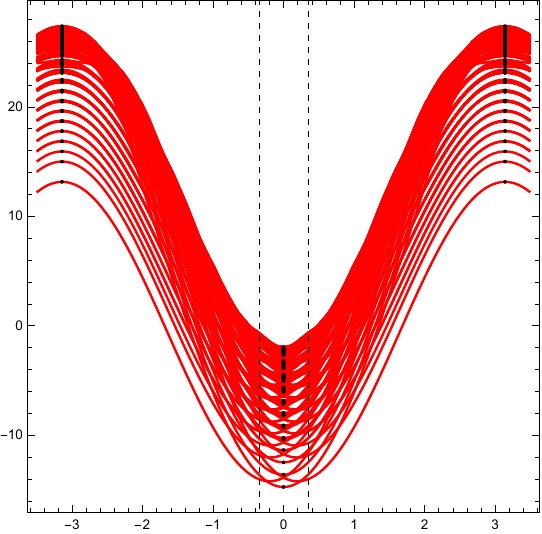}
\caption{$D_{1,2}$}
    \label{fig:m59-D12}
\end{subfigure}
\hfill
\begin{subfigure}{.32\textwidth}
    \centering
\includegraphics[width=.95\linewidth]{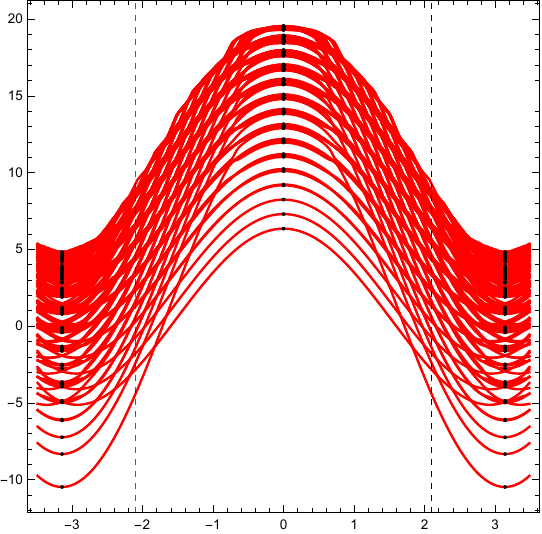}
\caption{$D_{1,3}$}
    \label{fig:m59-D13}
\end{subfigure}
\hfill
\begin{subfigure}{.32\textwidth}
    \centering
\includegraphics[width=.95\linewidth]{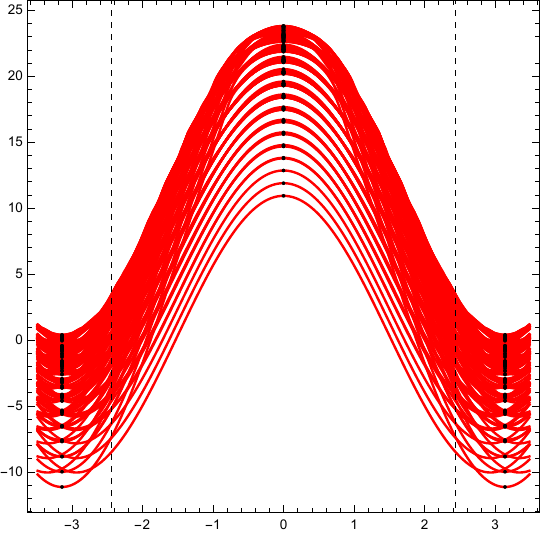}
\caption{$D_{1,4}$}
    \label{fig:m59-D14}
\end{subfigure}
\par\medskip
\begin{subfigure}{.32\textwidth}
    \centering
\includegraphics[width=.95\linewidth]{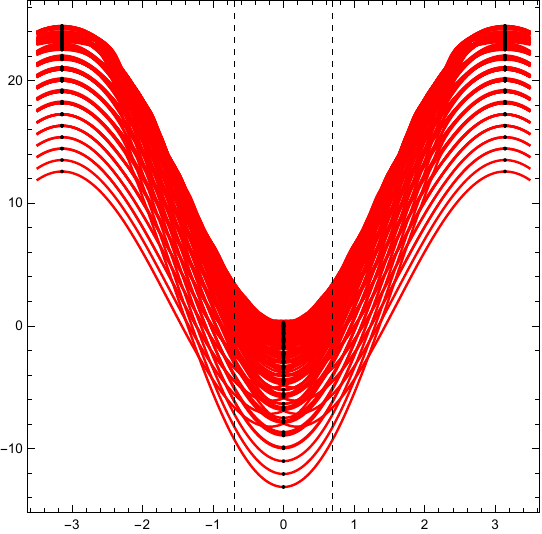}
\caption{$D_{1,5}$}
    \label{fig:m59-D15}
\end{subfigure}
\hfill
\begin{subfigure}{.32\textwidth}
    \centering
\includegraphics[width=.95\linewidth]{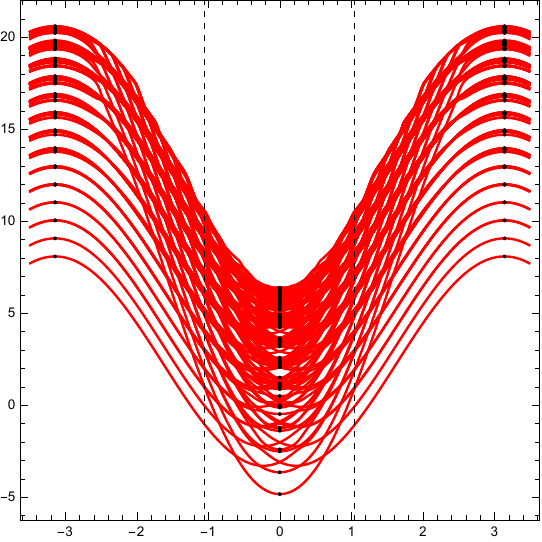}
\caption{$D_{1,6}$}
    \label{fig:m59-D16}
\end{subfigure}
\hfill
\begin{subfigure}{.32\textwidth}
    \centering
\includegraphics[width=.95\linewidth]{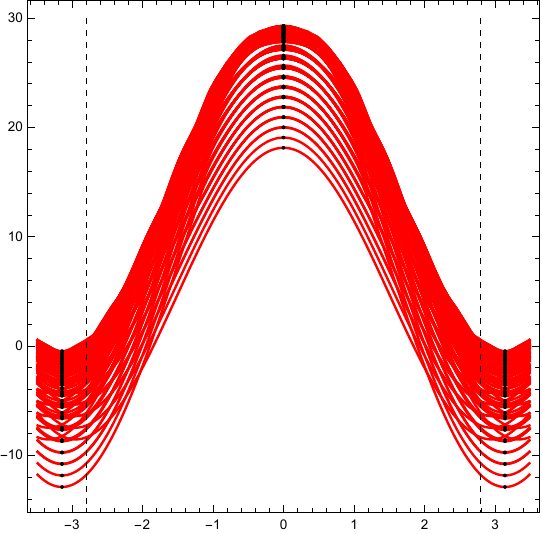}
\caption{$D_{1,7}$}
    \label{fig:m59-D17}
\end{subfigure}
    \caption{The real parts of the first 200 eigenvalues of the Hamiltonians for the defect $D_{1,s}(\lambda)$ in the model $M(5,9)$ in the strip with $(1,1)$ boundary conditions, plotted against $\theta=\arg(\lambda)$ with $\theta\in[-10\pi/9,10\pi/9]$. The  purely real eigenvalues are shown in black, complex eigenvalues in red. 
    The predicted locations of  anti-Stokes rays are shown as dashed lines.
    The TCSA data are all calculated with truncation level 18 and $|\lambda| \pi^{-y} = 10$.
}
    \label{fig:M59plots}
\end{figure}

Figure \ref{fig:M59plots} has plots of the TCSA spectrum at fixed, large $|\lambda|$ plotted against $\theta=\arg(\lambda)$ for the defects $D_{1,s}(\lambda)$. 
From these plots we can read off various properties of the IR endpoints of the flows, as well as see some limitations of the TCSA method.

In each case, the spectrum is arranged in towers of states with multiplicities consistent with irreducible Virasoro representations. 
There are clear ground state cross-overs for all $D_{1,s}$ with two anti-Stokes rays in each case as predicted (as opposed to only one for $D_{1,2}$ and $D_{1,7}$ for $M(4,9)$).

We can attempt to identify the IR defect from the TCSA spectrum. One can count the degeneracies of the TCSA spectrum, and we can clearly identify $D_{1,1}$ but with this level of truncation we cannot distinguish $D_{1,3}$ from $D_{3,1}$ or $D_{1,2}$ from $D_{2,1}$ and can only sometimes distinguish $D_{1,4}$ from $D_{4,1}$. The results are in Table~\ref{tab:m59results} and in agreement with the results in \cite[Fig.\,6]{maths-paper}, within TCSA accuracy.

\begin{table}[tb]
\centering
\begin{tabular}{c|c|c|c|c|c|c}
&  \multicolumn{4}{c|}{ IR defect for}
\\
   $D_{1,s}$ 
&  \multicolumn{2}{c|}{ $0<|\theta|<\theta_s$ }
&  \multicolumn{2}{c|}{ $\theta_s<|\theta|<\pi$}
& \multicolumn{2}{c|}{$\theta_s$}
\\
$(1,s)$ & observed & predicted & observed & predicted & observed %
&  predicted
\\\hline
(1,2) & (1,2)/(2,1) & (2,1) & (1,1) & (1,1) & 
0.24 
& $\tfrac{\pi}9 = 0.349 $ 
\\
(1,3) & (1,2)/(2,1) & (2,1) & (1,1) & (1,1) &
1.82
& $\tfrac{2\pi}3 = 2.09$ 
\\
(1,4) & (1,2)/(2,1) & (2,1) & (1,3)/(3,1) & (3,1)&
2.72
& $\tfrac{7\pi}9 = 2.44$
\\
(1,5) & (1,2)/(2,1) &(2,1) & (1,3)/(3,1) &(3,1)&
1.19
& $\tfrac{2\pi}9 = 0.698$ 
\\
(1,6) & (1,4)/(4,1) & (4,1) & (1,3)/(3,1) & (3,1) &
0.62
& $\tfrac{\pi}3 = 1.05$ 
\\
(1,7) & (4,1) & (4,1) &
(1,3)/(3,1) & (3,1)
& 2.03 
& $\tfrac{8\pi}9 = 2.79$ 
\\\hline
\end{tabular}
    \caption{The TCSA results for the IR behaviour of the defects $D_{1,s}(\lambda)$ in the model $M(5,9)$, truncated to level 18 with 
    $|\lambda| \pi^{-y} = 10$ (with $\lambda\to-\lambda$ in \eqref{eq:lead13}). In the column headings, $\theta_s$ denotes the position of the anti-Stokes ray.
    }
    \label{tab:m59results}
\end{table}

\label{sec:tsystems}

\section[Discussion and Outlook]{Discussion and Outlook\codechecksection{sec:conclusions}}
\label{sec:conclusions}

\paragraph{Summary.}
In this paper we have employed the fusion relations of chirally perturbed topological defects \cite{Runkel:2007wd,maths-paper}
to determine the leading IR solution for the endpoints of several defect flows in the complex plane of their coupling constant. We focused on several explicit examples where we confirmed the asymptotic analysis with extensive TCSA tests. 
These include the Lee-Yang model and the flows of defects deformed by the chiral $\phi_{1,2}$ field in the Ising and tricritical Ising models, providing an asymptotic solution which, to the best of our knowledge, was not known before. 
In these latter two cases we found that the perturbed defects realise the level-2 $E_8$ and $E_7$ T-systems, respectively. 
This illustrates a beautiful connection to the corresponding famously integrable bulk flows to the $E_8$ and $E_7$ gapped phases. 
 In these models, upon repeated fusion of some elementary perturbed defects, one generates a closed system of perturbed defects, one for each node of the corresponding Dynkin diagram, whose fusion is given by the associated T-systems \eqref{eq:E8-Tsystem} and \eqref{eq:E7-Tsystem}.

We have also tested with TCSA the general asymptotic solution for the $\phi_{1,3}$ chiral defect flows in $M(p,q)$ we constructed in \cite{maths-paper}. We did this for the specific cases of Lee--Yang $M(2,5)$, $M(4,9)$, and $M(5,9)$. 

While all of the flows we considered are believed to be integrable, the standard TBA and NLIE methods have not been fully developed for the $(1,2)$-flows (see \cite{Fioravanti:1995cq,Dorey:2005ak}). 
Moreover, 
even for the $(1,3)$-flows where in principle such techniques are available \cite{Nepomechie:2002ak,Feverati:2003rb,Dorey:2005ak, Bajnok:2025kpn}, 
our method appears to be much more economical in determining the IR asymptotics.

Besides the leading asymptotics, which
was the focus of our studies in \cite{maths-paper}, we have observed an interesting structure related to the
subleading terms, which typically look like
topological defects suppressed by a higher free energy density. 
We have analysed these subleading corrections
in the examples of Lee--Yang and Ising (and also tricritical Ising on the companion website~\codecheck{e7:towers}), 
which are also elegantly fixed by the T-systems~\codecheck{e8:march}.

\subsection*{Outlook}
The structure we have found here is very general, and fits into a much broader program.  We give an account of some of the general, albeit preliminary, results we have found, on which we hope to report elsewhere.  

\paragraph{T-systems.}
In every example we studied, the fusion relations close on a T-system, whose truncation is fixed by the model. For the $\phi_{1,3}$-perturbations studied in \cite{maths-paper}, the fundamental defect is ${\cal D}_{(1,2)}(\lambda)$, whose topological content is the doublet of $sl_2$. Fusing it generates the defects ${\cal D}_{(1,s)}(\lambda)$, which, as shown in \cite{maths-paper}, obey the Hirota relation
\be\label{eq:concl-A1}
{\cal D}_{(1,s)}(e^{\frac{i\pi p}{q}}\lambda)\,{\cal D}_{(1,s)}(e^{-\frac{i\pi p}{q}}\lambda)=1+{\cal D}_{(1,s-1)}(\lambda)\,{\cal D}_{(1,s+1)}(\lambda)\,.
\ee
This is the T-system of the affine algebra $A_1^{(1)}$, with Cartan matrix $\left(\begin{smallmatrix}2&-2\\-2&2\end{smallmatrix}\right)$ \cite{Kuniba:2010ir}. Here ${\cal D}_{(1,s)}$ plays the role of the transfer matrix in the spin-$\frac{s-1}{2}$ evaluation representation, and the constant term reflects that $sl_2$ has a single node, with no neighbours. At level $q-2$ the chain truncates \cite{maths-paper}, ${\cal D}_{(1,1)}=1$, ${\cal D}_{(1,q-1)}=J$, ${\cal D}_{(1,q)}=0$, which leaves the T-system of type $A_{q-3}$.

For $\phi_{1,2}$ we start from the defect $T^{(1)}(\lambda)={\cal D}_{(1,1)+(1,2)}(\lambda)$.
Its topological content corresponds to the restriction of the fundamental representation
$\mathbf 3$ of $sl_3$ to $\mathbf 1\oplus\mathbf 2$ of $sl_2$.
For $0\le m\le q-2$, the defects $T^{(m)}$ in the row construction have topological content
$n_1 (1,1)+\dots+ n_{m+1}(1,m+1)$, 
corresponding to the restriction of $S^m\mathbf 3$.
The terminal object $T^{(q-1)}$ is determined separately by fusion.
For $1\le m\le q-2$ we consider the following relation~\codecheck{gen5}:
\be
\label{eq:concl-A22}
T^{(m)}(e^{\frac{i\pi p}{2q}}\lambda)\,T^{(m)}(e^{-\frac{i\pi p}{2q}}\lambda)=T^{(m+1)}(\lambda)\,T^{(m-1)}(\lambda)+T^{(m)}(-\lambda)\,,\qquad T^{(0)}=1\,.
\ee
This is the T-system of the twisted affine algebra $A_2^{(2)}$, with Cartan matrix $\left(\begin{smallmatrix}2&-4\\-1&2\end{smallmatrix}\right)$.  While we expect this to hold in any $M(p,q)$, proving it requires some non-trivial work and we leave it for further exploration. It is the defect counterpart of Smirnov's $A_2^{(2)}$ description of $\phi_{1,2}$-perturbed minimal models \cite{Smirnov:1991uw} (see also \cite{Fioravanti:1995cq}), and the analogue of the $\phi_{1,3}$ T-system. 
 The twist identifies the two nodes of $A_2$, so the neighbouring defect is replaced by the same defect at $-\lambda$. In all the examples checked for $p\not\equiv2\pmod 4$, we found that the chain truncates to a closed relation of degree $q-1$ for ${\cal D}_{(1,1)+(1,2)}$~\codecheck{closed}, and we believe this will always hold for $p\not\equiv 2$ mod 4.
For the Ising model ($q=4$) it is the cubic \eqref{Ising_rel_cubic}, and for the tricritical Ising model ($q=5$) the quartic \eqref{eq:TIMq2}. 

In the Lee--Yang model $M(2,5)$, the elementary defect $\mathcal D_\tau$ of section~\ref{sec:LY}
gives a separate realisation of the $m=1$ relation in \eqref{eq:concl-A22}.
Set $\widehat T^{(1)}(z)=\mathcal D_\tau(z^2)$ and $\widehat T^{(0)}=\widehat T^{(2)}=1$, 
\eqref{eq:LY-fun-rel} at coupling $z^2$ gives
\begin{equation}
 \widehat T^{(1)}(e^{i\pi/5}z)\,\widehat T^{(1)}(e^{-i\pi/5}z)=1+\widehat T^{(1)}(-z).
\end{equation}
The row construction starts instead from $T^{(1)}(0)=1+D_\tau$ after Kac identification.
Using $D_\tau^2=1+D_\tau$ from \eqref{eq:LYfusions}, we obtain
$T^{(2)}(0)=(1+D_\tau)^2-(1+D_\tau)=1+2D_\tau$~\codecheck{b2_5}.

In this paper, to study the
 Ising and tricritical Ising flows we have used the larger level-two $E_8$ and $E_7$ systems, for which the defect $\mathcal D_{(1,1)+(1,2)}$ occurs at node 8 of $E_8$ and node 1 of $E_7$, rather than the $A_2^{(2)}$ ones. This is special to the 
 Deligne exceptional series. To see that, consider a general coset \begin{equation}\label{eq:delignecoset}M=\frac{(G)_1\times(G)_1}{(G)_2}\, .\end{equation}  The adjoint coset field\footnote{{often denoted $\phi_{1,\rm ad}$}} $\phi_{\rm adj}$: $(j^a_{-1}\otimes1-1\otimes j^a_{-1})|0\rangle$, built from the currents of $(G)_1\times (G)_1$,  is a primary of the diagonal $(G)_2$ in the adjoint representation, with
\be\label{eq:concl-coset}
h_{\rm adj}=\frac{2}{h^\vee+2}\,,\qquad c=\frac{2\dim\mathfrak g}{(h^\vee+1)(h^\vee+2)}\,.
\ee
The field $\phi_{\rm adj}$ is the usual integrable deformation in the Zamolodchikov flows~\cite{Zamolodchikov:1989hfa} (see also the flows in \cite{Gaiotto:2026qai}).
Requiring $\phi_{\rm adj}$ to have a null vector at level 2, which is the defining property of the $\phi_{1,2}$ field, fixes \begin{equation} \label{eq:cfixed}
c=\frac{2h_{\rm adj}(5-8h_{\rm adj})}{(2h_{\rm adj}+1)}\, .\end{equation} Inserting \eqref{eq:cfixed} into \eqref{eq:concl-coset}, and solving for $\dim\mathfrak g$ gives \begin{equation}\label{eq:concl-dimg}  \dim\mathfrak g=\frac{2(h^\vee+1)(5h^\vee-6)}{(h^\vee+6)}\end{equation} which, among the simple Lie algebras, holds exactly on the exceptional Deligne series $A_1\subset A_2\subset G_2\subset D_4\subset F_4\subset E_6\subset E_7\subset E_8$ \cite{Deligne1996}~\codecheck{deligne}. On this series $\phi_{\rm adj}$ is indeed $\phi_{1,2}$ or $\phi_{2,1}$ (see Table~\ref{tab:Deligne})~\codecheck{fields}; for $E_8$ and $E_7$ it is $\sigma$ ($h=\frac1{16}$) and $\epsilon$ ($h=\frac1{10}$), respectively. Except for $A_1$ and $A_2$, where the adjoint is not a fundamental representation, the defect ${\cal D}_{1+{\rm adj}}$
is then expected to be the image of the Kirillov--Reshetikhin module $\mathfrak g\oplus\mathbf 1$ of the adjoint node \cite{Kirillov1990}. Since ${\cal D}_{1+{\rm adj}}(\lambda)$ is single-valued in $\lambda$, the unit step $\lambda\to e^{i\pi h_{\rm adj}}\lambda$ of the T-system closes after $2/h_{\rm adj}=h^\vee+2$ steps, which is the period of the level-2 T-system of $\mathfrak g$ \cite{Zamolodchikov:1991et,Inoue:2008qr}. This is why the superpositions ${\cal D}_{1+\sigma}$ and ${\cal D}_{1+\epsilon}$ appear in the $E_8$ and $E_7$ T-systems.

We expect, although we have not yet checked, that the level-2 T-system of $\mathfrak g$ arises for the other members of the series as well. 
The full series is listed in Table~\ref{tab:Deligne}, where $M(p,q)_D$ denotes the $D$-series modular invariant.\footnote{The intermediate algebra $E_{7+\frac12}$ \cite{LandsbergManivel}, with $h^\vee=24$, corresponds in the same way to $\phi_{1,2}$ in $M(10,13)$; whether the corresponding defects close on a T-system is an open question. This is the only intermediate algebra among the special ones $U\!A_{1+1/2} \subset AG_{1+1/2} \subset AD_{3+1/2} \subset C_{3+1/2} \subset A_{5+1/2} \subset D_{6+1/2} \subset E_{7+1/2}$ for which the adjoint has a null vector at level 2~\codecheck{intermediate}.   }
\begin{table}[t]
\centering
\begin{tabular}{cclccc}
\toprule
$\mathfrak g$ & $h^\vee$ & model & $\phi_{\rm adj}$ & $h_{\rm adj}$ & $c$ \\
\midrule
$A_1$ & $2$  & $M(3,4)$, Ising & $\phi_{2,1}$ & $1/2$ & $1/2$ \\
$A_2$ & $3$  & $M(5,6)_D$, three-state Potts & $\phi_{2,1}$ & $2/5$ & $4/5$ \\
$G_2$ & $4$  & $M(9,10)_D$ & $\phi_{2,1}$ & $1/3$ & $14/15$ \\
$D_4$ & $6$  & four-state Potts & $\phi_{1,2}=\phi_{2,1}$ & $1/4$ & $1$ \\
$F_4$ & $9$  & $M(10,11)_D$ & $\phi_{1,2}$ & $2/11$ & $52/55$ \\
$E_6$ & $12$ & $M(6,7)_D$, tricritical three-state Potts & $\phi_{1,2}$ & $1/7$ & $6/7$ \\
$E_7$ & $18$ & $M(4,5)$, tricritical Ising & $\phi_{1,2}$ & $1/10$ & $7/10$ \\
$E_8$ & $30$ & $M(3,4)$, Ising & $\phi_{1,2}$ & $1/16$ & $1/2$ \\
\bottomrule
\end{tabular}
\caption{The Deligne exceptional series: the model realised by the coset \eqref{eq:delignecoset}, the adjoint field $\phi_{\rm adj}$ and its weight, and the central charge \eqref{eq:concl-coset}. The four-state Potts model is the $\mathbb Z_2$ orbifold of the compact boson at radius $r=\sqrt 2$ \cite{Ginsparg:1987eb}. The last two rows are the cases studied in this paper.}
\label{tab:Deligne}
\end{table}
In Table~\ref{tab:Deligne} the $D$-series cases are precisely those with $p\equiv2$ mod 4 for $\phi_{1,2}$, or $q\equiv2$ mod 4 for $\phi_{2,1}$.\codecheck{dseries}\,\footnote{For $\mathfrak g=A_2,G_2,E_6,F_4$ the coset \eqref{eq:delignecoset} realises the $D$-series modular invariant of $M(5,6)$, $M(9,10)$, $M(6,7)$ and $M(10,11)$, respectively.
These are the members of the exceptional series with $(p,q)=(m,m+1)$ and $m\equiv1,2$ mod 4. Only then does the simple current $J$ have integer weight, $h_J=\frac{(m-2)(m-1)}{4}=3,14,5,18$, and the $D$-series invariant is of extension type.
The coset has $n_1^2\,n_2/|Z(G)|^2=6,16,9,20$ primaries, where $n_k$ is the number of integrable representations of $(G)_k$ and $Z(G)$ is the centre. 
This matches the $D$-series, not the $A$-series, which has $10,36,15,45$. For $A_2$ and $E_6$ these are the three-state and the tricritical three-state Potts models. } Extending the construction to non-diagonal models requires a modest generalisation of our  analysis that holds for the diagonal modular invariant case.

An obvious next step is to consider the third integrable perturbation, $\phi_{1,5}$. For bulk deformations it is described by the same twisted algebra $A_2^{(2)}$. In this case the fundamental defect is ${\cal D}_{(1,3)}(\lambda)$, the restriction of $\mathbf 3$ to the principal $sl_2$, and fusing it generates $T^{(m)}={\cal D}_{(1,2m+1)+(1,2m-3)+\cdots}$, which obey \eqref{eq:concl-A22} with $e^{\frac{i\pi p}{2q}}$ replaced by $e^{\frac{2\pi ip}{q}}$. 

In general this illustrates a new way to constructively find integrable models by looking at more general deformations by chiral fields. This would be even more powerful if combined with the analysis of non-chiral deformations initiated in \cite{Ambrosino:2025myh}. We leave this exciting direction for further work.

\paragraph{Subleading terms.}
The T-systems also determine the subleading terms. When a unit step of the T-system moves $\lambda$ by exactly one sector, as for $\phi_{1,3}$ in $M(2,q)$ and in the $E_8$ and $E_7$ cases, this becomes a problem that can be solved by cluster algebras.
Suppose that every defect of the T-system carries a single exponential in the two sectors adjacent to $\arg\lambda=0$. The T-system then acts on these seeds as a sequence of cluster mutations.
It then turns out~\cite{Fomin:2001rc,Nakajima:2009qv,Lee:2013pos} that every other sector carries finitely many exponentials, each multiplying a topological defect with a positive integer multiplicity. This chain closes, non-trivially, by consistency of the truncation. We have presented the subleading solution for Ising in exactly this way, but the construction is completely general; on the companion website we also show this for $E_7$~\codecheck{e7:frieze}.
Interestingly, the subleading terms reveal beautiful hidden connections to combinatorics\footnote{FA thanks Michael Borinsky, Stephan Pfannerer-Mittas, Oliver Pechenik and Jeronimo Valencia for discussions on this point.} and positive geometry. The multiplicities in each sector form a frieze \cite{MorierGenoud2015} of the Dynkin type of the T-system, whose period $h+2$ equals the number of sectors. This explains the multiplicities $1,2,3,2,1$ of the Lee-Yang model ($A_2$) and Table~\ref{tab:solutionII} for the Ising model ($E_8$)~\codecheck{e8:frieze}, whose subleading terms are also visible in TCSA.

For $\phi_{1,3}$ in $M(2,q)$ we have solved the subleading problem completely. The seed follows from the reality of the spectrum at $\lambda>0$, and the solution is unique. In the sector $\frac{2\pi n}{q}<\arg\lambda<\frac{2\pi(n+1)}{q}$ the number of exponentials in ${\cal D}_{(1,s)}$, counted with multiplicity, is
\be\label{eq:concl-Fib}
M_s(n)=F_{\min(2r,\,2m+1)}\,,\qquad r=\min(s,q-s)\,,\quad m=\min(n,q-1-n)\,,
\ee
where $F_k$ are the Fibonacci numbers ($F_0=0$, $F_1=1$).\codecheck{mfrieze} This is the Conway--Coxeter frieze associated with triangulations of the $q$-gon~\codecheck{triang}.
The exponents themselves are given in closed form by the $F$-polynomials of type $A_{q-3}$ cluster variables \cite{Fomin:2006ca4}~\codecheck{fpoly}.
Distinct
monomials can give the same exponent after specialisation. For example,
for $\mathcal D_{(1,5)}$ in $M(2,11)$, sector $n=4$ has 34 terms but only
32 distinct exponents, two of which carry coefficient $2\mathcal D_1$~\codecheck{distinct}.
One can verify the count directly by substituting \eqref{eq:concl-Fib} in the frieze relation
$M_s(n-1)M_s(n+1)-M_{s-1}(n)M_{s+1}(n)=1$.
The Fibonacci recurrence and Cassini's identity give the required difference in each range of the minimum. The boundary rows and the two initial columns have value one, so the positive recurrence determines the remaining columns.

For $p\ge3$ a unit step $\lambda\to e^{i\pi p/q}\lambda$ no longer coincides with a sector. The positions of the anti-Stokes rays of ${\cal D}_{(1,s)}$ then depend on $s$ and the multiplicities no longer form an integer frieze. The T-system still constrains the solution strongly: ${\cal D}_{(1,s)}$ is the continuant of rotated copies of ${\cal D}_{(1,2)}$, and these must satisfy the closure ${\cal D}_{(1,q-1)}=J$, ${\cal D}_{(1,q)}=0$. For $q<2p$ our preliminary results indicate solutions in which every sector carries at most four exponentials; we hope to report the details elsewhere.

Finally, in this paper we have ignored the power law corrections to the exponential terms in \eqref{eq:lambdaasympsublead}. In the case of $\phi_{1,3}$ perturbations $\defop_{1,2}(\lambda)$, for $\lambda$ in a sector around the positive real axis, these are given in \cite{Bazhanov:1994ft}. The extension of this solution to other sectors seems calculable and is left to the future; the corresponding calculations for $\phi_{1,2}$ perturbations appear not yet to have been done (see \cite{Fioravanti:1995cq} for comments).

\section*{Acknowledgments}
We thank Michael Borinsky, Davide Gaiotto, Stefano Negro, Oliver Pechenik, Stephan Pfannerer-Mittas, Konstanze Rietsch, Jeronimo Valencia and Yifan Wang for discussions.
AK, IR and GW would like to thank the Isaac Newton Institute for Mathematical Sciences, Cambridge, for support and hospitality during the programme ``Quantum field theory with boundaries, impurities, and defects'', where work on this paper was undertaken. This work was supported by EPSRC grant EP/Z000580/1, and by the Deutsche Forschungsgemeinschaft (DFG, German Research Foundation) under Germany's Excellence Strategy - EXC 2121 ``Quantum Universe'' - 390833306 and the Collaborative Research Centre - SFB 1624 ``Higher structures, moduli spaces and integrability'' - 506632645.
Research at Perimeter Institute is
supported in part by the Government of Canada through
the Department of Innovation, Science and Economic
Development Canada and by the Province of Ontario
through the Ministry of Colleges and Universities. 

\section*{Statement of AI use}
The authors have employed generative LLMs ({Gemini 3}, Claude Opus 5.5, Fable 5.2) at various stages of this project.
\begin{itemize}
    \item Claude was instrumental in the writing of code to  automate the computations of this paper. In particular, it was useful to adapt the  (human-written) codes we made available with the submission of \cite{maths-paper} to compute the exact sequences and isomorphisms
 establishing the fusion relations and T-systems;
 \item 
 The connection to cluster algebras and friezes was suggested by Gemini, as was an initial version of the proof in Appendix \ref{app:sol}.
 \item We used Claude  to build the companion website for the submission.
 \item \underline{None} of the TCSA analysis has been done by any LLM.
 \item The extension of the calculation of $f_0$ in Appendix \ref{app:f0} to the sector around  negative real $(\lambda_\BLZ)^2$ was found by Claude.
 
 \end{itemize}
 The code is public and can run independently. The research questions,  and the
interpretation of the results are the authors' own. The authors reviewed all AI-generated material and take full
responsibility for the content of this paper.

\appendix

\section{Proof of the solutions to 
equations \texorpdfstring{\eqref{eq:MNeqns}}{(\ref*{eq:MNeqns})}}
\label{app:sol}

Here we show that there are essentially only two solutions to equations \eqref{eq:MNeqns}, which we repeat here for convenience:
\begin{align}
    &M_{n+1} M_{n-1} + N_{n+1}N_{n-1} = 1 + M_n
    \;,\;\;\;\;
\label{eq:nm0}  
\\    &
M_{n+1} N_{n-1} + N_{n+1}M_{n-1} + N_{n+1}N_{n-1}= N_n
    \;,
\label{eq:nm1}  
\end{align}
where $M_n$ and $N_n$ are non-negative integers and the indices are taken modulo 5.

We first note from \eqref{eq:nm0} that it is not possible for $N_{n+1}$ and $M_{n+1}$ both to be zero, so at least one of each pair $(M_n,N_n)$ must be non-zero and $(M_n + N_n)>0$ for all $n$.

We now rewrite \eqref{eq:nm1} as
\be
N_n = N_{n+1}( N_{n-1} + M_{n-1}) + N_{n-1}M_{n+1}
\;.
\label{eq:nm2}
\ee
Let us first suppose that  
$N_n$ is zero for some $n$.
Since each term in \eqref{eq:nm2} is a non-negative integer, and $(N_{n-1} + M_{n-1{}})>0$, we must have 
$N_{n+1} =0$. Hence, $N_n=0 \Rightarrow N_{n+1}=0$, and so we find $N_n=0$ for all $n$.
This reduces the original system \eqref{eq:nm0} to 
\be
M_{n+1} M_{n-1} = 1 + M_n
\;,
\ee
which are the well-known
Lyness cycle equations related to the $A_2$ cluster equations with positive integer solutions
$\{M_n\}$ a cyclic permutation of 
$\{1,1,2,3,2\}$.
For an explanation of the solutions, see eg \cite{MorierGenoud2015}.

We now turn to the remaining case, that $N_n\geq 1$ for all $n$. Then the non-negativity of all terms in \eqref{eq:nm2} implies $N_n \geq N_{n+1}N_{n-1} \geq N_{n-1}$. Hence
$N_0 \leq N_1 \leq ... \leq N_5=N_0$ and so $N_n=c$ for some integer $c$, for all $n$. But then \eqref{eq:nm2} implies $c \geq c^2$, which only has one positive integer solution $c=1$. This means $N_n=1$ for all $n$ and \eqref{eq:nm2} becomes
\be
M_{n+1}+ M_{n-1} = 0\;,
\ee
which implies $M_n=0$ for all $n$.
This completes the proof that the only non-negative integer solutions of \eqref{eq:nm0} and \eqref{eq:nm1} are  $N_n=1,M_n=0$ and $N_n=0$, $M_n$ a cyclic permutation of $\{1,1,2,3,2\}$. 

\section{Details for fusion relations in the Ising model}
\label{sec_Appendix_Ising}
In this appendix we give some details on the fusion relations
(\ref{Ising_rel1}), (\ref{Ising_rel4}), (\ref{Ising_rel4b}) for the defects in the Ising model. 
In those relations we are after decomposing the product of defect operators  
\begin{equation} \label{gen_fus_I}
    {\cal D}_{1+\sigma}(\lambda_1){\cal D}_{1+\sigma}(\lambda_{2})
\end{equation}
where in terms of the couplings $g_{ij}$, $h_{ij}$ introduced in (\ref{hab}), (\ref{fgh}) we have 
\begin{equation}
    \lambda_{1}=g_{1\sigma}g_{\sigma 1}\, , \qquad 
       \lambda_{2}=h_{1\sigma}h_{\sigma 1} \, .
\end{equation}
As the defect operators only depend on the values of $\lambda_{1}$, $\lambda_{2}$ we choose 
\begin{equation}
    g_{1\sigma}=h_{1\sigma}=1\, , \quad 
    g_{\sigma 1}=\lambda_{1}\, , \quad 
    h_{\sigma 1}=\lambda_{2} \, . 
\end{equation}
With this choice we compute using (\ref{fusion_couplings}) the matrices $f_{1\sigma}$, 
$f_{\sigma 1}$, $f_{\sigma \epsilon}$, $f_{\epsilon \sigma}$ 
for the fused defect operator (\ref{gen_fus_I}). These matrices depend on $\lambda_{1}$ and $\lambda_{2}$.  
Solving ${\rm det}(f_{1\sigma})=0$ we find $\lambda_{2}=\zeta \lambda_{1}$ and derive the fusion relation 
\begin{equation}{\cal D}_{1+\sigma}(\zeta^{-1/2}\lambda){\cal D}_{1+\sigma}(\zeta^{1/2}\lambda) ={\cal D}_{1} + {\cal D}_{1+2\sigma+\epsilon}(\lambda)
\end{equation}
that is one of the relations
(\ref{Ising_rel1}), with the matrices 
\begin{equation} \label{1+2+1 defect app}
    {\cal D}_{1+2\sigma+\epsilon}(\lambda) = {\cal D}_{1+2\sigma+\epsilon}(\lambda t_1^{(0)},\lambda t_\epsilon^{(0)})  \, , 
    \end{equation}
    \begin{equation} \label{t1teps0}
    t_1^{(0)}=\zeta^{-1/2}\left(\begin{array}{rr}
\zeta + 2^{-1/2} & \zeta + 2^{-1/2} \\
1+ \zeta 2^{-1/2}&1+ \zeta 2^{-1/2}
    \end{array}\right) \, , \qquad 
    t_{\epsilon}^{(0)} = \frac{\zeta^{-1/2}}{2\sqrt{2}}\left( \begin{array}{rr} 
1& i\\
\zeta^{-3} & \zeta
    \end{array}\right) \, .
\end{equation}
arising from the products
\begin{equation}
   f_{\sigma 1}f_{1\sigma} =\lambda t_{1}^{(0)} \, , \qquad 
   f_{\sigma \epsilon}f_{\epsilon \sigma}=\lambda t_{\epsilon}^{(0)}
\end{equation}
where $\lambda_1=\zeta^{-1/2}\lambda$. We next find a similarity transformation that gives Hermitian matrices
\begin{equation} \label{sim_tr1}
    t_{1}=U_1^{-1}t_{1}^{(0)}U_{1} = (2+\sqrt{2})\cos\left(\frac{\pi}{16}\right)\left( 
    \begin{array}{rr}
    1&0\\
    0&0
    \end{array}
    \right)
    \, , 
\end{equation}
\begin{equation}\label{sim_tr2}
    t_{\epsilon}=U_1^{-1}t_{\epsilon}^{(0)}U_{1} =
\frac{ \cos\left(\frac{\pi}{16}\right)}{(2a-1)\sqrt{2}}   \left( \begin{array}{cc}
1&-\sqrt{2(a-1)}\\
-\sqrt{2(a-1)}& 2(a-1)
    \end{array}\right) 
\end{equation}
where 
\begin{equation}
    a=\sqrt{1+\frac{1}{\sqrt{2}}}
\end{equation}
and
\begin{equation}
U_{1}= \left( \begin{array}{cc}
\frac{2\zeta + \sqrt{2}}{2+\zeta\sqrt{2}} & b^{1/4}\\
1&-b^{1/4} 
\end{array} \right) \in {\rm GL}(2, {\mathbb C}) 
    \end{equation}
    and
\begin{equation}
    b= \frac{\zeta^{-3}(60-16\sqrt{2}+(44-21\sqrt{2}){\rm csc}\left(\frac{\pi}{8}\right))}{(-5+i+4\zeta^5 + 2i\sqrt{2}-\zeta\sqrt{2}+2\sqrt{2}\zeta^7)^2}\, .
\end{equation}
We choose the fourth root $b^{1/4}$ with positive real part and negative imaginary part.
Similarly, the conjugate relation  
\begin{equation}
\label{conj2} 
{\cal D}_{1+\sigma}(\zeta^{1/2}\lambda){\cal D}_{1+\sigma}(\zeta^{-1/2}\lambda) ={\cal D}_{1} + {\cal D}_{1+2\sigma+\epsilon}(\lambda)
\end{equation}
arises when 
solving the condition ${\rm det}(f_{\sigma 1})=0$ that 
gives $\lambda_{2}=\zeta^{-1}
\lambda_{1}$. In this case we obtain ${\cal D}_{1+2\sigma+\epsilon}(\lambda \tilde t_{1}, 
\lambda \tilde t_{\epsilon})$
where 
\begin{equation}
    \tilde t_{1} = \zeta^{1/2}\left(\begin{array}{rr}
\zeta^{-1}+2^{-1/2}& \zeta^{-1} + \zeta^{-2}2^{-1/2}\\
1+\zeta 2^{-1/2} & 1+ \zeta^{-1}2^{-1/2}
    \end{array}\right) \, , \quad 
      \tilde t_{\epsilon} = \frac{\zeta^{1/2}}{2\sqrt{2}}\left(\begin{array}{rr}
1& e^{\pi i/4}\\
\zeta^{-3} &  \zeta^{-1}
\end{array}\right) \, .
\end{equation}
We have 
\begin{equation}
    {\cal D}_{1+2\sigma+\epsilon}(\lambda \tilde t_{1}, 
\lambda \tilde t_{\epsilon}) = 
{\cal D}_{1+2\sigma+\epsilon}(\lambda  t_{1}^{(0)}, 
\lambda  t_{\epsilon}^{(0)}) %
\end{equation}
due to the relation 
\begin{equation}
    \tilde t_{1} = U_2t_{1}^{(0)}U^{-1}_2\, , \quad   \tilde t_{\epsilon} = U_2t_{\epsilon}^{(0)}U^{-1}_2\, , \quad U_2\in {\rm GL}(2, {\mathbb C})
\end{equation}
where 
\begin{equation}
    U_2=\left(
    \begin{array}{cc}
    1&c_3\\
    c_3&\zeta
    \end{array}
\right) \, , \quad c_3=e^{-\pi i \frac{15}{16}}\sqrt{2-\sqrt{2}-\sqrt{1-1/\sqrt{2}}} \, . 
\end{equation}
Furthermore, using (\ref{sim_tr1}), (\ref{sim_tr2}) we obtain 
\begin{equation}
    {\cal D}_{1+2\sigma+\epsilon}(\lambda \tilde t_{1}, 
\lambda \tilde t_{\epsilon}) = 
{\cal D}_{1+2\sigma+\epsilon}(\lambda ) %
\end{equation}
that proves (\ref{conj2}).

The second set of fusion relations (\ref{Ising_rel4}), (\ref{Ising_rel4b}) is obtained 
by requiring the image of $f_{\sigma \epsilon}$ to be 
preserved by $f_{\sigma 1}f_{1 \sigma}$ while the conjugate 
relation  is obtained by demanding that the kernel of $f_{\epsilon \sigma}$ is preserved by $f_{\sigma 1}f_{1 \sigma}$. In each case we label the emerging defects 
by invariant constants so there is no issue of specifying a basis.

\section{Conventions for fusion relations in the Ising model}
\label{app:conventions}

\subsection{Conventions for the defect \texorpdfstring{$D_{1+\sigma+\epsilon}$}{D(1+sigma+epsilon)}}

While in Section \ref{sec:ising} we have described the defect operator ${\cal D}_{1+\sigma+\epsilon}(\lambda)$ the definition given there does not pin down the Hamiltonian on the strip uniquely, because the defect operator depends only on the product of elementary couplings. In this appendix we provide details for how we fix the perturbed Hamiltonian which was used for TCSA numerics.  

We start by considering the unperturbed $D_{1+\sigma+\epsilon}$ defect on a strip with $(1,1)$ boundary conditions on both sides, and move it to the right-hand-side. This gives a strip with $(1,1)$ boundary condition on the left and $1+\sigma+\epsilon= (11)+(12)+(13)$ boundary conditions on the right.

The Hilbert space consists of the identity representation corresponding to the strip with $(1,1)$--$(1,1)$ boundary conditions, the $(1,2)$ representation corresponding to the strip with $(1,1)$--$(1,2)$ boundary conditions, and the $(1,3)$ representation corresponding to the strip with $(1,1)$--$(1,3)$ boundary conditions. 

The $(1,2)$ fields on the defect $D_{1+\sigma+\epsilon}$ become boundary fields on the $(1,1)+(1,2)+(1,3)$ boundary condition.
There are four of these. If the field of type $i$ interpolating boundary conditions of types $b$ and $c$ is denoted $\phi_i^{bc}$, then these are
\begin{subequations}
\begin{align}
    \phi^{1\leftarrow \sigma}
    &=\phi_{(1,2)}^{(1,1)(1,2)}
    \;,\;\;  
    \\
    \phi^{\sigma\leftarrow 1}
    &=\phi_{(1,2)}^{(1,2)(1,1)}
    \;,\;\;  
    \\\phi^{\epsilon\leftarrow \sigma}
    &=\phi_{(1,2)}^{(1,3)(1,2)}
    \;,\;\;  
    \\\phi^{\sigma\leftarrow \epsilon}
    &=\phi_{(1,2)}^{(1,2)(1,3)}
    \;.\;\;  
\end{align}
\end{subequations}
The boundary structure constants are
\begin{equation}
\begin{split}
\begin{tikzpicture}[baseline=-0.5ex]
  \coordinate (A) at (0,0);
  \coordinate (B) at (2,0);
  \coordinate (C) at (4,0);
  \coordinate (D) at (-2,0);
  \begin{scope}[
    very thick,
    decoration={
      markings,
      mark=at position 0.55 with {\arrow{>}}
    }
  ]
    \draw[blue,postaction={decorate}] (D) to (A);
    \draw[blue,postaction={decorate}] (A) to (B);
    \draw[blue,postaction={decorate}] (B) to (C);
  \end{scope}
  \draw[thick] (-.07,0.15) -- (0.07,-0.15);
  \draw[thick] (0.07,0.15) -- (-0.07,-0.15);
  \draw[thick] (1.93,0.15) -- (2.07,-0.15);
  \draw[thick] (2.07,0.15) -- (1.93,-0.15);
  \node at (2,0.47) {$x$};
  \node at (0,0.47) {$y$};
  \node at (2.2,-0.47) {$\qquad\phi^{a\leftarrow b}=\phi^{(ab)}_i$};
  \node at (0.2,-0.47) {$\phi^{b\leftarrow c}=\phi^{(bc)}_j\qquad$};
  \node at (-1,0.4) {$c$};
  \node at (1,0.4) {$b$};
  \node at (3,0.4) {$a$};
\end{tikzpicture}\hspace{3.2cm}
\\
\phi^{(ab)}_i(x)\,\phi_j^{(bc)}(y) = \sum_d C^{(abc)}_{ij}{}^k \,(x-y)^{h_k-h_i-h_j}\,\phi^{(ac)}_k(y)+\ldots
\qquad , ~~ x>y \in \mathbb R
\end{split}
\end{equation}
and can be calculated using the standard results from \cite{Runkel:1998he}.

The action of the perturbing operators on the primary vectors in the Hilbert space is given by the operator product expansions with the three fields
\begin{subequations}
\begin{align}
    \psi^1 & = \phi^{(11)(11)}_{(11)}
    \;,\\
    \psi^\sigma & = \phi^{(12)(11)}_{(12)}
    \;,\\
    \psi^\epsilon & = \phi^{(13)(11)}_{(13)}
    \;.
\end{align}
\end{subequations}
and these four actions all have the OPE coefficient 1,
\begin{subequations}
\begin{align}
    \phi^{\sigma\leftarrow 1} \psi^1 
    &=
    C^{((12)(11)(11))}_{(12)(11)}{}^{(12)}
    \psi^\sigma 
    = \psi^\sigma 
    \;,\\
    \phi^{1\leftarrow \sigma} \psi^\sigma
    &=
    C^{((11)(12)(11))}_{(12)(12)}{}^{(11)}
    \psi^1
    = \psi^1
    \;,\\
    \phi^{\epsilon\leftarrow \sigma} \psi^\sigma
    &=
    C^{((13)(12)(11))}_{(12)(12)}{}^{(13)}
    \psi^\epsilon
    = \psi^\epsilon  
    \;,\\
    \phi^{\sigma\leftarrow\epsilon} \psi^\epsilon
    &=
    C^{((12)(13)(11))}_{(12)(13)}{}^{(12)}
    \psi^\sigma
    = \psi^\sigma 
    \;.    
\end{align}
\end{subequations}
Hence, since it is these OPE coefficients that go into the TCSA, we set them all to 1.

For reference, the boundary fields are normalised as in (\ref{2pt_norm}) that explicitly reads as 
\begin{subequations}
\label{eq:csystem}
\begin{align}
\phi^{1\leftarrow\sigma}\phi^{\sigma\leftarrow 1}
    & \sim C^{((11)(12)(11))}_{(12)(12)}{}^{(11)} \One_1
    = \One_1\;,\\
\phi^{\sigma\leftarrow 1}\phi^{1\leftarrow\sigma}
    & \sim C^{((12)(11)(12))}_{(12)(12)}{}^{(11)} \One_\sigma 
    + C^{((12)(11)(12))}_{(12)(12)}{}^{(13)} \phi^{\sigma\leftarrow\sigma}_\epsilon \\
    &= \frac{1}{\sqrt 2} \One_\sigma
    + \frac{1}{2\sqrt 2} \phi^{\sigma\leftarrow\sigma}_\epsilon\;,\\
\phi^{\sigma\leftarrow \epsilon}\phi^{\epsilon\leftarrow\sigma}
    & \sim C^{((12)(13)(12))}_{(12)(12)}{}^{(11)} \One_\sigma 
    + C^{((12)(13)(12))}_{(12)(12)}{}^{(13)} \phi^{\sigma\leftarrow\sigma}_\epsilon \\
    &= {\sqrt 2} \One_\sigma
    - \frac{1}{\sqrt 2} \phi^{\sigma\leftarrow\sigma}_\epsilon\;,\\
\phi^{\epsilon\leftarrow\sigma}\phi^{\sigma\leftarrow \epsilon}
    & \sim C^{((13)(12)(13))}_{(12)(12)}{}^{(11)} \One_\epsilon
    = 2 \One_\epsilon\;.
\end{align}
\end{subequations}

\subsection{Conventions for the defect \texorpdfstring{$D_{1+2\sigma+\epsilon}$}{D(1+2sigma+epsilon)}}

We just give the details of the action of the field $\phi$ in the defect $D_{1+2\sigma+\epsilon}$.

As with the defect $D_{1+\sigma+\epsilon}$,
we start by considering the unperturbed $D_{1+2\sigma+\epsilon}$ defect on a strip with $(1,1)$ boundary conditions on both sides, and move it to the right-hand-side. This gives a strip with $(1,1)$ boundary condition on the left and $1+2\sigma+\epsilon= (11)+2(12)+(13)$ boundary conditions on the right.

This gives a Hilbert space with a four-dimensional space of primary vectors, which we denote $\ket{{11}}, \ket{12},\ket{12}'$ and $\ket{13}$.
The action of the perturbing field $\phi$ is determined by its action on these primary states, and in particular the coefficients of the primary states in this action. 
Using the OPE coefficients 
\eqref{eq:csystem}, and the results of section 
\ref{sec_Appendix_Ising}, we find one choice of $\phi$ is
\begin{align}
    \phi\,
    \begin{pmatrix}
      \ket{{11}}\\
      \ket{12}\\
      \ket{12}'\\
      \ket{13}
    \end{pmatrix}
    =
    \begin{pmatrix}
        0 & 1 & 0 & 0 \\
        \alpha %
        & 0 & 0 & 
        \beta %
        \\
        0 & 0 & 0 & 
        \gamma %
        \\
        0 & 1 &
        \delta %
        & 0
    \end{pmatrix}
    \begin{pmatrix}
      \ket{{11}}\\
      \ket{12}\\
      \ket{12}'\\
      \ket{13}
    \end{pmatrix}
    + \ldots
\end{align}
where
\begin{align}
    \alpha &= (2 + \sqrt 2)\cos(\pi/16)
    \;,\;\;
    \beta = \frac{\sqrt{10 - 4 \sqrt 2 + \sqrt{130 - 79 \sqrt 2}}}{4 + 2 \sqrt 2}
    \;,\;\;\\
    \delta &= -\sqrt{\sqrt{2(2 + \sqrt 2)}- 2}
\;,\;\;
\gamma = \beta \delta\;.
\end{align}

\section{\boldmath Calculation of \texorpdfstring{$f_0$}{f0} for \texorpdfstring{$D_{1,2}(\lambda)$}{D(1,2)(lambda)} in non-unitary minimal models}
\label{app:f0}

We start from our observation that for the range $0<t<1/2$, the spectrum of the TCSA system is real and PT symmetry is unbroken for real positive $\lambda$, but for $1/2<t<2/3$, we must take $\lambda$ real and negative\footnote{In this section we write $p/q=t$.}. Hence, we would like to find the value of $\tilde f_0$ (or equivalently $f_0$) along the real positive ray for $0<t<1/2$ and along the real negative ray for $1/2<t<2/3$, and along the real positive ray for $2/3<t<3/4$.

The constant $f_0$ for the perturbations $D_{1,2}(\lambda)$ has been found analytically in \cite{Bazhanov:1994ft}. More accurately, it has been found explicitly for $t<1/2$, and this result can be extended to $1/2<t<2/3$. 
The asymptotic expansion can be found for $t<1/2$ in \cite[eqns (65),(66)]{Bazhanov:1994ft}, but this is in terms of a coupling constant $\lambda_{\BLZ}$ inherited from a free-field construction with a particular normalisation and a little work is needed to convert them to our conventions.

The simplest method is to calculate the perturbative expansion of the overlap $g_{\varphi} = \langle B(\lambda)|\varphi\rangle
$
of the perturbed boundary state with the bulk state $|\varphi\rangle$ where $\varphi$ is the $(1,2)$ bulk field.
This can be found from equations (52) and (87) of \cite{Bazhanov:1994ft}, with $2P=1-2t$, 
\begin{align}
\log(g_\varphi)
&=\log(g_0) - (\lambda_{\BLZ})^2 
\frac{2\pi^2 \Gamma(1-2t)}{\cos(2\pi t)\Gamma(2-3t)\Gamma(t)}+\ldots
\end{align}
This can also be calculated in CFT perturbation theory using the structure constants in \cite{Runkel:1998he}, as explained in the case of the Lee-Yang model in \cite[eqn (3.20)]{Dorey:1999cj}  (but note that the perturbation has the opposite sign). 
The result, with $h=2t-1$ and $y=1-h$, is
\begin{align}
\log(g_\varphi)
&= 
\log(g_0) 
+ \lambda (2\pi)^h
\frac{{}_{\vphantom{\phi}}^{\scriptscriptstyle(12)\!}B_{\varphi}^\phi}{{}_{\vphantom{\phi}}^{\scriptscriptstyle(12)\!}B_{\phi}^1}
C_{\phi\phi}{}^1
+ \ldots
\\
&= 
\log(g_0) 
- \lambda (2\pi)^h
\frac{\sin(\pi t)}{\cos(2\pi t)}
+ \ldots
\end{align}
Combining these, we get the result
\begin{align}
    (\lambda_{\BLZ})^2 = k(t)\,
    \lambda
    \;,\;\;\;\;
    k(t)= \frac{(2\pi)^{h-1}\Gamma(2-3t)}{\Gamma(1-2t)\Gamma(1-t)} 
\end{align}
This then gives the large $\lambda$ expansion of defect free energy from \cite[eqn (66)]{Bazhanov:1994ft} as
\begin{subequations}
\label{eq:d5}
\begin{align}
        - f_0 \lambda^{1/y} &=
    m \,(\lambda_{\BLZ})^{2/y}
    \;,
    \label{eq:d5a}\\
    m &= \frac{2\sqrt\pi \Gamma(1-1/y)}{\Gamma(3/2-1/y)}\left[ \Gamma(1-t)\right]^{2/y}\;,
    \label{eq:d5b}\\
    f_0 &= -\frac{\Gamma(1 - 1/y)}{\sqrt{\pi} \Gamma(3/2 - 1/y)}
    \left[
    \frac{\Gamma(2-3t)\Gamma(1-t)}{\Gamma(1-2t)}
    \right]^{1/y}
    \label{eq:d5c}
\end{align}
\end{subequations}
This result is valid for $\arg(\lambda)\neq \pi$ for $t$ in the range  $0<t<1/2$, and for this range, $f_0$ is negative, as we claimed.

The continuation to $1/2<t<2/3$ needs care.
Firstly, $k(t)$ is positive for $0<t<1/2$ but negative for $1/2<t<2/3$. Secondly, the coefficient $m$ also changes sign at $t=1/2$.
Further, as stated in \cite{Bazhanov:1994ft}, and observed by us, the range of validity of \eqref{eq:d5} shrinks to a sector around the positive real $\lambda_\BLZ$ axis. 
Since $k(t)<0$, positive real $(\lambda_\BLZ)^2$ corresponds to negative real $\lambda$, and along the negative real ray, the ground state energy $\tilde f_0$ is positive. Explicitly, for $1/2<t<2/3$ and $\lambda=-|\lambda|$ we have $(\lambda_\BLZ)^2=|k(t)|\,|\lambda|$, and the exponent in \eqref{eq:d5a} becomes
\begin{align}
    -\hat f_0\,|\lambda|^{1/y}
    \;,\;\;\;\;
    \hat f_0 = -\frac{\Gamma(1 - 1/y)}{\sqrt{\pi}\, \Gamma(3/2 - 1/y)}
    \left[
    \frac{\Gamma(2-3t)\Gamma(1-t)}{|\Gamma(1-2t)|}
    \right]^{1/y} >0\;.
    \label{eq:d5neg}
\end{align}

To consider positive real $\lambda$ with $1/2<t<2/3$, that is negative real $(\lambda_\BLZ)^2$, we need to continue to a different sector in which $m$ picks up an extra factor $\sec(\pi/y)$ and so changes sign. Hence, for real positive $\lambda$, the exponent is $-\sec(\pi/y)\,\hat f_0\,\lambda^{1/y}$ and we find $\tilde f_0$ is real and negative. This agrees with the ratio $a_2^-/a_2^+=-1/\sin\beta=\sec(\pi/y)$ that follows from \eqref{eq:lead13amp}.

These two results can be seen in Figure \ref{fig:M59plots}(a) where for negative real $\lambda$, $\theta=\pi$, the lowest energy is positive [positive real $\tilde f_0$] and the spectrum is entirely real, but for positive real $\lambda$, $\theta=0$, the lowest energy is real and negative [negative real $\tilde f_0$] but the spectrum contains real and complex eigenvalues.

For $2/3<t<3/4$ both $k(t)$ and $m$ are positive again, so that positive real $(\lambda_\BLZ)^2$ corresponds to positive real $\lambda$, and $\tilde f_0$ is real and negative there.

Finally, we obtain excellent agreement between the exact results \eqref{eq:d5c}, \eqref{eq:d5neg} and TCSA.

\begin{figure}[!tb]
\begin{subfigure}{.5\textwidth}
    \centering
\includegraphics[width=1\linewidth]{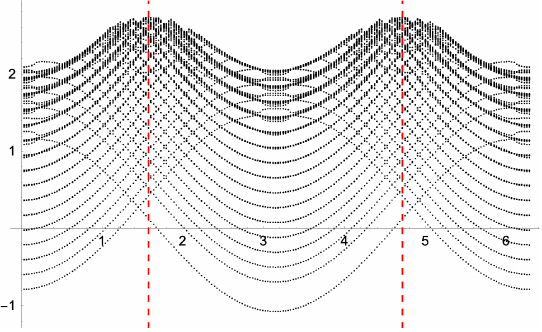}
\caption{The real parts\\~~
}
\end{subfigure}%
\begin{subfigure}{.5\textwidth}
    \centering
\includegraphics[width=1\linewidth]{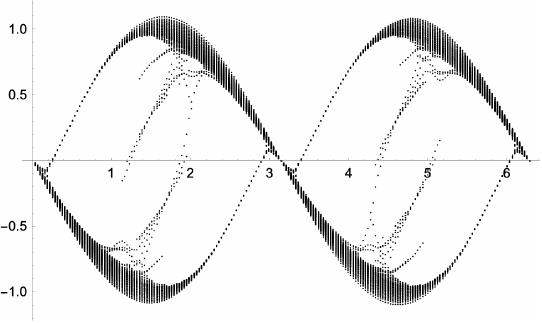}
\caption{The imaginary parts
}
  
\end{subfigure}

    \caption{Real and imaginary parts of the first 200 eigenvalues of $D_{\sigma}(\lambda)$ in TIM, plotted on the interval $\theta\in(0,2\pi)$ with theoretical positions of the anti-Stokes rays shown at $\theta=\pi/2$, $\theta=3\pi/2$; $l=16$, truncation level 20, dimension 1295.}
    \label{fig:TIM_sigma_ReIm}
\end{figure}

\begin{figure}[!tb]
\begin{subfigure}{.5\textwidth}
    \centering
\includegraphics[width=1\linewidth]{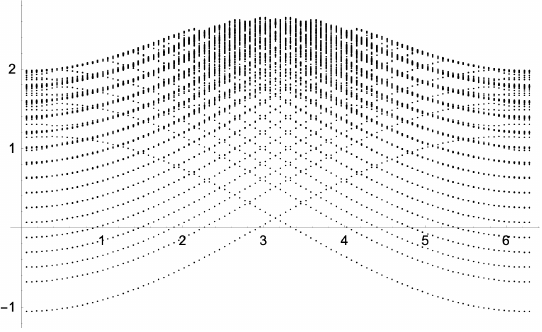}
\caption{The real parts\\~~
}
\end{subfigure}%
\begin{subfigure}{.5\textwidth}
    \centering
\includegraphics[width=1\linewidth]{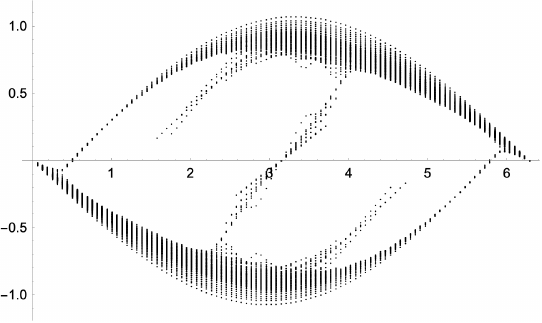}
\caption{The imaginary parts
}
\end{subfigure}

    \caption{Real and imaginary parts of the first 200 eigenvalues of $D_{1+\epsilon}(\lambda)$ plotted on the interval $\theta\in(0,2\pi)$; $l=16$, truncation level 20, dimension 1491.}
    \label{fig:TIM_1se_ReIm}
\end{figure}

\section{TCSA plots for the defects in the tricritical Ising model}
\label{appendix:TIM}

\begin{table}[!tb]
\centering
\begin{tabular}{|c|>{\centering\arraybackslash}c|c|c||c||}
\hline 
\diagbox{$l$}{$N_{\rm tr}$}  &14 & 18&  22 & $\infty$\\
\hline 
14 &0.4548&0.4551&0.4555
& 0.4566\\
\hline
18 &0.4641&0.4650&0.4650
& 0.4668\\
\hline 
22 &0.4708&0.4710&0.4714
& 0.4723\\
\hline\hline
$\infty$ & 0.4985& 0.4989& 0.4991& 
{0.5002}
\\
\hline
\end{tabular}
\caption{Numerical values of the position of the first anti-Stokes ray: $\theta/\pi$ for different values of 
the strip width $l$ and the truncation level $N_{\rm tr}$.
We include extrapolations in $N_{\rm tr}$ and $l$ and jointly in $N_{\rm tr}$ and $l$.
The numerical values are to be compared to the theoretical value of $1/2$.}
\label{aStokesTIM:table}
\end{table}

\begin{figure}[!tb]
\begin{subfigure}{.32\textwidth}
    \centering
\includegraphics[width=.95\linewidth]{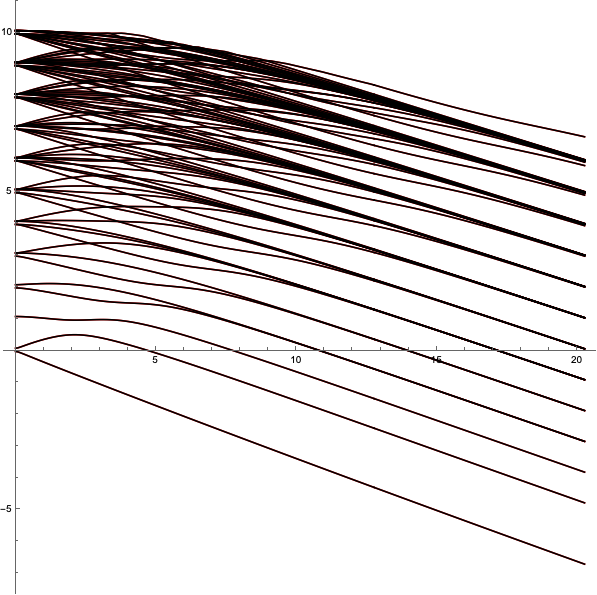}
\caption{Plot for $\lambda$ real and positive\\(the eigenvalues are real).
}
    \label{fig:TIM_spectrum:b}
\end{subfigure}
\begin{subfigure}{.32\textwidth}
    \centering
\includegraphics[width=.95\linewidth]{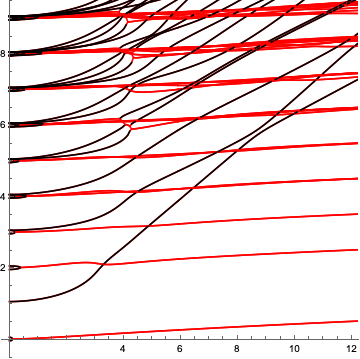}
\caption{Plot for $\lambda$ real and negative: the real parts.
}
    \label{fig:TIM_spectrum:a}
\end{subfigure}
\begin{subfigure}{.32\textwidth}
    \centering
\includegraphics[width=.95\linewidth]{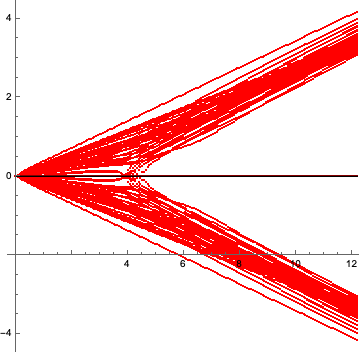}
\caption{Plot for $\lambda$ real and negative: the imaginary parts.
}
    \label{fig:TIM_spectrum:c}
\end{subfigure}
    \caption{The real and imaginary parts of the first 80 eigenvalues of the Hamiltonian for the defect $D_{1+\epsilon}(\lambda)$ of TIM in the strip with $(1,1)$ boundary conditions, plotted against $\ell$.  The  purely real eigenvalues are shown in black, complex eigenvalues in red. TCSA truncated at level 20, dimension 1491.
    }
    \label{fig:TIM_spectrum}
\end{figure}

In this appendix we present some numerical results related to our analysis of the chirally perturbed defects in the tricritical Ising model given in Section \ref{sec:TCIM}. There we have studied the asymptotics of the perturbed defects $D_{\sigma}(\lambda)$ and $D_{1+\epsilon}(\lambda)$. The main analyticity assumption was on the positions of the anti-Stokes rays that for  $D_{\sigma}(\lambda)$ we assumed to be at ${\rm Arg}(\lambda)=\theta=\frac{\pi}{2}$ and $\theta=\frac{3\pi}{2}$, and for 
$D_{1+\epsilon}(\lambda)$ to be on the negative real line.
Both assumptions are corroborated by the numerical plots  presented in Figure   \ref{fig:TIM_sigma_ReIm} and 
Figure   \ref{fig:TIM_1se_ReIm}. While the position of the anti-Stokes ray for $D_{1+\epsilon}(\lambda)$ is pinned down by symmetries and coincides with our assumption, for $D_{\sigma}(\lambda)$ there are numerical errors that have to do with finite size and truncation errors. In Table~\ref{aStokesTIM:table} we show how the error behaves under varying the strip width  $l$ and the truncation level $N_{\rm tr}$. 
A fit of the data in the table gives
\be
\frac{\theta}{\pi}=0.500188 - \frac{0.607625}{l} - \frac{0.0234845}{N_{\rm tr}} - \frac{0.0844248}{lN_{\rm tr}}\,,
\ee
where the uncertainty of the constant term is about $0.002$.
The table also includes the extrapolated data showing  that the infinite $N_{\rm tr}$- infinite $l$ limit agrees with the theoretical prediction. On the real parts plot in Figure \ref{fig:TIM_sigma_ReIm} we clearly see how the gap between the vacuum and the first excited levels changes past the crossing point indicating that with the sign conventions used in the TCSA programme it is the  second choice of the asymptotic defects in (\ref{TIM_sig_asymp}) that is realised.
In Figure \ref{fig:TIM_spectrum} we present the spectrum against $l$ for the defect $D_{1+\epsilon}(\lambda)$ on the positive and negative  real $\lambda$ lines. It shows that on the anti-Stokes ray the vacuum spectrum corresponds to a conjugate pair, thus qualitatively fitting the spontaneously broken PT symmetric phase.  

\bibliographystyle{utphys}
\begingroup
\hypersetup{urlcolor=black, pdfborder={0 0 1}, urlbordercolor={0 1 1}}
\renewcommand{\baselinestretch}{1.08}\selectfont
\makeatletter
\renewcommand{\@openbib@code}{\setlength{\parsep}{0pt}\setlength{\itemsep}{4pt plus 1pt}}
\makeatother
\bibliography{refs}
\endgroup

\end{document}